\documentclass[11pt,twoside]{article}
\usepackage[T1]{fontenc}
\usepackage{lmodern}
\usepackage[a4paper,left=2cm,right=2cm,top=2cm,bottom=2cm,headsep=0.7cm]{geometry}
\usepackage{graphicx}
\usepackage{amsmath,amssymb,amsfonts}
\usepackage{amsthm}
\usepackage{booktabs}
\usepackage{array}
\usepackage{xcolor}
\usepackage{bm}
\usepackage[font=small,labelfont=sc,labelsep=period,justification=justified,singlelinecheck=true]{caption}
\usepackage{microtype}
\usepackage{titlesec}
\usepackage{lettrine}
\usepackage{fancyhdr}
\usepackage[hidelinks]{hyperref}
\graphicspath{{Figures/}}
\renewcommand{\S}{\ensuremath{\mathsection}}  

\renewcommand{\thesection}{\arabic{section}}
\renewcommand{\thesubsection}{\thesection.\arabic{subsection}}
\numberwithin{equation}{section}
\titleformat{\section}{\centering\normalsize\bfseries}{\S\,\thesection.}{0.5em}{\MakeUppercase}
\titleformat{\subsection}{\centering\normalsize\bfseries}{\thesubsection.}{0.5em}{}
\titleformat{\subsubsection}[runin]{\normalsize\itshape}{\thesubsubsection.}{0.5em}{}[.]
\titleformat{\paragraph}[runin]{\normalsize\itshape}{}{0pt}{}
\titlespacing*{\section}{0pt}{16pt plus 3pt minus 2pt}{8pt plus 2pt}
\titlespacing*{\subsection}{0pt}{12pt plus 2pt minus 2pt}{6pt plus 1pt}
\titlespacing*{\paragraph}{\parindent}{4pt plus 1pt}{0.5em}

\fancypagestyle{plain}{\fancyhf{}\fancyfoot[C]{\footnotesize\thepage}}

\newcommand{\dd}{\mathrm{d}}
\newcommand{\e}{\mathrm{e}}
\newcommand{\MCJ}{M_{\mathrm{CJ}}}
\newcommand{\aCJ}{a_{\mathrm{CJ}}}
\newcommand{\ACJ}{A_{\mathrm{CJ}}}
\newcommand{\DCJ}{D_{\mathrm{CJ}}}
\newcommand{\Cr}{\mathcal C}
\newcommand{\lrec}{\ell_{\mathrm{rec}}}
\newcommand{\avg}[1]{\langle #1\rangle}

\begin{document}

\thispagestyle{plain}
\begin{center}
  {\Large\bfseries Speed selection of Chapman--Jouguet and overdriven detonations in fluctuating media\par}
  \vspace{14pt}
  {\normalsize\textsc{Prabakaran Rajamanickam}$^{1}$ \ and \ \textsc{Adam D. Weiss}$^{2}$\par}
  \vspace{6pt}
  {\footnotesize\itshape $^{1}$Department of Mathematics \& Statistics, University of Strathclyde, Glasgow G1 1XQ, United Kingdom\par}
  {\footnotesize\itshape $^{2}$ATA Engineering, Inc., San Diego, California 92128, USA\par}
  \vspace{3pt}
  {\small prabakaran.rajamanickam@strath.ac.uk\par}
  \vspace{6pt}
  {\small December 3, 2026\par}
  \vspace{14pt}
  \begin{minipage}{0.86\textwidth}\small\noindent\hspace{1.5em}A Chapman--Jouguet (CJ) detonation is isolated from the flow behind it by a sonic point. We develop a theory of CJ and weakly overdriven detonations in a medium with weak fluctuations, of amplitude $\varepsilon\ll1$ and length $\lambda$. The fluctuations may combine composition, entropy, acoustic and vortical modes, and each mode enters only through its speed and a few coefficients of the local CJ state. Because the Rayleigh line is tangent to the Hugoniot curve at the CJ point, a front pushed by its own products is overdriven only at second order, while its sonic point is lost at first order. The problem has two time scales, the time $\Pi$ in which the front crosses one wavelength and $\Pi/\varepsilon$, and two regions behind the front, of thickness $\varepsilon\lambda$ and $\lambda$. In the inner region the forward acoustic amplitude obeys an inviscid Burgers equation forced by the local CJ state, the front switches between sonic and supported states, and a flux identity fixes the mean overdrive. In the outer region the waves emitted by the front leave it at different speeds, so the products act as a delay line, and averaging gives an autonomous Burgers equation whose source is the derivative of a cross-correlation of the emitted fields. Its characteristics form a Hamiltonian system, and the long-time state of a CJ front is the separatrix through the global maximum, a sonic point of the averaged flow. When the potential has lower maxima, the front is supplied in stages, and weak shocks created by the source at the minima of the potential carry the last stage to the front. We find the following. (i) On times short compared with $\Pi/\varepsilon$, the mean speed is set by the zero-lag correlations of the fluctuations. (ii) On the slow time it changes by an amount set by the cross-correlation, at all lags, of the backward wave with the entropy and vortical velocity emitted by the front. (iii) For weakly oblique vortical modes the quasi-steady effect cancels by incompressibility, and a vortical--acoustic delay line replaces the entropy--acoustic one. (iv) Fuel fluctuations first slow a CJ front, by the fraction $\tfrac{3}{32}\mu^3\varepsilon^2R(0)$ of its speed, where $\varepsilon^2R(0)$ is the variance of the fuel content and $\mu=[Q/(Q+1)]^{1/2}$ with $Q$ the scaled heat release, and later accelerate it, within universal bounds; temperature fluctuations, acoustic waves and vortical fluctuations speed it up at once and permanently. (v) A front supported from behind by an overdrive of order $\varepsilon^2$ obeys the same equations. Below a critical overdrive, set by the correlation, the averaged sonic point shields the front and it travels at the speed of the CJ front; above it, the front is supported at all times and its speed is set by the correlation at the lag of the source of the support, which gives the limit of small overdrive of linear interaction analysis. (vi) With Zeldovich--Li\~n\'an--Dold kinetics, a reaction zone comparable with the inner region leaves the mean speeds unchanged, whereas one comparable with the outer region filters the fluctuations. Euler computations confirm the predictions, including both stages, the selection of the global maximum and the shielding of overdriven fronts.
  \vspace{6pt}

  \end{minipage}\par
  \vspace{12pt}
  \rule{0.2\textwidth}{0.4pt}\par
\end{center}
\vspace{6pt}

\section{Introduction}
\label{sec:intro}

\lettrine[lines=2,lhang=0.05,nindent=0.1em]{M}{any} fronts propagate at a speed fixed by a condition at a sonic or marginal point. The Chapman--Jouguet (CJ) detonation is the classical example~\cite{Williams1985}. A shock compresses and heats a reactive gas, the gas burns, and the products leave the front at exactly the local speed of sound. The sonic point isolates the front: no signal from behind can reach it, and its speed depends only on the medium ahead. In a uniform medium this is the end of the story. The question we ask is what happens when the medium ahead is not uniform but fluctuates, as a detonable mixture does when its fuel is incompletely mixed, when its temperature is stratified, when acoustic waves run ahead of the front, or when the gas ahead is turbulent.

The natural guess is that, when the fluctuations are long compared with the reaction zone, the front adjusts quasi-steadily and travels at the CJ speed of the mixture at its current position. In a companion paper~\cite{RajamanickamWeiss2026} we showed that this guess fails when the chemical energy \emph{decreases} in the direction of propagation. The products of the richer mixture are then at a higher pressure than the CJ state of the leaner mixture ahead. They push the front, which becomes overdriven and loses its sonic point, and forward characteristics carry the state of the rich products to the shock. For a small step in the fuel content, the overdrive is quadratic in the size of the step while the sonic point is lost at first order (Sec.~\ref{sec:CJ}). A slightly leaner medium therefore destroys the isolation of the front while leaving its speed almost unchanged. This is a property of the CJ point, at which the Rayleigh line is tangent to the Hugoniot curve, and not of the fuel: any small change of the state ahead that lowers the forward amplitude of the local CJ state has the same effect.

Let the state ahead fluctuate with a small relative amplitude $\varepsilon$ on a length $\lambda$, the wavelength or the correlation length, and let $M$ be the CJ speed of the mean mixture. The front meets the fluctuations with the period $\Pi$, the time in which a front moving at $M$ crosses one wavelength. In a fluctuating medium the loss of the sonic point happens during part of every period, and the front regains it during the rest. The quasi-steady sequence of local CJ states and the support by the products both change the mean speed of the front, $V=\avg{D}$, at second order in $\varepsilon$, so neither can be neglected. A third effect, also of second order, accumulates on the longer time $\Pi/\varepsilon$ and can change the sign of the speed change. The problem is therefore a multiple-scale problem, and we formulate it as one from the outset. For the scaled speed change $(V-M)/\varepsilon^2$ the limits $\varepsilon\to0$ and $t\to\infty$ do not commute.

The response of a detonation to weak disturbances ahead of it has been studied mainly by linear interaction analysis. The front is treated as a planar discontinuity that refracts a single Fourier mode of the Kov\'asznay decomposition~\cite{ChuKovasznay1958} into the modes of the products, and a random field is built by superposition, as in Ribner's analysis of nonreactive shocks~\cite{Ribner1954}. Jackson, Kapila and Hussaini~\cite{JacksonKapilaHussaini1990} considered a vorticity wave crossing a reacting shock. Huete, S\'anchez and Williams developed the theory for thin strong detonations crossing density perturbations~\cite{HueteSanchezWilliams2013}, and for small-scale vortical and entropic turbulence~\cite{HueteSanchezWilliams2014}, and Huete \emph{et al.}~\cite{Huete2017} for reacting shocks in isotropic vortical turbulence. Closest to the present work, Cuadra, Huete and Vera~\cite{Cuadra2020} applied the approach to random fluctuations of fuel content and obtained the change of the mean speed at second order, as a function of the overdrive. For weakly overdriven detonations they found an increase of the mean speed for every type of fluctuation, and for strongly overdriven ones a weak decrease when the fluctuations of equivalence ratio are dominated by those of heat release. These theories cover the same family of perturbations as the present one and are reliable for fronts whose overdrive is large compared with the perturbation. As the CJ condition is approached the acoustic perturbations behind the front grow without bound, and the theory of~\cite{Cuadra2020} is closed there by requiring that the mean flow behind the front remain sonic. The mechanisms described here lie outside a linear theory, because the state behind the front depends on the overdrive through a square root. The long-wave stability of planar reactive shocks has been studied for acoustically isolated fronts~\cite{HueteVera2019}.

Near the CJ condition the dynamics of the front has been analysed asymptotically in the limit of small heat release~\cite{ClavinWilliams2002,ClavinWilliams2009,ClavinWilliams2012,ClavinDenet2018,MartinezRuiz2020}, following the coupling of the lead shock, the reaction zone and the sonic point on a slow time~\cite{ClavinSearby2016}, and by weakly nonlinear theories that reduce the reactive Euler equations to forced Burgers or small-disturbance transonic equations~\cite{RosalesMajda1983,FariaKasimovRosales2015}, together with model equations of the same type~\cite{KasimovFariaRosales2013}. In these theories the forcing comes from the heat release in the reaction zone. Faster-than-CJ propagation has also been found when the energy release is concentrated in discrete sources, both in a Burgers analogue of the reactive Euler equations~\cite{MiHiggins2015} and in the Euler equations themselves~\cite{MiTimofeevHiggins2017,Mi2017,LiMiHiggins2015}, by up to $15\%$; it was traced to a generalised CJ condition at an averaged sonic point that is not in chemical equilibrium. Simulations with detailed hydrogen chemistry and continuous fluctuations of composition, periodic~\cite{WangChenChen2021,Wang2023} or random~\cite{Zhou2022,Ullman2024}, instead report mean speeds a few per cent below the CJ speed of the mean mixture, attributed to fuel left unburned behind the front. Periodic composition also synchronises the pulsations of unstable detonations~\cite{Ma2020,Kim2021,KasimovGoldin2021,GoldinKasimov2022}. Whether weak fluctuations speed a detonation up or slow it down has therefore remained open.

We develop the theory first for an arbitrary one-dimensional perturbation of the state ahead and specialise it to fluctuations of fuel content, of temperature, and to acoustic waves; we then extend it to vortical perturbations, in two and three dimensions, and to arbitrary combinations of modes. The front alternates between a sonic state, in which it emits forward characteristics, and a supported state, in which it absorbs them. Near the front the forward acoustic amplitude obeys a periodically forced inviscid Burgers equation, and an integral identity fixes the mean square of the acoustic support, and hence the mean overdrive. On times short compared with $\Pi/\varepsilon$ the mean speed is then set by the zero-lag correlations of the fluctuations. On longer times a second mechanism takes over. The entropy and the backward acoustic waves emitted by the front leave it at the speeds $c_*$ and $2c_*$, where $c_*$ is the sound speed of the CJ products of the mean mixture, so a forward characteristic, nearly at rest relative to the front, sees them with a lag that grows with its distance behind it: the products act as a delay line. Their correlation changes the forward amplitude at second order, and the change accumulates for the nearly resonant characteristics. Averaging gives an autonomous forced Burgers equation, whose characteristics form a Hamiltonian system with a potential built from the cross-correlation of the emitted entropy and backward wave. The long-time state is the separatrix through the global maximum of this potential. Where the potential has lower maxima, the characteristics focus at its minima, weak shocks form there, and the front is supplied in stages, at the level of each record maximum in turn, with the last step carried to the front by a shock. The global maximum is a sonic point of the averaged flow: the isolation that the front loses intermittently is recovered, on average, at a distance behind it fixed by the statistics of the medium ahead. Whether this slow change occurs depends on the type of perturbation: for a single type, it occurs if and only if the front emits entropy and backward waves in antiphase. Fuel fluctuations do so, and the front first slows down and later accelerates, by amounts bounded by universal values; temperature fluctuations and acoustic waves do not, and the front speeds up at once and keeps that speed. For weakly oblique vortical perturbations the quasi-steady effect cancels by incompressibility, and the vortical velocity left in the products takes the place of the entropy in the delay line. The approach to the final state is exponential or algebraic, and in a Hamilton--Jacobi formulation of the slow problem the selected state corresponds to the critical value of weak KAM theory.

The same equations describe weakly overdriven fronts, supported from behind, as by a piston, with an overdrive of order $\varepsilon^2$; only the condition far behind the front changes. In a uniform medium any support reaches the front. In a fluctuating medium the averaged sonic point shields the front from a support below a critical overdrive, of order $\varepsilon^2$ and set by the correlation, and the front then travels at the speed of the CJ front. Above it the front is supported at all times, the averaged sonic point disappears, and the speed is set by the correlation at the lag of the source of the support. In this regime the theory overlaps with linear interaction analysis, and gives its limit of small overdrive. A CJ front appears as the overdriven front whose source of forward waves, of zero amplitude, is placed by the dynamics at the global maximum.

Every result is tested against Euler computations with a thin reactive front, or against numerical solutions of the reduced equations (Sec.~\ref{sec:numerics}). Section~\ref{sec:formulation} states the problem and its scales. Section~\ref{sec:CJ} expands the jump conditions and the flow behind the front about the CJ state, to second order. Section~\ref{sec:multiscale} derives the inner and outer problems by the method of multiple scales and matches them, Secs.~\ref{sec:intermediate} and~\ref{sec:long} solve them for the intermediate and long-time states, Sec.~\ref{sec:examples} gives the examples, and Sec.~\ref{sec:vortical} extends the theory to weakly oblique vortical perturbations in two and three dimensions, and Sec.~\ref{sec:general} gives the mean speeds for arbitrary weak perturbations, in which all modes are present and correlated. Section~\ref{sec:overdriven} extends the theory to weakly overdriven fronts. Section~\ref{sec:numerics} gives the computations. Section~\ref{sec:zld} considers a reaction zone of finite length, comparable with the inner region or with the outer region, Sec.~\ref{sec:lia} relates the theory to linear interaction analysis, and Sec.~\ref{sec:discussion} summarises the results and their limitations.

\section{Formulation}
\label{sec:formulation}

\subsection{The front and the medium}

We use the units of~\cite{RajamanickamWeiss2026}: velocities are measured with the sound speed of the mean fresh gas, densities with its density, and pressures with its density times the square of its sound speed, so that the mean fresh gas has $\rho=1$, $p=1/\gamma$, $u=0$ and sound speed $1$. All species have the same molecular weight and specific heats, with ratio $\gamma$, so the composition affects only the chemical energy, measured by the fuel content $y$, scaled with its mean. The medium ahead of the front is a weakly perturbed uniform state. Its density, normal velocity, pressure and fuel content $\mathbf U_0=(\rho_0,u_0,p_0,y)$ are
\begin{equation}
\mathbf U_0=\bar{\mathbf U}_0+\varepsilon\sum_j\mathbf e_j\,f_j(x-\beta_jt), \qquad \avg{f_j}_j=0, \qquad \varepsilon\ll1,
\label{eq:profile}
\end{equation}
where $\bar{\mathbf U}_0=(1,0,1/\gamma,1)$ is the mean state, $\varepsilon$ the relative amplitude of the fluctuations, $\mathbf e_j$ the fixed direction of mode $j$ in the space of the four variables (for example, $\mathbf e=(0,0,0,1)$ for fuel content), $f_j$ its profile and $\beta_j$ its speed. Each term is one of the one-dimensional modes of a uniform gas at rest~\cite{ChuKovasznay1958,LandauLifshitz1987}: a fluctuation of composition or of entropy, frozen in the gas ($\beta_j=0$), or an acoustic wave travelling with $\beta_j=\pm1$. The velocity of the gas ahead is $(u_0,v_0,w_0)$, with $v_0$ and $w_0$ the transverse components along $y$ and $z$; in general $(u,v,w)$ denotes the velocity. Since the fluctuations depend only on $x$, transverse components $v_0(x)$ and $w_0(x)$ could only be shear waves frozen in the gas, that is, vortical modes with wavevector normal to the front; they cross a planar front unchanged and do not act on it, and we set them to zero. The remaining modes carry no vorticity. Vortical modes that act on the front vary along it, and lie outside this one-dimensional description. The local sound speed of the gas ahead is $c_0=(\gamma p_0/\rho_0)^{1/2}$, equal to $1$ in the mean state. The functions $f_j$ are periodic with wavelength $\lambda$, or statistically stationary with correlation length $\lambda$.

\emph{Averages.} We use two averages. For a single mode, $\avg{\cdot}_j$ denotes the average over its phase $x-\beta_jt$, over one wavelength for a periodic profile and over a long interval for a stationary one; this is the average in Eq.~\eqref{eq:profile}. The front, at $x_s(t)$, meets the signals $g_j(t)=f_j(x_s(t)-\beta_jt)$, and quantities seen by the front or behind it contain all the modes together. For these, $\avg{\cdot}$ denotes the average over time,
\begin{equation}
\avg{F}=\frac1{t_a}\int_t^{t+t_a}F(t')\,\dd t',
\label{eq:avg}
\end{equation}
over an interval $t_a$ long compared with the periods with which the front meets all the modes. In the analysis of the products, $t_a$ is also short compared with the slow time on which they evolve, so that $\avg{\cdot}$ is the average over the fast time at a fixed slow time. For a function of the phase of a single mode the two averages agree at leading order, since the front crosses that phase at the nearly uniform rate $M-\beta_j$; they differ at relative order $\varepsilon$, because the front spends longer where it is slower, and this difference enters the mean speed. The signals have the correlations
\begin{equation}
C_{jk}(\vartheta)=\avg{g_j(t)\,g_k(t+\vartheta \Pi)}
\label{eq:autocorr}
\end{equation}
taken with the average~\eqref{eq:avg}. Here
\begin{equation}
\Pi=\frac{\lambda}{M}
\label{eq:period}
\end{equation}
is the time the unperturbed front, $x_s=Mt$, with $M$ the CJ speed of the mean mixture given in Eq.~\eqref{eq:mu}, takes to cross one wavelength of gas at rest; we use it as the unit of time for every type of perturbation. A mode travelling at the speed $\beta_j$ is met with the period $\Pi_j=\lambda/(M-\beta_j)$, equal to $\Pi$ for modes frozen in the gas and to $M\Pi/(M\mp1)$ for acoustic waves, and at leading order $g_j(t)=f_j((M-\beta_j)t)$, since the actual front differs from $Mt$ by $O(\varepsilon\lambda)$. Two modes travelling at different speeds, $\beta_j\ne\beta_k$, are sampled by the front at different rates, $M-\beta_j$ and $M-\beta_k$, so the points of the two profiles seen at the same time drift apart, by a distance that grows linearly in time. For stationary random fluctuations whose cross-correlation in the medium, $\avg{f_j(x)f_k(x+r)}$, decays as $|r|\to\infty$, the time average of the product of the two signals therefore vanishes, $C_{jk}=0$, even if the two modes are correlated in the medium. For periodic fluctuations the product has a non-zero average only if a harmonic $n$ of mode $j$ and a harmonic $m$ of mode $k$ are met at the same frequency, $n(M-\beta_j)=m(M-\beta_k)$; for smooth profiles such resonances involve high harmonics, whose amplitudes are small, and for a pure cosine they do not arise. If the frequencies of two harmonics differ by $O(\varepsilon)$, their product varies on the slow time, and $C_{jk}$ becomes a slowly varying function of $T$: the results for the inner region below then hold with its current value, but the source of the outer problem depends on $T$; we do not consider this case further. Apart from these resonances, cross-correlations couple only modes travelling at the same speed. For a single mode we write $C_{jj}=R$; at leading order $R(\vartheta)=\avg{f_j(x)\,f_j(x+\vartheta\lambda \Pi/\Pi_j)}_j$, the autocorrelation of its profile, which for a frozen mode is $\avg{f_j(x)\,f_j(x+\vartheta\lambda)}_j$. The unit $\Pi$ enters the coefficients of the slow evolution, but not the mean speeds.

The heat-release parameter $Q=(\gamma^2-1)q/2$, with $q$ the heat of reaction per unit mass, refers to the mean mixture. A front of speed $D$ in a uniform state $\mathbf U_0$, across which the gas burns completely, moves relative to the gas ahead at $W=D-u_0$, with Mach number $m=W/c_0$. It leaves the products in the state~\cite{ZeldovichRaizer1966,Williams1985,RajamanickamWeiss2026}
\begin{gather}
\sigma_0 = c_0\,\frac{1+\gamma m^2-\mathcal R}{(\gamma+1)m}, \qquad \mathcal R=\big[(m^2-1)^2-4\tilde Qm^2\big]^{1/2},\nonumber\\
u=u_0+W-\sigma_0,\quad \rho=\frac{\rho_0W}{\sigma_0}, \quad p=p_0+\rho_0W(W-\sigma_0),
\label{eq:RH}
\end{gather}
where $\sigma_0$ is the speed of the products relative to the front and $\tilde Q=Qy/c_0^2$. The CJ state is $\mathcal R=0$, at which $\sigma_0$ equals the local sound speed~\cite{LandauLifshitz1987,ZeldovichRaizer1966}. The local CJ speed is
\begin{equation}
\DCJ(\mathbf U_0)=u_0+c_0\big(\tilde Q^{1/2}+(\tilde Q+1)^{1/2}\big),
\label{eq:MCJ}
\end{equation}
and for $D>\DCJ$ the flow behind the front is subsonic relative to it, and the front is said to be overdriven. For the mean state, $\DCJ=M$ with
\begin{equation}
M=Q^{1/2}+(Q+1)^{1/2},\qquad \mu=\left(\frac{Q}{Q+1}\right)^{1/2},
\label{eq:mu}
\end{equation}
so that $\mu\to1$ for strong detonations. For composition alone we write $\MCJ(y)=(Qy)^{1/2}+(Qy+1)^{1/2}$.

\begin{figure}[!tb]
\centering
\includegraphics[width=0.9\textwidth]{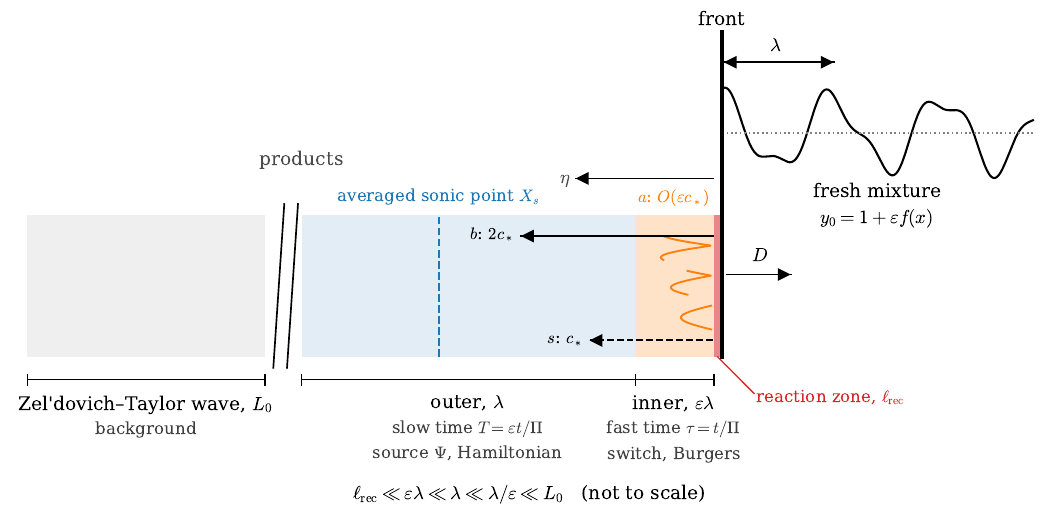}
\caption{Structure of the flow behind the front (not to scale). The front moves into the fresh medium, whose state fluctuates on the wavelength $\lambda$. Behind the thin reaction zone, the inner region, of thickness $\varepsilon\lambda$, contains the forward characteristics that move back and forth relative to the front at speeds of order $\varepsilon c_*$ during each period $\Pi$. Entropy and backward waves, emitted by the front with the phase of the fluctuation, leave it at $c_*$ and $2c_*$ and cross the outer region, of thickness $\lambda$, where their correlation acts on the forward amplitude over the slow time $\Pi/\varepsilon$. The averaged flow is sonic at a distance $X_s\lambda$ behind the front. The Zeldovich--Taylor wave forms the background on the much longer scale $L_0$.}
\label{fig:scales}
\end{figure}

\subsection{Scales}
\label{sec:scales}

We consider a CJ detonation of the mean mixture, travelling with Mach number $M$ into the medium~(\ref{eq:profile}). It was initiated at a closed end a distance $L_0$ behind the front. In the absence of fluctuations, $\varepsilon=0$, the products leave the front in the CJ state of the mean mixture, given by~(\ref{eq:RH}) with $D=M$ and $\mathcal R=0$. We denote by $c_*=(1+\gamma M^2)/[(\gamma+1)M]$ their sound speed; their velocity is $u_*=M-c_*$, since the products leave the CJ front at the sound speed. Relative to the front, disturbances in the products therefore travel with the speeds~\cite{LandauLifshitz1987}
\begin{equation}
u_*+c_*-M=0, \quad u_*-M=-c_*, \quad u_*-c_*-M=-2c_*,
\label{eq:charspeeds}
\end{equation}
along forward characteristics, particle paths and backward characteristics respectively. The forward characteristics run parallel to the front, which is therefore isolated from the products behind it. Entropy disturbances, carried by the particle paths, and backward acoustic disturbances leave the front at the different speeds $c_*$ and $2c_*$, both of order $c_*$.

The fluctuations change the state behind the front, and the front speed, by amounts of order $\varepsilon$. The speeds of particle paths and backward characteristics relative to the front change by the same small amount and therefore remain of order $c_*$. The speed of the forward characteristics, $u+c-D$, which vanishes for the CJ wave, becomes of order $\varepsilon c_*$. The scaling of the problem follows from this disparity. The front meets the fluctuations with periods of order $\Pi$, Eq.~\eqref{eq:period}. In each period, particle paths and backward characteristics carry the disturbances created at the front a distance of order $c_*\Pi$, which is comparable with $\lambda$. Behind the front, therefore, the entropy and the backward amplitude vary on the length scale $\lambda$. In the same period a forward characteristic moves relative to the front only a distance of order $\varepsilon c_*\Pi\sim\varepsilon\lambda$, and it needs a time of order $\Pi/\varepsilon$ to cross a distance $\lambda$.

The flow behind the front therefore has two regions. The speed $u+c-D=O(\varepsilon c_*)$ of the forward characteristics has no fixed sign: where it is positive they slowly overtake the front, and where it is negative they slowly fall behind. In the \emph{inner region}, of thickness $\varepsilon\lambda$, the forward characteristics reach the front, or recede from it, within a few periods, and this region evolves on the fast time $\Pi$. In the \emph{outer region}, of thickness $\lambda$, a forward characteristic needs many periods to reach the front, and on its way it crosses many wavelengths of the pattern laid down by the other two families; this region evolves on the slow time $\Pi/\varepsilon$.

We make two assumptions about the scales. First, we treat the front as a discontinuity, assuming that the reaction zone, of length $\lrec$, is thin compared with the inner region. Second, we neglect the Zeldovich--Taylor rarefaction behind the front. In the rarefaction $u+c=(x-x_w)/t$, where $x_w$ is the point of initiation, so at a distance $d$ behind the front the forward characteristics fall behind it with speed $u+c-D\simeq-Md/L_0$. Across the outer region, $d\sim\lambda$, we assume this to be small compared with the speed $\varepsilon c_*$ produced by the fluctuations, that is, $L_0\gg\lambda/\varepsilon$. We therefore assume the ordering
\begin{equation}
\lrec \ll \varepsilon\lambda \ll \lambda \ll \lambda/\varepsilon \ll L_0 .
\label{eq:limits}
\end{equation}
Since the front travels a distance $\lambda/\varepsilon$ in the slow time, the last inequality also ensures that the background flow changes little during the evolution described here. The structure is sketched in Fig.~\ref{fig:scales}.

\section{Expansion about the CJ state}
\label{sec:CJ}

This section collects the local results on which the rest of the paper rests. We describe the products by the forward and backward acoustic amplitudes and the entropy, and write the speed $\sigma_+$ of the forward characteristics relative to the front in terms of them (Sec.~\ref{sec:CJ}\,A). A change of the state ahead moves all three amplitudes of the CJ state at first order, through a few coefficients linked by the sonic identity~\eqref{eq:sonicid} (B). An overdriven front, by contrast, needs forward waves of amplitude $\Delta^{1/2}$ for an overdrive $\Delta$, Eq.~\eqref{eq:margin}: this consequence of the tangency at the CJ point is the origin of the support (C). Finally, along its characteristics the forward amplitude changes at second order through a term that is not an exact differential, Eq.~\eqref{eq:dasec}, which drives the slow evolution (D).

\subsection{Amplitudes and characteristic speed}

Let $(u_*,p_*,\rho_*,c_*)$ be the CJ state of the mean mixture. By Eq.~\eqref{eq:RH}, $\rho_*c_*=M$, $u_*=(M^2-1)/[(\gamma+1)M]=2\sqrt Q/(\gamma+1)$ and $c_*=(1+\gamma M^2)/[(\gamma+1)M]$. Throughout this paper $\delta$ denotes a departure from this state: $\delta u=u-u_*$, $\delta p=p-p_*$, $\delta c=c-c_*$, and $\delta D=D-M$ for the front speed. The entropy $s$ per unit mass is measured in units of the gas constant $R_g=c_p-c_v$, so that $s=(\gamma-1)^{-1}\ln(p/\rho^\gamma)$ up to a constant, and $\delta s$ is its departure from the value in the mean CJ products. We describe the state behind the front by the forward and backward acoustic amplitudes and the entropy,
\begin{equation}
a = \delta u+\frac{\delta p}{M}, \qquad b = \delta u-\frac{\delta p}{M}, \qquad \delta s .
\label{eq:ab}
\end{equation}
All three vanish in the mean CJ products. Forward characteristics have $\dd x/\dd t=u+c$, and along them $\dd p+\rho c\,\dd u=0$ wherever the gas does not react; backward characteristics have $\dd x/\dd t=u-c$, and along them $\dd p-\rho c\,\dd u=0$. In linear acoustics about the mean CJ state, $a$ is constant along forward characteristics and $b$ along backward ones, whatever the entropy perturbation.

The speed of a forward characteristic relative to the front is, to first order in the departures,
\begin{align}
\sigma_+\equiv u+c-D = \delta u+\delta c-\delta D= \tfrac12\Gamma\,a+\big(1-\tfrac12\Gamma\big)\,b + c_s\,\delta s - \delta D,
\label{eq:sigma}
\end{align}
where
\begin{equation}
\Gamma=1+\frac{\rho}{c}\left(\frac{\partial c}{\partial\rho}\right)_{\!s}=\frac{\gamma+1}{2}
\label{eq:Gamma}
\end{equation}
is the Landau derivative~\cite{LandauLifshitz1987}. In a forward simple wave, $b=0$ and $a=2\,\delta u$, so that $\delta(u+c)=\Gamma\,\delta u$: $\Gamma$ measures how much a forward wave speeds up with its own amplitude, and it controls the nonlinear steepening of the forward waves. In Eq.~\eqref{eq:sigma} we have used $\delta u=(a+b)/2$, $\delta p=M(a-b)/2$ and
\begin{equation}
\delta c = \left(\frac{\partial c}{\partial p}\right)_{\!s}\delta p + \left(\frac{\partial c}{\partial s}\right)_{\!p}\delta s = \frac{\gamma-1}{4}\,(a-b) + c_s\,\delta s .
\label{eq:dc}
\end{equation}
For a perfect gas, $c\propto p^{(\gamma-1)/2\gamma}\,\e^{(\gamma-1)s/2\gamma}$, so that
\begin{equation}
\rho_*c_*\left(\frac{\partial c}{\partial p}\right)_{\!s} = \frac{\gamma-1}{2}, \qquad c_s\equiv\left(\frac{\partial c}{\partial s}\right)_{\!p} = \frac{\gamma-1}{2\gamma}\,c_* .
\end{equation}

\subsection{The CJ states of nearby upstream states}

Let $\aCJ$, $b_{\mathrm{CJ}}$ and $s_{\mathrm{CJ}}$ denote the values of $a$, $b$ and $\delta s$ in the products of the CJ front of a uniform upstream state $\mathbf U_0$, given by Eq.~\eqref{eq:RH} with $\mathcal R=0$. They vanish for the mean state. For the perturbed state~\eqref{eq:profile} we write, to first order,
\begin{gather}
\DCJ=M+\varepsilon\sum_jD'_jg_j,\qquad \aCJ=\varepsilon\sum_ja'_jg_j,\qquad
b_{\mathrm{CJ}}=\varepsilon\sum_jb'_jg_j,\qquad s_{\mathrm{CJ}}=\varepsilon\sum_js'_jg_j,
\label{eq:localCJ}
\end{gather}
where the primes denote derivatives along $\mathbf e_j$ at the mean state; we also need the second derivatives $D''_{jk}$ of $\DCJ$. These coefficients carry all the information about the type of perturbation that the theory needs: a change of the upstream state moves all three amplitudes of the CJ state at the same order. Every CJ state is sonic, so $\sigma_+=0$ for each of them. Since $\delta D=\DCJ-M$ there, Eq.~\eqref{eq:sigma} gives, for each mode,
\begin{equation}
\tfrac12\Gamma\,a'_j+\big(1-\tfrac12\Gamma\big)\,b'_j+c_s\,s'_j=D'_j .
\label{eq:sonicid}
\end{equation}
For composition, $\mathbf e=(0,0,0,1)$, Eq.~\eqref{eq:RH} gives $D'=\MCJ'=M\mu/2$ and
\begin{gather}
a' = \frac{\sqrt Q\,(2+\mu)}{\gamma+1}, \qquad
b' = -\frac{\sqrt Q\,\mu}{\gamma+1},\qquad
s' = \frac{\gamma\mu\,(M^2-1)}{(\gamma-1)(1+\gamma M^2)};
\label{eq:primes}
\end{gather}
other perturbations enter through their own coefficients. Only the product of $s'_j$ with derivatives with respect to entropy enters the results, so the units of entropy do not matter.

\subsection{Overdrive at a fixed upstream state}

Now let the front run faster than the local CJ speed, at $D=\DCJ+\Delta$ with $\Delta\ll1$, into a fixed upstream state close to the mean one. The overdrive $\Delta$ is measured from the local CJ speed, so that $\delta D=[\DCJ-M]+\Delta$. We give the expansion for the mean upstream state; for a nearby state its coefficients change by $O(\varepsilon)$, which gives errors $O(\varepsilon\Delta)$. The quantity $\mathcal R$ of Eq.~\eqref{eq:RH} vanishes at the CJ point, and since $\dd\mathcal R^2/\dd D=4D(D^2-1-2Q)$ with $D^2-1=2\sqrt{Q}\,D$ there, $\mathcal R^2\simeq8M\sqrt{Q(Q+1)}\,\Delta$. Expanding Eq.~\eqref{eq:RH} about the local CJ state, the velocity behind the front exceeds its local CJ value by $\mathcal R/[(\gamma+1)M]+O(\Delta)$, and the pressure exceeds its local CJ value by $u_*\Delta$ plus $M$ times the velocity excess. The entropy follows most simply from the Hugoniot relation, which gives exactly $(T/\gamma)\,\dd s=\tfrac12(1-1/\rho)^2\,\dd(D^2)$ at a fixed upstream state, with $T=c^2$ in the present units. Collecting terms, the amplitudes exceed their local CJ values by
\begin{gather}
a-\aCJ=\alpha\,\Delta^{1/2}+\frac{3M^2+1}{(\gamma+1)M^2}\,\Delta,\qquad
b-b_{\mathrm{CJ}}=-\frac{u_*}{M}\,\Delta,\qquad \delta s-s_{\mathrm{CJ}}=\frac{\gamma u_*^2}{Mc_*^2}\,\Delta,
\label{eq:overdrive}
\end{gather}
with errors $O(\Delta^{3/2})$ and $O(\varepsilon\Delta)$, where
\begin{equation}
\alpha=\frac{4\sqrt2}{\gamma+1}\,\frac{[Q(Q+1)]^{1/4}}{M^{1/2}} .
\label{eq:alpha}
\end{equation}
Only the forward amplitude changes at order $\Delta^{1/2}$. The backward amplitude and the entropy change at order $\Delta$; for the entropy this is Jouguet's rule, that the entropy is stationary, and minimal, along the Hugoniot curve at the CJ point.

The sonic margin follows by inserting the state in Eq.~\eqref{eq:sigma}. Write $a=\aCJ+[a-\aCJ]$, and similarly for $b$, $\delta s$ and $\delta D$. The local CJ parts cancel by Eqs.~\eqref{eq:localCJ} and~\eqref{eq:sonicid}, leaving
\begin{equation}
\sigma_+=\tfrac12\Gamma\big[a-\aCJ\big]+\big(1-\tfrac12\Gamma\big)\big[b-b_{\mathrm{CJ}}\big]
+c_s\big[\delta s-s_{\mathrm{CJ}}\big]-\Delta+O(\varepsilon^2).
\label{eq:sigmalocal}
\end{equation}
By Eq.~\eqref{eq:overdrive} only the first term is of order $\Delta^{1/2}$, so that
\begin{equation}
\sigma_+=\tfrac12\Gamma\,\big[a-\aCJ\big]=\tfrac12\Gamma\alpha\,\Delta^{1/2}
\label{eq:margin}
\end{equation}
to leading order. Conversely, forward waves arriving with an amplitude $a-\aCJ$ above the local CJ value overdrive the front by $\Delta=[a-\aCJ]^2/\alpha^2$.

\emph{A step.} The simplest supported front combines the two results. Let the upstream state change abruptly from the mean state to $\bar{\mathbf U}_0+\delta\,\mathbf e_j$, with uniform products at the mean CJ state behind the front. The forward waves arriving at the front have $a=0$, whereas the CJ state ahead has $\aCJ=a'_j\delta$. If $a'_j\delta<0$, the arriving amplitude exceeds the local CJ value by $|a'_j\delta|$, and by Eq.~\eqref{eq:margin} the front is overdriven by $\Delta=(a'_j/\alpha)^2\delta^2$; if $a'_j\delta>0$ it remains sonic. For a fall in fuel content from $1$ to $1-\delta$, $\Delta=C_2\delta^2$ with
\begin{equation}
C_2=\left(\frac{a'}{\alpha}\right)^2 = \frac{M\mu\,(2+\mu)^2}{32}.
\label{eq:C2}
\end{equation}
For $\gamma=1.4$ and $M=5$, $C_2=1.2324$. Solving the Riemann problem of~\cite{RajamanickamWeiss2026} numerically for $\delta$ between $10^{-3}$ and $10^{-1}$ gives the coefficient $1.233$. For every type of perturbation the overdrive is quadratic in $\delta$, while the sonic margin $\tfrac12\Gamma|a'_j\delta|$ is linear: a small step destroys the isolation of the front at first order but changes its speed only at second order. This property of the CJ point, at which the Rayleigh line is tangent to the Hugoniot curve, underlies everything that follows.

\subsection{Second-order change of the forward amplitude}
\label{sec:secondorder}

In linear acoustics $a$ is constant along forward characteristics. At second order it is not, and this change is what drives the slow evolution of the forward amplitude. Along a forward characteristic in unreacting gas the compatibility relation $\dd p+\rho c\,\dd u=0$ holds exactly, so that $\dd u=-\dd p/\rho c$. Since $\dd a=\dd u+\dd p/M$ by Eq.~\eqref{eq:ab}, the change of $a$ along the characteristic is, exactly,
\begin{equation}
\dd a=\Big(\frac1M-\frac1{\rho c}\Big)\,\dd p .
\label{eq:daexact}
\end{equation}
Here and below, $\dd$ denotes an increment along the characteristic, while $\delta$ denotes, as before, a departure from the mean CJ state; since $p_*$ is constant, $\dd p=\dd(\delta p)$. The bracket in the expression for $\dd a$ vanishes in the mean CJ products, where $\rho c=\rho_*c_*=M$. Writing $\rho c=M+\delta(\rho c)$,
\begin{equation}
\dd a\simeq\frac{\delta(\rho c)}{M^2}\,\dd p ,
\label{eq:da}
\end{equation}
which is quadratic in the departures, since both $\delta(\rho c)$ and $\dd p$ are of first order. The impedance of a perfect gas is $\rho c=(\gamma p\rho)^{1/2}\propto p^{(\gamma+1)/2\gamma}\,\e^{-(\gamma-1)s/2\gamma}$, so that
\begin{equation}
\frac{\delta(\rho c)}{M}=\frac{\gamma+1}{2\gamma}\,\frac{\delta p}{p_*}-\frac{\gamma-1}{2\gamma}\,\delta s ,
\label{eq:dimp}
\end{equation}
and Eq.~\eqref{eq:da} splits into two parts.

The pressure part is $\dd a=[(\gamma+1)/(2\gamma p_*M)]\,\delta p\,\dd p$, an exact differential since $\delta p\,\dd p=\dd\big(\tfrac12\delta p^2\big)$, with $p_*$ constant. It integrates to $(\gamma+1)\,\delta p^2/(4\gamma p_*M)$, which is of order $\varepsilon^2$ and depends only on the current value of $\delta p$: its net change over a period vanishes, so it oscillates but does not accumulate.

The entropy part is $\dd a=-[(\gamma-1)/(2\gamma M)]\,\delta s\,\dd p$. To evaluate $\dd p$ along the characteristic we may use the first-order relations, in which $a$ is constant and $\delta p=M(a-b)/2$; hence $\dd p=-\tfrac12M\,\dd b$, and
\begin{equation}
\dd a=\frac{\gamma-1}{4\gamma}\,\delta s\,\dd b .
\label{eq:dasec}
\end{equation}
This part is not an exact differential, because $\delta s$ and $b$ are independent fields: the entropy is carried by the particle paths and the backward amplitude by the backward characteristics. Since the forward characteristic is crossed by both, its state traces a curve in the $(b,\delta s)$ plane, and over one period of the forcing $a$ changes by $(\gamma-1)/4\gamma$ times the area enclosed by that curve. The area vanishes if $b$ and $\delta s$ vary in phase along the characteristic, and is greatest when they are in quadrature. Since the front emits both with the phase of the fluctuations but they leave it at different speeds, $c_*$ and $2c_*$, a characteristic at a distance $\eta$ behind the front sees them with a phase lag that grows with $\eta$. The change per period is therefore a definite function of $\eta$, of second order; it accumulates over many periods. A forward characteristic thus gains or loses amplitude when backward waves cross it in gas whose entropy differs from that of the mean CJ products.

\section{Multiscale analysis}
\label{sec:multiscale}

This section reduces the Euler equations behind the front to two scalar problems for the forward amplitude. Near the front, an inner problem on the fast time, Eq.~\eqref{eq:inner}, describes how the front switches between sonic and supported states; whatever its solution, the identity~\eqref{eq:identity} fixes the mean overdrive. Farther behind, an outer problem on the slow time, Eq.~\eqref{eq:outer}, describes how the forward amplitude accumulates the correlation of the fields emitted by the front. Matching the two gives the mean speed, Eq.~\eqref{eq:Vgeneral}, in terms of the zero-lag correlations of the fluctuations and of a single number, $A_\infty$, supplied by the outer problem.

The three fields behind the front behave very differently. The backward amplitude and the entropy are carried away from the front at speeds $2c_*$ and $c_*$, and at first order they keep the values they received there; they are therefore known once the motion of the front is known. The forward amplitude is the only field that has to be determined. Its characteristics move relative to the front at the slow speed $\sigma_+=O(\varepsilon)$, and along them $a$ changes at second order through Eq.~\eqref{eq:da}. A straightforward expansion in powers of $\varepsilon$ therefore fails in two ways. Near the front, where the forward characteristics reach or leave the front within a period, the slow drift and the forcing by the front are of the same order and cannot be separated. Farther behind, the second-order change of $a$ accumulates over many periods, so that the second-order correction grows in proportion to time and becomes as large as the first-order term after a time of order $\Pi/\varepsilon$. These are the inner and outer regions of Sec.~\ref{sec:scales}. We treat the first by rescaling distance and the second by the method of multiple scales, and connect the two by matching.

Let $\eta=x_s(t)-x\ge0$ be the distance behind the front at $x_s(t)$. We write
\begin{gather}
a = \varepsilon a_rA, \qquad \tau=\frac t\Pi, \qquad \xi=\frac{\eta}{\varepsilon\lambda},\qquad
T=\frac{\varepsilon t}{\Pi}, \qquad X=\varepsilon\xi ,
\label{eq:scaled}
\end{gather}
where $a_r>0$ is a reference amplitude, chosen for convenience. The forward amplitude of the local CJ state, Eq.~\eqref{eq:localCJ}, scaled in the same way, is
\begin{equation}
\ACJ(\tau)=\frac{\aCJ}{\varepsilon a_r}=\sum_j\frac{a'_j}{a_r}\,g_j ;
\label{eq:phi}
\end{equation}
it depends on time only, through the signals met by the front, and it forces the inner problem. For a single mode we take $a_r=|a'_j|$, so that $\ACJ=\pm g_j$. The inner region has $\xi=O(1)$ and is described on the fast time $\tau$; the outer region has $X=O(1)$ and is described on both $\tau$ and the slow time $T$.

\subsection{Euler equations in characteristic form}

Behind the thin front the gas does not react, and the Euler equations can be written as transport along the three families of characteristics~\cite{LandauLifshitz1987,ZeldovichRaizer1966}: $\dd p+\rho c\,\dd u=0$ along $\dd x/\dd t=u+c$, $\dd p-\rho c\,\dd u=0$ along $\dd x/\dd t=u-c$, and $\dd s=0$ along $\dd x/\dd t=u$. In the frame of the front, $\partial_x=-\partial_\eta$ and $\partial_t|_x=\partial_t|_\eta+D\,\partial_\eta$, and in terms of the amplitudes~\eqref{eq:ab} these relations read
\begin{gather}
\big(\partial_t-\sigma_+\,\partial_\eta\big)\,a = \Big(\frac1M-\frac1{\rho c}\Big)\big(\partial_t-\sigma_+\,\partial_\eta\big)\,p, \label{eq:char1}\\
\big(\partial_t+\sigma_-\,\partial_\eta\big)\,b = -\Big(\frac1M-\frac1{\rho c}\Big)\big(\partial_t+\sigma_-\,\partial_\eta\big)\,p, \label{eq:char2}\\
\big(\partial_t+\sigma_0\,\partial_\eta\big)\,s = 0, \label{eq:char3}
\end{gather}
where $\sigma_+=u+c-D$, $\sigma_-=D-u+c$ and $\sigma_0=D-u$ are the speeds at which the three families move relative to the front, towards it for $\sigma_+>0$ and away from it for $\sigma_->0$ and $\sigma_0>0$. Equation~\eqref{eq:char1} is Eq.~\eqref{eq:daexact} written as a partial differential equation. The state is recovered from $u=u_*+\tfrac12(a+b)$, $p=p_*+\tfrac12M(a-b)$ and $s$, and $\rho c$ is a function of $p$ and $s$. No approximation has been made.

\emph{Conditions at the front.} The front moves supersonically into the fresh mixture, so the state behind it is fixed by the jump conditions~\eqref{eq:RH} in terms of $D$ and $y_0(x_s)$. The backward waves and the entropy always leave the front, since $\sigma_->0$ and $\sigma_0>0$, and the values they leave with are given by Eq.~\eqref{eq:overdrive}: since $\Delta=O(\varepsilon^2)$, they are those of the local CJ state with errors $O(\varepsilon^2)$, whether or not the front is supported. One more condition determines $D$. If $\sigma_+>0$ at the front, forward characteristics arrive and supply $a$, which fixes $\Delta$ through Eq.~\eqref{eq:overdrive}; otherwise the front is at the local CJ state, with $\sigma_+=0$.

\subsection{First-order fields}

We expand
\begin{gather}
a=\varepsilon a_rA+\varepsilon^2a_2+\dots,\qquad b=\varepsilon b_1+\varepsilon^2b_2+\dots,\nonumber\\
\delta s=\varepsilon s_1+\varepsilon^2s_2+\dots,\qquad D=M+\varepsilon D_1+\varepsilon^2D_2+\dots,
\label{eq:expand}
\end{gather}
with $D_1=\sum_jD'_jg_j$ and $D_2=\tfrac12\sum_{jk}D''_{jk}g_jg_k+\Delta/\varepsilon^2$. The right-hand sides of Eqs.~\eqref{eq:char2} and~\eqref{eq:char3} are of second order, and $\sigma_-=2c_*+O(\varepsilon)$, $\sigma_0=c_*+O(\varepsilon)$. At first order, therefore, the backward amplitude and the entropy keep the values they had when they left the front, a time $\eta/2c_*$ and $\eta/c_*$ earlier:
\begin{equation}
b_1=\sum_jb'_j\,g_j\Big(t-\frac{\eta}{2c_*}\Big),\qquad s_1=\sum_js'_j\,g_j\Big(t-\frac{\eta}{c_*}\Big),
\label{eq:b1s1}
\end{equation}
by Eq.~\eqref{eq:localCJ} and $x_s=Mt+O(\varepsilon\lambda)$. These fields vary on the period $\Pi$ and the wavelength $\lambda$, and they do not depend on $A$. By Eq.~\eqref{eq:sigma}, the speed of the forward characteristics is $\sigma_+=\varepsilon\sigma_1+\varepsilon^2\sigma_2+\dots$ with
\begin{equation}
\sigma_1=\tfrac12\Gamma\,a_rA+\big(1-\tfrac12\Gamma\big)\,b_1+c_s\,s_1-D_1,
\label{eq:sigma1}
\end{equation}
while $\sigma_2$ contains the terms quadratic in the first-order fields and $-D_2$.

\subsection{The inner problem}
\label{sec:inner}

In the inner region, $\eta=\varepsilon\lambda\xi$ with $\xi=O(1)$, and the backward waves and the entropy have left the front a time $O(\varepsilon \Pi)$ earlier. By Eq.~\eqref{eq:b1s1}, $b_1$ and $s_1$ take their values at the front, $b_1=\sum_jb'_jg_j(t)+O(\varepsilon)$ and $s_1=\sum_js'_jg_j(t)+O(\varepsilon)$, and Eq.~\eqref{eq:sigma1} becomes, by the sonic identity~\eqref{eq:sonicid},
\begin{equation}
\sigma_1=\tfrac12\Gamma\,a_r\big[A-\ACJ(\tau)\big]+O(\varepsilon).
\label{eq:sigma1inner}
\end{equation}
The forward characteristics thus move towards the front where their amplitude exceeds the local CJ value, and away from it where it falls short. In the inner variables the operator on the left of Eq.~\eqref{eq:char1} is
\begin{equation*}
\partial_t-\sigma_+\partial_\eta=\frac1\Pi\Big[\partial_{\tau}-\frac{\Pi\sigma_1}{\lambda}\,\partial_\xi+O(\varepsilon)\Big],
\end{equation*}
and its two terms are of the same order, whereas the right-hand side of Eq.~\eqref{eq:char1} is smaller by a factor $\varepsilon$. A characteristic stays in the inner region for a time of order $\Pi$ before it reaches the front or passes into the outer region, so this small right-hand side has no time to accumulate. At leading order the characteristics satisfy
\begin{gather}
\frac{\dd\xi}{\dd\tau} = -\kappa\,\big[A-\ACJ(\tau)\big], \qquad \frac{\dd A}{\dd\tau}=0,\qquad
\kappa=\frac{\Gamma a_rT}{2\lambda},
\label{eq:drift}
\end{gather}
that is,
\begin{equation}
\boxed{\frac{\partial A}{\partial\tau} - \kappa\,\big[A-\ACJ(\tau)\big]\frac{\partial A}{\partial\xi}=0, \qquad \xi>0.}
\label{eq:inner}
\end{equation}
This is an inviscid Burgers equation in which the amplitude is carried towards the front at the speed $\kappa(A-\ACJ)$; the minus sign arises because $\xi$ increases away from the front. The speed is proportional to the excess of the amplitude over its local CJ value: it has a part proportional to the amplitude itself, whose coefficient $\kappa$ contains the Landau derivative $\Gamma$, and a part that depends on time only, set by the medium ahead. Since $\ACJ$ does not depend on $\xi$, Eq.~\eqref{eq:inner} can be written in conservation form,
\begin{equation}
\frac{\partial A}{\partial\tau} - \kappa\,\frac{\partial}{\partial\xi}\Big(\tfrac12A^2-\ACJ A\Big)=0,
\label{eq:innercons}
\end{equation}
which is the form that remains valid across shocks, although none forms in the inner region, as we show below.

\begin{figure}[!tb]
\centering
\includegraphics[width=0.85\textwidth]{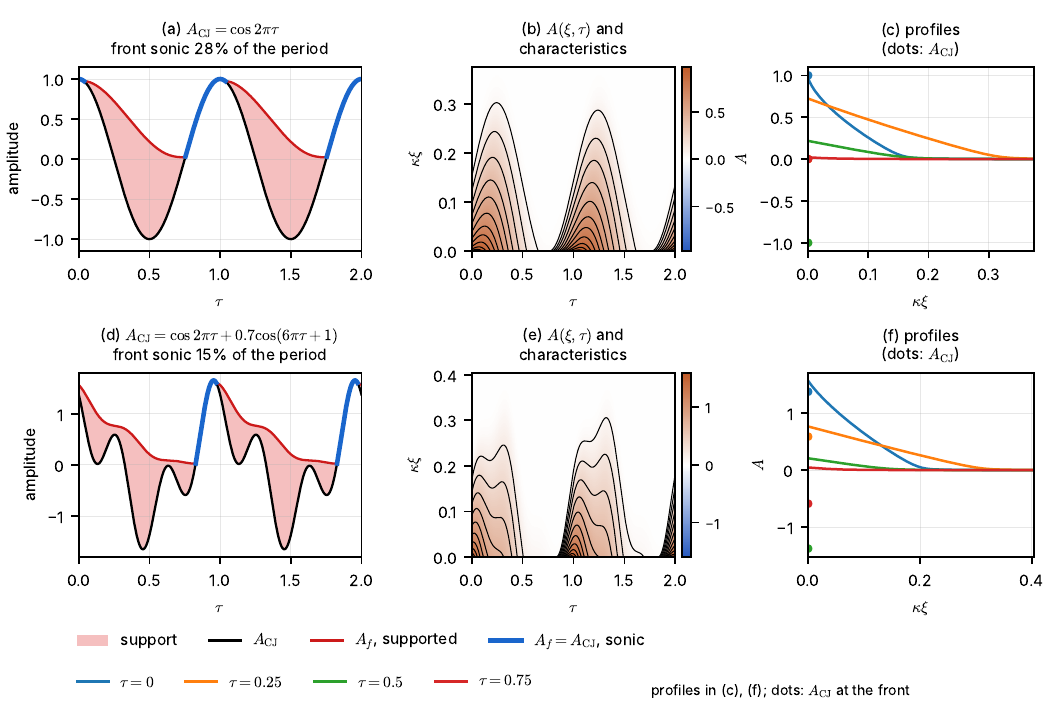}
\caption{The inner solution, Eq.~\eqref{eq:inner}, with $A_\infty=0$, for $\ACJ=\cos2\pi\tau$ (top row) and $\ACJ=\cos2\pi\tau+0.7\cos(6\pi\tau+1)$ (bottom row), over two periods. Left: the local CJ value $\ACJ$ (black), the amplitude $A_f$ at the front (red), the support $A_f-\ACJ$ (shaded) and the intervals in which the front is sonic (blue bars); the mean square of the support equals $\avg{\ACJ^2}$ in both cases, Eq.~\eqref{eq:identity}. Centre: the amplitude $A(\xi,\tau)$ in the plane of distance behind the front against time, with the forward characteristics emitted while the front is sonic; each is emitted with $A=\ACJ$, moves away from the front and returns to support it. Right: profiles of $A$ at four phases of one period; the dots mark $\ACJ$ at the front. The characteristics do not cross, and no shock forms, even with three rises per period.}
\label{fig:fan}
\end{figure}

\emph{The front as a switch.} The condition at $\xi=0$ follows from the conditions at the front, and the front is in one of two states. (i) \emph{Supported}: if forward characteristics arrive with $A>\ACJ$, the front takes their amplitude, $A_f=A(0^+,\tau)$. Its forward amplitude then exceeds the local CJ value by $a-\aCJ=\varepsilon a_r(A_f-\ACJ)$, and by Eq.~\eqref{eq:margin} it is overdriven by
\begin{equation}
\Delta=C_2\varepsilon^2(A_f-\ACJ)^2 ,\qquad C_2=\frac{a_r^2}{\alpha^2};
\label{eq:Dsupp}
\end{equation}
it has no sonic point. (ii) \emph{Sonic}: if the arriving characteristics have $A\le\ACJ$, or none arrive, the front is at the local CJ state, and it emits characteristics with $A=\ACJ$, which move away from it. The two cases together give the front speed
\begin{equation}
D=\DCJ+C_2\varepsilon^2(A_f-\ACJ)_+^2 ,
\label{eq:Dswitch}
\end{equation}
where $(z)_+=\max(z,0)$ denotes the positive part, so that the overdrive vanishes whenever the front is sonic.

\emph{An identity.} Let the inner solution be periodic in $\tau$, or, when it is forced by modes met with incommensurate periods or by a stationary random signal, statistically stationary, with characteristics arriving from the outer region at a constant amplitude $A_\infty\ge0$. Integrate Eq.~\eqref{eq:innercons} over $\xi$ and average over time with Eq.~\eqref{eq:avg}. The flux at large $\xi$ averages to $-\tfrac12\kappa A_\infty^2$, because $\avg{\ACJ}=0$ at leading order. At the front the flux is $\tfrac12\kappa \ACJ^2$ when the front is sonic and $\tfrac12\kappa[\ACJ^2-(A_f-\ACJ)^2]$ when it is supported. The two averages are equal in the stationary state, so
\begin{equation}
\boxed{\avg{(A_f-\ACJ)_+^2} = \avg{\ACJ^2}+A_\infty^2 ,}
\label{eq:identity}
\end{equation}
for any waveform and any type of perturbation. The slow time enters the inner problem only through $A_\infty$, and since the inner solution adjusts to a stationary state within a few periods, it is quasi-steady with respect to $T$.

\emph{No shocks in the inner region.} A shock forms in an inviscid Burgers equation only if the gradient $\varpi_\xi=\partial A/\partial\xi$ becomes unbounded. Differentiating Eq.~\eqref{eq:inner} with respect to $\xi$ and following a characteristic, $\dd\xi/\dd\tau=-\kappa(A-\ACJ)$, gives, because $\ACJ$ does not depend on $\xi$,
\begin{equation}
\frac{\dd \varpi_\xi}{\dd\tau}=\kappa \varpi_\xi^2,\qquad
\varpi_\xi(\tau)=\frac{\varpi_{\xi0}}{1-\kappa \varpi_{\xi0}(\tau-\tau_0)} .
\label{eq:riccati}
\end{equation}
If $\varpi_{\xi0}>0$, that is, if $A$ increases away from the front, then $\varpi_\xi$ becomes infinite at $\tau_b=\tau_0+1/\kappa \varpi_{\xi0}$ and a shock forms, as in a sound wave of finite amplitude~\cite[\S102]{LandauLifshitz1987}. If $\varpi_{\xi0}\le0$, $\varpi_\xi$ stays negative and decays like $-1/\kappa\tau$: the profile flattens and never steepens. Everything that enters the inner region has $\varpi_\xi\le0$. The characteristics emitted by the sonic front leave with $A=\ACJ(\tau_e)$ and $\varpi_\xi=-1/\kappa(\tau-\tau_e)$, a centred expansion fan; equivalently, $\partial\xi/\partial\tau_e=-\kappa\,\ACJ'(\tau_e)(\tau-\tau_e)\le0$ because the front emits only while $\ACJ$ is non-decreasing, so no two of them cross. Those arriving from the outer region carry the constant amplitude $A_\infty$, with $\varpi_\xi=0$, and the initial state is uniform. While the front is supported, characteristics only leave. Hence $A$ is non-increasing in $\xi$ at all times, for every waveform, and the inner solution is a smooth expansion fan: the bottom row of Fig.~\ref{fig:fan}, with three rises per period, shows characteristics that are shuttled back and forth but never cross. The large gradients seen at the front are the centre of the fan, $\varpi_\xi\to-\infty$ at emission, not shocks. A shock would need a positive gradient supplied from outside the front's own emission, and nothing in the inner problem supplies one: Eq.~\eqref{eq:inner} has no source.

\subsection{The outer problem}
\label{sec:outer}

In the outer region, $\eta=\lambda X$ with $X=O(1)$. A forward characteristic now moves relative to the front by $O(\varepsilon\lambda)$ in a period, and it is crossed during that period by a full wavelength of the backward waves and the entropy, Eq.~\eqref{eq:b1s1}. We take $\tau=t/\Pi$ as the fast time and $T=\varepsilon t/\Pi$ as the slow time, so that $\partial_t=\Pi^{-1}(\partial_\tau+\varepsilon\partial_T)$, and expand $A=A_0(X,\tau,T)+\varepsilon A_1(X,\tau,T)+\dots$. On the left of Eq.~\eqref{eq:char1}, $\sigma_+\partial_\eta a=\varepsilon^2a_r\sigma_1\partial_XA/\lambda$. On the right, $(1/M-1/\rho c)\simeq\delta(\rho c)/M^2$ is of first order and $\partial_tp$ is of first order; the term $\sigma_+\partial_\eta p$ is smaller by a further factor $\varepsilon$. Dividing by $\varepsilon a'/\Pi$ and collecting powers of $\varepsilon$,
\begin{gather}
O(1):\quad \partial_\tau A_0=0, \label{eq:O1}\\
O(\varepsilon):\quad \partial_\tau A_1+\partial_T A_0-\frac{\Pi\sigma_1}{\lambda}\,\partial_XA_0=\frac{\Pi}{\varepsilon^2a_r}\,\frac{\delta(\rho c)}{M^2}\,\partial_tp. \label{eq:Oeps}
\end{gather}
By Eq.~\eqref{eq:O1}, $A_0=A_0(X,T)$ does not depend on the fast time. The right-hand side of Eq.~\eqref{eq:Oeps} is periodic in $\tau$, or quasi-periodic when modes with several speeds are present, and $A_1$ remains bounded only if the average~\eqref{eq:avg} of the remaining terms vanishes; this solvability condition determines the slow evolution of $A_0$. We evaluate the mean of each term.

On the left, $\Pi\sigma_1/\lambda=\kappa A_0+\Pi[(1-\tfrac12\Gamma)b_1+c_ss_1-D_1]/\lambda$. The bracket has zero mean at leading order, because $\avg{f_j}_j=0$, and $\partial_XA_0$ does not depend on $\tau$, so the mean of the left-hand side is $\partial_T A_0-\kappa A_0\,\partial_XA_0$. In the inner region the bracket cancelled against the other terms of $\sigma_1$ by the sonic identity; here it does not, because $b_1$ and $s_1$ have left the front at different times, but it contributes only to the bounded oscillation $A_1$.

On the right, $\partial_tp=\tfrac12M\,\partial_t(a-b)=-\tfrac12M\varepsilon\,\partial_tb_1+O(\varepsilon^2)$, because $A_0$ does not depend on $\tau$. With Eq.~\eqref{eq:dimp}, $\delta(\rho c)$ has a pressure part and an entropy part. The pressure part gives terms in $A_0\,\partial_tb_1$ and $b_1\partial_tb_1=\partial_t(\tfrac12b_1^2)$, both with zero mean: this is the exact differential of Sec.~\ref{sec:secondorder}. The entropy part gives $[(\gamma-1)/4\gamma]\,\varepsilon^2s_1\,\partial_tb_1$, which is Eq.~\eqref{eq:dasec}. By Eq.~\eqref{eq:b1s1}, with $\ell=\eta/2c_*$,
\begin{equation}
\avg{s_1\partial_tb_1}=\sum_{jk}s'_jb'_k\avg{g_j(t-2\ell)\,\dot g_k(t-\ell)}=-\frac1\Pi\,\Cr'(\theta X),
\label{eq:corr}
\end{equation}
where
\begin{equation}
\Cr(\vartheta)=-\sum_{jk}s'_jb'_k\,C_{jk}(\vartheta)=-\avg{s_{\mathrm{CJ}}(t)\,b_{\mathrm{CJ}}(t+\vartheta \Pi)}/\varepsilon^2
\label{eq:Cr}
\end{equation}
is minus the cross-correlation of the entropy and the backward amplitude emitted by the front. The lag between the two seen at distance $\eta$ is the difference of their travel times from the front, $\eta/c_*-\eta/2c_*=\eta/2c_*$, which corresponds to the lag $\vartheta=\theta X$, in periods, with
\begin{equation}
\theta=\frac{\lambda}{2c_*\Pi},
\label{eq:theta}
\end{equation}
that is, $\theta=M/2c_*=(\gamma+1)M^2/2(1+\gamma M^2)$. The solvability condition is
\begin{equation}
\boxed{\frac{\partial A_0}{\partial T} - \kappa A_0\,\frac{\partial A_0}{\partial X} = \Psi(X)\equiv-\nu\,\Cr'(\theta X),}
\label{eq:outer}
\end{equation}
with
\begin{equation}
\nu=\frac{\gamma-1}{4\gamma a_r}.
\label{eq:nu}
\end{equation}
Equation~\eqref{eq:outer} is an autonomous Burgers equation with a steady source, and the type of perturbation enters it only through $\Cr$. Characteristics with $A_0>0$ move towards the front. The source is the time average of the rate at which area is enclosed in the $(b,\delta s)$ plane, Sec.~\ref{sec:secondorder}: it is the derivative of the correlation between the entropy and the backward wave at the lag $\theta X$, and it vanishes where $\Cr'$ does. The medium ahead acts on the products only through this correlation: the products are a delay line, which samples the signals emitted by the front at two different times. We write $A$ for $A_0$ when no confusion can arise.

\emph{Shocks.} Equation~\eqref{eq:outer} is a Burgers equation, and as in the inner problem a shock forms where the gradient $\varpi_X=\partial A/\partial X$ becomes unbounded; since $X=\varepsilon\xi$, it is related to the gradient of the inner problem by $\varpi_X=\varepsilon^{-1}\varpi_\xi$. Differentiating Eq.~\eqref{eq:outer} with respect to $X$ and following a characteristic, $\dd X/\dd T=-\kappa A$, gives
\begin{equation}
\frac{\dd\varpi_X}{\dd T}=\kappa\varpi_X^2+\Psi'(X).
\label{eq:riccatiX}
\end{equation}
Unlike the inner problem, the outer problem has a source, and where $\Psi'>0$ it drives $\varpi_X$ positive, that is, it makes $A$ increase with $X$, so that the characteristics, which move at $-\kappa A$, converge; $\varpi_X$ is then infinite after a finite time and a shock forms. The conservation form $\partial_TA-\partial_X(-\tfrac12\kappa A^2)=\Psi$ gives the jump condition~\cite{Whitham1974}: a shock moves at the mean of the characteristic speeds on either side,
\begin{equation}
\frac{\dd X_{\rm sh}}{\dd T}=-\tfrac12\kappa(A_L+A_R),
\label{eq:RH2}
\end{equation}
where $A_L<A_R$ are the amplitudes on its front and far sides, the inequality being the entropy condition for the concave flux $-\tfrac12\kappa A^2$, and its position follows from the rule of equal areas~\cite[\S102]{LandauLifshitz1987}. These are weak shocks of the Landau--Whitham type, but they differ in origin: there the discontinuity develops from a prescribed waveform that steepens freely, whereas here it is created by the source $\Psi$, which focuses the characteristics where $\Psi'>0$ and goes on feeding the shock after it forms.

\subsection{Matching}
\label{sec:matching}

The inner and outer descriptions overlap where $\varepsilon\ll X\ll1$, that is, $1\ll\xi\ll1/\varepsilon$. There the source of Eq.~\eqref{eq:outer} changes $A$ by a negligible amount during the few periods that a characteristic spends in the inner region, and the forcing $\ACJ$ of Eq.~\eqref{eq:drift} displaces a characteristic by only $O(1)$ in $\xi$ per period, which is negligible on the outer scale. Two cases arise, according to the sign of the outer amplitude near the front.

If $A_0(0^+,T)\ge0$, outer characteristics drift towards the front and enter the inner region. For $\xi\gg1$ they have not yet interacted with the front, so the inner solution there takes the value they carry, and the matching condition is
\begin{equation}
A(\xi\to\infty,\tau)=A_0(0^+,T)\equiv A_\infty(T).
\label{eq:match}
\end{equation}
The inner periodic solution then satisfies the identity~\eqref{eq:identity} with this $A_\infty$, which is constant on the fast time.

If $A_0(0^+,T)<0$, outer characteristics drift away from the front, and the outer problem needs a boundary value at $X=0$, supplied by the characteristics that leave the inner region. A characteristic of amplitude $A$ drifts, on average over a period, at $\dd\xi/\dd\tau=-\kappa A$ by Eq.~\eqref{eq:drift}; only those emitted with $A=\ACJ<0$ escape. Since the front emits only while $\ACJ\ge0$ (Sec.~\ref{sec:intermediate}), no emitted characteristic escapes, and the outer problem receives the marginal level, $A_0(0,T)=0$.

\subsection{The mean speed}
\label{sec:meanspeed}

The mean speed is the distance travelled divided by the time taken, that is, the time average $V=\avg{D}$ of the front speed, Eq.~\eqref{eq:avg}. By Eq.~\eqref{eq:Dswitch} the front speed is the local CJ speed plus the overdrive,
\begin{equation}
D=\DCJ+\Delta,\qquad \Delta=C_2\varepsilon^2(A_f-\ACJ)_+^2,
\label{eq:Dsplit}
\end{equation}
so the mean speed has two parts, $V=\avg{\DCJ}+\avg{\Delta}$.

\emph{Local CJ speeds.} The first part is the speed that the front would have if it always travelled at the CJ speed of the gas it is entering. Expanding $\DCJ$ to second order with Eq.~\eqref{eq:localCJ},
\begin{equation}
\avg{\DCJ}=M+\varepsilon\sum_jD'_j\avg{g_j}+\tfrac12\varepsilon^2\sum_{jk}D''_{jk}C_{jk}(0)+O(\varepsilon^3).
\label{eq:V1}
\end{equation}
The time averages of the signals do not vanish at second order, although $\avg{f_j}_j=0$, because the front spends longer where it is slower: the phase $x_s-\beta_jt$ of mode $j$ advances at the rate $D-\beta_j$, so that $\avg{g_j}=-\varepsilon\sum_kD'_kC_{jk}(0)/(M-\beta_j)$. Hence
\begin{equation}
\avg{\DCJ}=M+\varepsilon^2S,\qquad
S=\sum_{jk}\Big(\tfrac12D''_{jk}-\frac{D'_jD'_k}{M-\beta_j}\Big)C_{jk}(0).
\label{eq:qs}
\end{equation}
The first term of $S$ comes from the curvature of the local CJ speed as a function of the upstream state, and the second from the time bias; $S$ is the speed change of a quasi-steady sequence of local CJ states.

\emph{Support.} The second part is the mean overdrive, which arises when the products push the front, the mechanism identified for a step in fuel content in~\cite{RajamanickamWeiss2026}. By Eq.~\eqref{eq:Dsplit} and the identity~\eqref{eq:identity},
\begin{equation}
\avg{\Delta}=C_2\varepsilon^2\big[\avg{\ACJ^2}+A_\infty^2\big]=\frac{\varepsilon^2}{\alpha^2}\sum_{jk}a'_ja'_kC_{jk}(0)+C_2\varepsilon^2A_\infty^2,
\label{eq:support}
\end{equation}
since $C_2\avg{\ACJ^2}=\avg{\aCJ^2}/\varepsilon^2\alpha^2$ by Eqs.~\eqref{eq:phi} and~\eqref{eq:Dsupp}. The first term is the support by the forward waves that the front itself emits while it is sonic and that return to it, and it depends only on the zero-lag correlations of the forward amplitude of the local CJ state. The second is the support by the forward waves that arrive from the outer region.

Adding the two parts,
\begin{equation}
\boxed{V=\avg{D}=M+\varepsilon^2\Big[S+\frac{1}{\alpha^2}\sum_{jk}a'_ja'_kC_{jk}(0)\Big]+C_2\varepsilon^2A_\infty^2(T).}
\label{eq:Vgeneral}
\end{equation}
Everything in Eq.~\eqref{eq:Vgeneral} is fixed by the coefficients of the local CJ state and the zero-lag correlations of the fluctuations, except $A_\infty$, the amplitude of the forward waves that reach the inner region from the outer region. It is supplied by the outer problem and changes only on the slow time $T$, so the mean speed evolves in two stages. If the products behind the front are initially at the mean CJ state, $A_\infty=0$ on times short compared with $\Pi/\varepsilon$, and the front travels at what we call the intermediate speed (Sec.~\ref{sec:intermediate}). On the slow time the outer problem may raise $A_\infty$ to a final value, which gives the long-time speed (Sec.~\ref{sec:long}).

\emph{Terms of the next order.} The following enter the solvability condition only at the next order, for $A_1$: (1) the displacement $x_s-Mt=O(\varepsilon\lambda)$ of the front, which biases the time averages of the signals $g_j$; (2) $D_2$, which contains the mean overdrive and the curvature of $\DCJ$; (3) the quadratic terms in $\sigma_2$ and the $O(\varepsilon)$ corrections to $\sigma_-$ and $\sigma_0$, which shift the phases in Eq.~\eqref{eq:b1s1} by $O(\varepsilon)$; (4) $b_2$ and $s_2$, including the $O(\Delta)$ terms of Eq.~\eqref{eq:overdrive}. Each changes the speed of the forward characteristics by a relative amount of order $\varepsilon$, and so displaces a characteristic by $O(\varepsilon)$ in $X$ over the slow time. The displacement of the front does enter the mean speed at $O(\varepsilon^2)$, but through the harmonic mean in Eq.~\eqref{eq:V1}, not through the dynamics of $A$. These corrections, which we have not computed, account for the differences of relative order $\varepsilon$ found in the computations of Sec.~\ref{sec:numerics}.

\section{The intermediate state}
\label{sec:intermediate}

When the products behind the front start at the mean CJ state, $A=0$ initially in the outer region, and on times short compared with $\Pi/\varepsilon$ no characteristic from the outer region has yet changed its amplitude enough to reach the front: $A_\infty=0$, and Eq.~\eqref{eq:Vgeneral} gives the intermediate speed
\begin{equation}
V_{\mathrm{int}}=M+\varepsilon^2\Big[S+\frac{1}{\alpha^2}\sum_{jk}a'_ja'_kC_{jk}(0)\Big].
\label{eq:Vint}
\end{equation}
The intermediate speed is set by the zero-lag correlations of the signals met by the front, through the coefficients of the local CJ state alone. The quasi-steady part $S$ and the support have opposite signs in the examples of Sec.~\ref{sec:examples}, and the support is always positive.

For $\ACJ=\cos2\pi\tau$, Eq.~\eqref{eq:drift} can be integrated in closed form (Fig.~\ref{fig:fan}). The front is sonic only while $\ACJ$ rises from its mean to its maximum, a quarter of each period. The characteristics emitted then move away from the front and return after the maximum, supporting it until $\ACJ$ next passes its mean. No characteristic is emitted below the mean level, so none escapes.

Two properties of this solution hold for any waveform. First, the front cannot be sonic while $\ACJ$ decreases: the characteristic it emitted last then carries an amplitude larger than the current $\ACJ$, and returns at once. Second, it cannot be sonic while $\ACJ$ is below its mean. The characteristics that arrive from the outer region carry $A=0$, and those emitted by the front carry the value of $\ACJ$ at emission; if the front emits only while $\ACJ\ge0$, every characteristic near it has $A\ge0$ and supports it whenever $\ACJ<0$, which is consistent. More generally, with characteristics arriving at the amplitude $A_\infty$, the front cannot be sonic while $\ACJ<A_\infty$. The front is therefore sonic only during the part of the period in which $\ACJ$ is non-decreasing and above its mean. For the cosine, the sawtooth with a slow rise and the square wave it is sonic throughout this part: a quarter, a half and a half of the period. In general it is sonic during only some of it, because characteristics emitted earlier may still be returning: for $\ACJ=\cos2\pi\tau+0.5\sin4\pi\tau$ the front is sonic during $0.27$ of the period, whereas $\ACJ$ rises above its mean during $0.33$. The numerical solutions of Eq.~\eqref{eq:innercons} for the periodic waveforms of Table~\ref{tab:innercheck} confirm both properties. No characteristic is therefore emitted below the mean, and none escapes to the outer region.

\section{The long-time state}
\label{sec:long}

On the slow time the outer problem supplies $A_\infty$. We write its characteristics as a Hamiltonian system and describe their phase portraits (Sec.~\ref{sec:hamilton}); follow the evolution from rest, in which the characteristics focus, shocks form, and the front is supplied at the level of each record maximum of the potential in turn until it reaches that of the global maximum (Sec.~\ref{sec:selection}); and then show that the end of this evolution is the steady state through the global maximum (Sec.~\ref{sec:steady}). This gives the long-time speed, Eq.~\eqref{eq:Vlong}, and the criterion~\eqref{eq:sbcrit} for a slow change; the section ends with the approach to the long-time state and a Hamilton--Jacobi interpretation of the selection.

\subsection{Characteristics and the potential}
\label{sec:hamilton}

\begin{figure}[!tb]
\centering
\includegraphics[width=\textwidth]{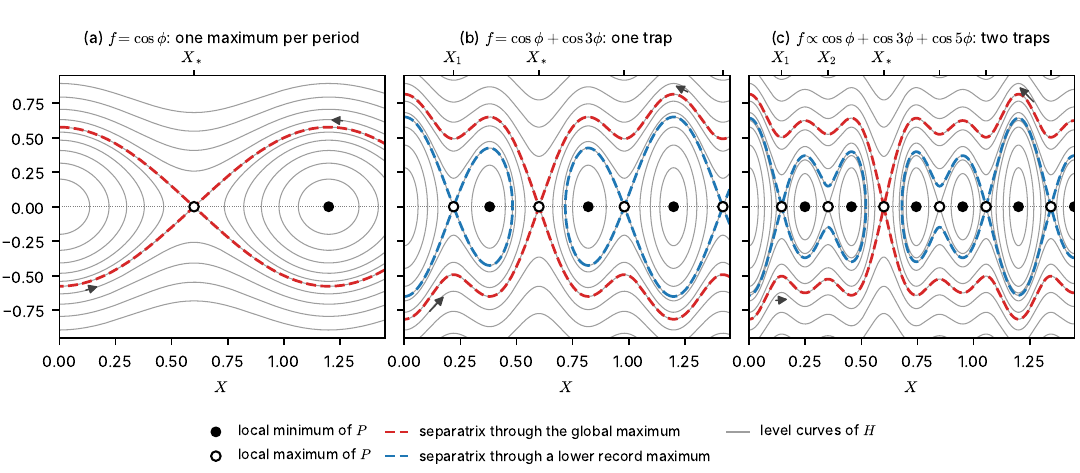}
\caption{Phase portraits of the outer problem, Eq.~\eqref{eq:hamsys}, for fuel fluctuations with $\gamma=1.4$ and $M=5$: level curves of $H$ in the plane $(X,A)$; characteristics with $A>0$ move towards the front $X=0$ (arrows). Filled dots: local minima of $P$; open dots: local maxima, labelled at the top; $X_*$ is the first global maximum, $X_1$ and $X_2$ lower local maxima. Dashed: the separatrices through the global maximum (red) and through a lower local maximum that is a record (blue). (a) $f=\cos\phi$: one maximum per period, $X_*=0.6$. (b) $f=\cos\phi+\cos3\phi$, one trap: a lower maximum at $X_1=0.22$ and a well with its minimum at $X=0.38$ between it and $X_*=0.6$. (c) $f\propto\cos\phi+\cos3\phi+\cos5\phi$, normalised to unit variance, two traps: maxima at $X_1=0.144$, $X_2=0.351$ and $X_*=0.6$, with wells whose minima are at $X=0.249$ and $0.456$; $X_2$ is not a record. In (b) and (c) the pattern repeats with period $1/\theta=1.2$ and is symmetric about $X_*$, so the maxima beyond $X_*$ do not affect the front.}
\label{fig:phase}
\end{figure}

The characteristics of Eq.~\eqref{eq:outer} satisfy
\begin{equation}
\frac{\dd X}{\dd T}=-\kappa A, \qquad \frac{\dd A}{\dd T}=\Psi(X),
\label{eq:hamsys}
\end{equation}
a Hamiltonian system with
\begin{gather}
H=\tfrac12\kappa A^2+P(X),\qquad
P(X)=\int_0^X\Psi\,\dd X=\frac{\nu}{\theta}\big[\Cr(0)-\Cr(\theta X)\big].
\label{eq:H}
\end{gather}
Each characteristic keeps its energy $H$ and moves on a level curve of $H$ in the plane $(X,A)$ (Fig.~\ref{fig:phase}). A characteristic with $A>0$ moves towards the front, one with $A<0$ away from it. The potential $P$ vanishes at the front and is periodic, with the period $1/\theta$ of the correlation $\Cr$; its local maxima lie where $\Cr$ has local minima, and its local minima where $\Cr$ has local maxima, the front itself being one of them. Around a local minimum of $P$ the level curves are closed: the characteristics circulate, moving towards the front where $A>0$ and away from it where $A<0$. At a local maximum they separate. The level curve through a local maximum, the separatrix, divides the characteristics that pass over it from those that are turned back, and a characteristic is trapped in a well when its energy is below the maxima on both sides.

A characteristic reaches the front if its energy exceeds $P$ at every local maximum between it and the front; otherwise it is turned back at the first maximum that is too high. It arrives with the amplitude $A_f=(2H/\kappa)^{1/2}$, since $P=0$ at the front. In particular, a characteristic released at rest at $X_0$ has $H=P(X_0)$, and it reaches the front if and only if $P(X)<P(X_0)$ for all $X<X_0$: if $P(X_0)$ is a record value of $P$, counted from the front. We call a local maximum of $P$ a record if it is higher than every local maximum between it and the front. In Fig.~\ref{fig:phase}(a) the only record is the global maximum, at $X_*=0.6$, and every characteristic released at rest between the front and $X_*$ reaches the front; in (b) the maximum at $X_1=0.22$ is a record, with $A^2=2P/\kappa=0.423$, and so is the global maximum, with $0.665$; in (c) the records are $X_1=0.144$, with $0.412$, and $X_*$, with $0.665$, whereas $X_2$ is lower than $X_1$ and is not. The part of the line $A=0$ from which characteristics reach the front, the catchment, is the interval $0<X_0<X_1$ together with a narrow interval near $X_*$ outside the separatrix through $X_1$; the part of the wells that lies inside the separatrices is trapped.

\subsection{Evolution from rest and selection}
\label{sec:selection}
\label{sec:transition}

\begin{figure}[!tb]
\centering
\includegraphics[width=\textwidth,height=0.62\textheight,keepaspectratio]{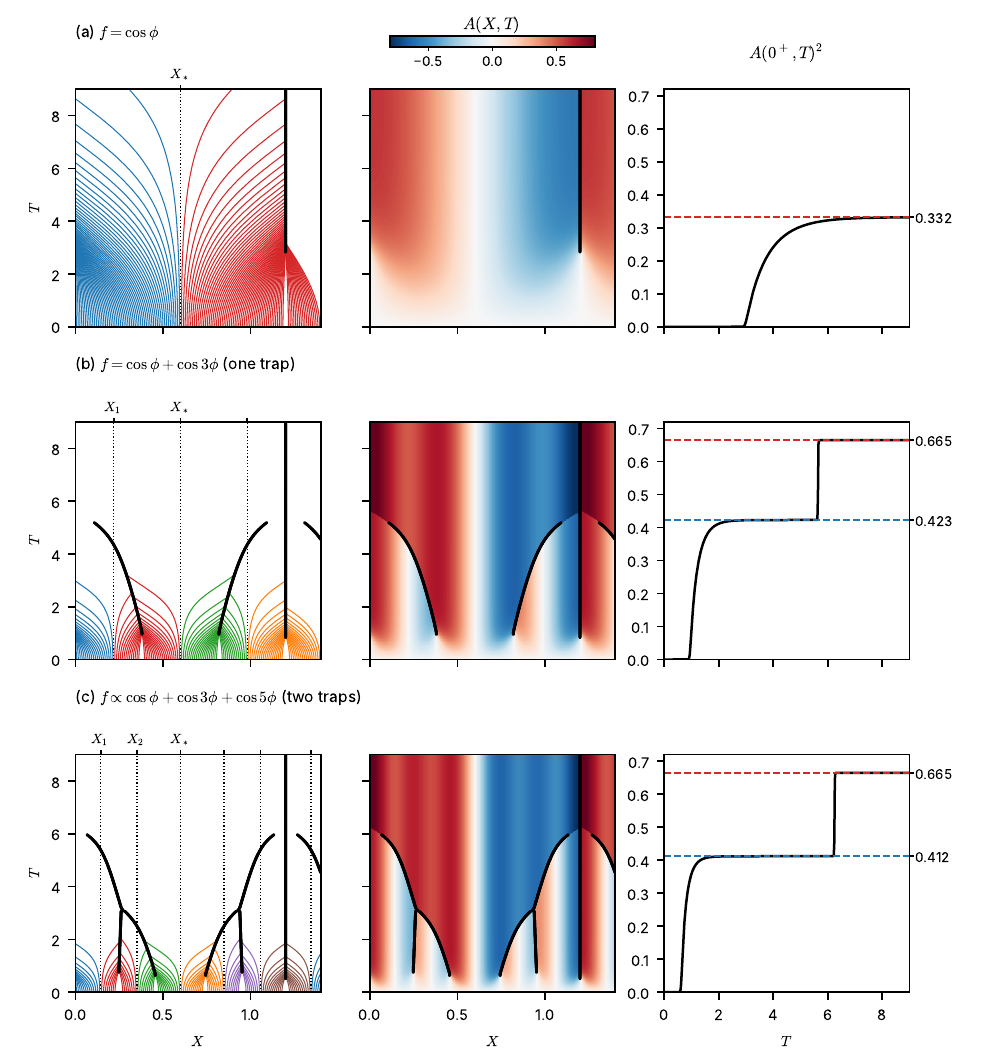}
\caption{Evolution of the outer solution from $A=0$ for the three potentials of Fig.~\ref{fig:phase} (conservative upwind scheme, $4800$ cells on $0\le X\le2.4$): (a) $f=\cos\phi$; (b) $f=\cos\phi+\cos3\phi$; (c) $f\propto\cos\phi+\cos3\phi+\cos5\phi$. Left: characteristics released at rest in the plane $(X,T)$. A characteristic changes colour at each local maximum of $P$ (dotted, labelled at the top), so that its colour shows the interval in which it was released. Each characteristic is drawn up to the shock or the front, where it ends. Black: shocks. Centre: the amplitude $A(X,T)$, with the shocks in black. Right: the amplitude $A(0^+,T)^2$ reaching the front, with the levels $2P/\kappa$ at the record maxima (dashed, values on the right): $0.332$ in (a), $0.423$ and $0.665$ in (b), $0.412$ and $0.665$ in (c). Shocks form at each local minimum of $P$ at $T_0=\pi/2\Omega$ (Eq.~\eqref{eq:T0}). In (a) the shock at $X=1.2$ stands. In (b) and (c) the shocks behind the global maximum are mirror images of those in front of it and do not reach the front; the shock of the well in front of it travels to the front and its arrival, at $T\simeq5.7$ in (b) and $T\simeq6.3$ in (c), is the step of $A(0^+,T)^2$. In (c) the two shocks in front of $X_*$ merge at $T\simeq3.1$.}
\label{fig:outer}
\end{figure}

Suppose that the products are initially at the mean CJ state, $A=0$, so that every characteristic starts at rest. Figure~\ref{fig:outer} shows the solution of Eq.~\eqref{eq:outer} for the three potentials of Fig.~\ref{fig:phase}: the characteristics in the plane $(X,T)$, the amplitude $A(X,T)$, and the amplitude $A(0^+,T)^2$ that reaches the front.

\emph{Focusing.} Two features are common to all three cases. Near a local minimum $X_m$ of $P$ the characteristics oscillate, $\ddot X=-\kappa P'(X)\simeq-\Omega^2(X-X_m)$ with $\Omega^2=\kappa P''(X_m)$. Released at rest from $X_0$ they follow $X-X_m=(X_0-X_m)\cos\Omega T$, so that $\partial X/\partial X_0=\cos\Omega T$ vanishes at
\begin{equation}
T_0=\frac{\pi}{2\Omega}
\label{eq:T0}
\end{equation}
for all of them at once: at a quarter period every characteristic released in the well arrives at $X_m$, those from the front side with $A<0$ and those from the far side with $A>0$. This is also the time of the first gradient catastrophe. Linearising Eq.~\eqref{eq:riccatiX}, in which $\Psi'=P''$, about the minimum gives $\varpi_X=(\Omega/\kappa)\tan\Omega T$, which becomes infinite at $T_0$. At the front, which is a local minimum, it is the arrival of the first characteristics. At every other local minimum it is the formation of a shock: the gradient $\varpi_X$ grows without bound there because the source $P''>0$ drives it positive, Eq.~\eqref{eq:riccatiX}, and the focus opens, beyond the linear range, into a cusp whose two sides are the characteristics that came from either side of the well. The shock is the only place where these two families meet. In the characteristic flow itself they never mix, since a separatrix is invariant; at the shock the characteristics from both sides end.

\emph{One maximum per period (Fig.~\ref{fig:outer}a).} For a cosine, $P=P(X_*)\,[1-\cos(2\pi\theta X)]/2$ has a single maximum per period, and the minima at the front and at $X=1.2$ are alike, with $\Omega=0.53$. A characteristic released at $X_0<X_*$ reaches the front at the time
\begin{equation}
T(X_0)=\int_0^{X_0}\frac{\dd X}{\{2\kappa[P(X_0)-P(X)]\}^{1/2}},
\label{eq:tarr}
\end{equation}
with $A_\infty^2=2P(X_0)/\kappa$, which is the period relation of a pendulum:
\begin{gather}
\frac{A_\infty}{A_\infty(\infty)}=k \quad\text{with}\quad \mathsf K(k)=\frac{\pi}{2}\frac{T}{T_0}\quad(T>T_0),\qquad
T_0=\frac{1}{2\sqrt2\,\theta\,[\kappa P(X_*)]^{1/2}},
\label{eq:pendulum}
\end{gather}
and $A_\infty=0$ for $T<T_0$; $\mathsf K$ is the complete elliptic integral of the first kind and $T_0$ is Eq.~\eqref{eq:T0}, equal to $2.97$ for fuel fluctuations with $\gamma=1.4$ and $M=5$: the transition begins after about $3/\varepsilon$ periods. Characteristics released further back arrive later, so $A_\infty$ rises monotonically as $(T-T_0)^{1/2}$ to its final value, $A_\infty^2=2P(X_*)/\kappa=0.332$, with no shock between the front and $X_*$. At $X=1.2$ the focus at $T_0$ forms a standing shock, with $A_R=-A_L$ because the well is symmetric, which persists and does not reach the front: the characteristics behind $X_*$ are turned back there.

\emph{One trap (Fig.~\ref{fig:outer}b).} With a lower local maximum at $X_1$ the front is supplied in two stages. Characteristics released between the front and $X_1$ arrive first, and $A(0^+,T)^2$ rises, from $T_0=0.94$, to the level of $X_1$, $0.423$, within $1\%$ by $T=2.3$, and stalls there. Those released between $X_1$ and $X_*$ are of three kinds. Those with $P(X_0)<P(X_1)$, for $X_0<0.48$ in the well, are turned back by the lower barrier and are trapped. Those with $P(X_0)>P(X_1)$, nearer $X_*$, cross it, slowly because they pass close to it, and arrive later at levels up to $0.665$. They do not arrive in order of $X_0$: the arrival time is $4.5$ for $X_0=0.49$, falls to $3.4$ at $X_0=0.54$ and diverges as $X_0\to X_*$, so characteristics cross. The crossing begins in the well, at its minimum $X=0.38$, where $T_0=1.04$ with $\Omega=1.51$. Trapped and untrapped characteristics focus together there, because the time to reach the minimum varies little with the amplitude, from $1.03$ to $1.06$ for $0.34\le X_0\le0.46$ and $1.14$ at $X_0=0.49$, and grows without limit only as $X_0\to X_1$ or $X_*$, where characteristics linger near the maxima. The numerical gradient exceeds $60$ at $T=0.96$. The two families of the shock are not alike. The far wall of the well rises to the global maximum but the front-side wall only to $X_1$, so the characteristics from the far side carry more energy, $A_R>|A_L|$ ($0.62$ against $0.39$ at $T=2$), and the Rankine--Hugoniot speed, Eq.~\eqref{eq:RH2}, is negative: the shock moves towards the front, which a symmetric well, like that at $X=1.2$, does not allow. The numerical shock speed agrees with Eq.~\eqref{eq:RH2}; the mean difference over $1.4<T<5.2$ is $0.0086$, $0.0045$ and $0.0026$ for $1200$, $2400$ and $4800$ cells, against a mean speed of $0.07$. The states on its two sides carry the energies of the two maxima, $H\simeq P(X_1)$ on the front side and $H\simeq P(X_*)$ on the far side; they are fed by characteristics released close to $X_1$ and to $X_*$, which spend a long time near them. The shock is strong at first, with a jump in $A$ of about $0.9$, passes $X_1$ at $T\simeq4.3$, where $A_L$ has turned positive, weakens to a jump of about $0.15$ at $T=5.5$, and reaches the front at $T\simeq5.7$. Then $A(0^+,T)^2$ steps from $0.423$ to $0.665$ and the mean speed rises by a step. Once the shock has gone, the whole interval $0<X<X_*$ is in the steady state $A^2=(2/\kappa)[P(X_*)-P(X)]$, to $10^{-3}$ at $T=7$, with no trace of the oscillation in the well. The shocks at the minima at $X=0.82$ and $1.2$ lie behind $X_*$ and never reach the front: the former moves away from it, the latter stands.

\emph{Two traps (Fig.~\ref{fig:outer}c).} Every minimum of $P$ is a focus and forms its own shock. With two wells in front of $X_*$ the shocks form at $X=0.456$, where $T_0=0.73$, and at $X=0.249$, where $T_0=0.85$ (the gradient reaches $60$ at $0.64$ and $0.76$). The first lies between a local maximum on its front side that is not a record, $X_2$, and the global maximum on its far side, and moves towards the front, as in the previous case; the second stands between $X_1$ and $X_2$ and hardly moves. They merge at $T\simeq3.1$ at $X\simeq0.27$, as shocks of Burgers' equation do when they meet, and the single shock runs on to the front, which it reaches at $T\simeq6.3$. The front is again supplied in two stages: $A(0^+,T)^2$ rises from $T_0=0.61$ to the level of the record at $X_1$, $0.412$, stalls, and steps to $0.665$ when the shock arrives.

In all three cases the front is supplied at the levels of the record maxima in turn, and ends at that of the global maximum. With $\Cr_{\min}=\inf_\vartheta\Cr(\vartheta)$,
\begin{equation}
\boxed{A_\infty^2\to\frac{2}{\kappa}\sup_XP(X)=K\big[\Cr(0)-\Cr_{\min}\big].}
\label{eq:Ainfglobal}
\end{equation}
The infimum is taken over lags within the outer region, $\vartheta\ll1/\varepsilon$, and within the reservoir of products, $\vartheta\lambda\ll L_0$. It is not an artefact of the starting state: the same level is reached from initially negative $A$, which represents weaker products, after longer delays, and the Euler computations show the same plateaus (Sec.~\ref{sec:numerics}). The behaviour for several wells is the same in general. Each local minimum of $P$ forms a shock at its own $T_0$; those behind the global maximum stand or move away from the front, and never reach it; those in front of it move towards the front and merge when they meet. The levels at which the front stalls are the record maxima, and the steps between them are the arrivals of merged shocks.

The transition is not an instability. The source $\Psi$ is set by the front at leading order and does not depend on the support, and the delay is the time the characteristics need to climb from the mean level to the level at which they support the front. In the language of plasma kinetics~\cite{LifshitzPitaevskii1981}, the process resembles the quasi-linear relaxation of resonant particles more than the saturation of an unstable mode. Like a Stokes drift~\cite{AndrewsMcIntyre1978}, the source arises from the correlation of two oscillating fields seen by a slowly moving object, and it acts cumulatively only on the nearly resonant characteristics.

\subsection{The final state}
\label{sec:steady}

The evolution ends in a steady state, in which $A_\infty$, and with it the mean speed~\eqref{eq:Vgeneral}, no longer changes on the slow time; this is the long-time state. Steady here means independent of $T$: the inner solution, and the speed of the front, still oscillate on the fast time, but their averages are constant. A steady outer solution satisfies $\tfrac12\kappa\,\dd A^2/\dd X=-\Psi$, and so lies on a level curve of $H$. Near the front it must have $A\ge0$, since the characteristics arriving there move towards the front; far behind it must have $A\le0$, since the products there leave the front. It must therefore pass through $A=0$ at least once, where the characteristic speed vanishes, and a smooth solution can do so only where $\Psi=0$, at a local maximum of $P$. We denote by $X_s$ the first such point behind the front, which alone determines $A_\infty$. Between the front and $X_s$ the solution is the upper branch of the separatrix through it,
\begin{equation}
A(X)=\Big\{\frac{2}{\kappa}\big[P(X_s)-P(X)\big]\Big\}^{1/2},\qquad A_\infty^2=\frac{2P(X_s)}{\kappa},
\label{eq:Asteady}
\end{equation}
which exists provided $P(X)\le P(X_s)$ for $X<X_s$, that is, if $X_s$ is a record. There is thus one steady solution for every record maximum of $P$, and the evolution of Sec.~\ref{sec:selection} selects the one through the global maximum. The solution is positive between the front and $X_s$ but need not be monotonic: it decreases where $P$ increases and increases where $P$ decreases, as in the wells of Fig.~\ref{fig:outer}(b,c). If $\Cr$ decreases monotonically to a single minimum $\vartheta_*$, as for fuel fluctuations with a cosine or a sawtooth profile, there is one, through $X_*=\vartheta_*/\theta$, and
\begin{equation}
A_\infty^2 = K\big[\Cr(0)-\Cr(\vartheta_*)\big], \qquad K=\frac{2\nu}{\kappa\theta}.
\label{eq:Ainf}
\end{equation}

At $X_s$, where both sides of $\tfrac12\kappa\,\dd A^2/\dd X=-\Psi$ vanish, differentiating once gives $\kappa(\dd A/\dd X)^2=-P''(X_s)$, which is positive at a non-degenerate maximum of $P$. Of the two roots, the solution takes the negative one, $\dd A/\dd X=-[-P''(X_s)/\kappa]^{1/2}$, since $A$ changes from positive values ahead of $X_s$ to negative values behind it; the other root belongs to the branch of the separatrix with $A<0$ near the front, which is excluded. Near $X_s$ the steady solution is therefore an expansion: since $\dd A/\dd X<0$, the characteristic speed $-\kappa A$ increases with $X$, and the characteristics diverge from the sonic point on either side, those ahead of it drifting slowly towards the front and those behind it away from it. The steady outer flow is transonic, with the sonic point at $X_s$, as in the flow through the throat of a Laval nozzle. Its flux $\tfrac12\kappa A^2$ vanishes at $X_s$, so the flux balance closes there. Away from $X_s$ the solution need not be an expansion; in the wells of Fig.~\ref{fig:outer}(b,c), $\dd A/\dd X>0$, and the convergence of the characteristics there is balanced by the source instead of steepening into a shock. Indeed, a stationary shock of Eq.~\eqref{eq:outer} would need $A<0$ on its front side and $A>0$ behind it, by the entropy condition for the concave flux $-\tfrac12\kappa A^2$. This is incompatible with $A\ge0$ between the front and $X_s$, so the steady solutions~\eqref{eq:Asteady} contain no shocks there. Behind $X_s$ they can: between two local maxima, a standing shock at the minimum of $P$ joins the branch $A<0$ leaving the first to the branch $A>0$ arriving at the second, with $A_R=-A_L$, as the stationary jump condition requires, and it satisfies the entropy condition. This is the shock at $X=1.2$ in Fig.~\ref{fig:outer}. Such a shock does not act on the front, which the maximum at $X_s$ shields.

\emph{Disturbances of the products.} Characteristics above the separatrix through the global maximum, $H>\sup P$, cross every barrier and reach the front from any distance. None starts there if the products are initially at the mean CJ state or weaker, but a small disturbance suffices: near any of the global maxima, where $P$ is close to $\sup P$, a small positive $A$ puts a characteristic above the separatrix. Its effect on the front is small. By conservation of $H$, a characteristic with amplitude $A_0$ at $X_0$ reaches the front with $A_f^2=A_0^2+2P(X_0)/\kappa\le A_0^2+2\sup P/\kappa$, so a disturbance of the products of amplitude $A_0$ raises the support by at most $C_2\varepsilon^2A_0^2$. A disturbance of finite extent passes the front in a finite time, because the amplitudes above the separatrix are bounded away from zero, and the front is then supplied from the catchment again. Far behind the front, the Zeldovich--Taylor rarefaction makes the products weaker, $A<0$, and such states do not arise there. The selected state~\eqref{eq:Ainfglobal} is therefore insensitive to small disturbances of the products.

\subsection{The long-time speed}

Substituting Eq.~\eqref{eq:Ainfglobal} in Eq.~\eqref{eq:Vgeneral}, and using $C_2K=2(\gamma-1)c_*/\gamma\Gamma\alpha^2$, which depends neither on $a_r$ nor on $\Pi$,
\begin{equation}
\boxed{V_{\mathrm{long}}=V_{\mathrm{int}}+\varepsilon^2\,\frac{2(\gamma-1)c_*}{\gamma\Gamma\alpha^2}\,\big[\Cr(0)-\Cr_{\min}\big].}
\label{eq:Vlong}
\end{equation}
The intermediate speed is set by the correlations of the signals at zero lag, Eq.~\eqref{eq:Vint}; the change on the slow time is set by the correlation~\eqref{eq:Cr} of the entropy and the backward wave emitted by the front, at all lags accessible to the outer problem. A slow change exists if and only if $\Cr_{\min}<\Cr(0)$, that is, if the cross-correlation of the emitted entropy and backward amplitude exceeds, at some lag, its value at zero lag. For a single mode $\Cr=-s'b'R$, and since $|R(\vartheta)|\le R(0)$ this condition becomes
\begin{equation}
s'b'<0 .
\label{eq:sbcrit}
\end{equation}
When the front emits entropy and backward waves in antiphase, the forward characteristics near the front gain amplitude, and the speed rises on the slow time by $\varepsilon^2[2(\gamma-1)c_*/\gamma\Gamma\alpha^2]\,|s'b'|\,[R(0)-R_{\min}]$. When it emits them in phase, $P\le0$ everywhere: the characteristics released behind the front lose amplitude and move away, the front receives $A_\infty=0$, and the long-time state is the intermediate state. Which case occurs depends on the type of perturbation (Sec.~\ref{sec:examples}). For several modes the cross terms in Eq.~\eqref{eq:Cr} can create a slow change even when each mode alone would not.

\subsection{Relaxation laws}
\label{sec:relax}

The way the support approaches its final value depends on how $P$ approaches its supremum. For characteristics released at rest, the deficit $A_\infty^2(\infty)-A_\infty^2(T)=2[\sup P-P(X_0)]/\kappa$ is set by the release point $X_0$ of the characteristic arriving at time $T$, through Eq.~\eqref{eq:tarr}. Four cases arise.

\emph{(a) A non-degenerate minimum at finite lag.} If $\Cr$ attains $\Cr_{\min}$ at a finite $\vartheta_*$ with $\Cr''(\vartheta_*)>0$, characteristics released near the maximum leave it at the rate $\Lambda=[\kappa\nu\theta \Cr''(\vartheta_*)]^{1/2}$ of its unstable direction, and the deficit decays like $\e^{-2\Lambda T}$. For a cosine, $2\Lambda=\pi/T_0$, in agreement with Eq.~\eqref{eq:pendulum}.

\emph{(b) Exponential decay of the correlation.} If $\Cr-\Cr_{\min}\sim \Cr(0)\,\e^{-\vartheta}$, Eq.~\eqref{eq:tarr} gives $T\simeq\pi\,\e^{\vartheta_0/2}/(2\kappa\nu\theta)^{1/2}$ for $\vartheta_0=\theta X_0\gg1$, and
\begin{equation}
A_\infty^2(\infty)-A_\infty^2(T)\simeq\frac{\pi^2}{\kappa^2\theta^2T^2},
\label{eq:relexp}
\end{equation}
independent of the amplitude of the fluctuations.

\emph{(c) Gaussian correlation.} For $\Cr(\vartheta)=\Cr(0)\,\e^{-\vartheta^2}$ the potential $P=(\nu \Cr(0)/\theta)(1-\e^{-\theta^2X^2})$ rises monotonically to a finite limit. There is no maximum at finite distance: the sonic point of the outer flow is at infinity. The steady solution is
\begin{equation}
A(X)=\Big[\frac{2\nu \Cr(0)}{\kappa\theta}\Big]^{1/2}\e^{-\theta^2X^2/2},\qquad A_\infty^2=K \Cr(0),
\label{eq:Agauss}
\end{equation}
in agreement with Eq.~\eqref{eq:Ainfglobal} with $\Cr_{\min}=0$. A characteristic released at rest at $\vartheta_0$ spends most of its journey near its starting point, where the source is exponentially small, and arrives at
\begin{equation}
T(\vartheta_0)=\frac{1}{[2\kappa\nu\theta \Cr(0)]^{1/2}}\int_0^{\vartheta_0}\frac{\dd\vartheta}{(\e^{-\vartheta^2}-\e^{-\vartheta_0^2})^{1/2}}
\simeq\frac{\pi\,\e^{\vartheta_0^2/2}}{2\vartheta_0\,[2\kappa\nu\theta \Cr(0)]^{1/2}}, \qquad \vartheta_0\gg1,
\label{eq:tgauss}
\end{equation}
with the deficit $K\Cr(0)\,\e^{-\vartheta_0^2}$. Eliminating $\vartheta_0$, the deficit decays like $(T^2\ln T)^{-1}$.

\emph{(d) Algebraic decay of the correlation.} If $\Cr-\Cr_{\min}\sim C\vartheta^{-n}$, then $\sup P-P\sim X^{-n}$, the travel time from $X_0$ scales as $X_0^{1+n/2}$, and
\begin{equation}
A_\infty^2(\infty)-A_\infty^2(T)\propto T^{-2n/(n+2)}.
\label{eq:relpow}
\end{equation}
The exponent tends to $2$ as $n\to\infty$, consistent with (b) and (c) apart from the logarithm.

\emph{(e) A degenerate minimum at finite lag.} If $\Cr-\Cr_{\min}\sim C(\vartheta-\vartheta_*)^{2m}$ with $m\ge2$, the maximum is degenerate and $\sup P-P\sim|X-X_*|^{2m}$. A characteristic released at a distance $\delta$ from the maximum has a deficit of order $\delta^{2m}$ and takes a time of order $\delta^{1-m}$ to leave it, so that
\begin{equation}
A_\infty^2(\infty)-A_\infty^2(T)\propto T^{-2m/(m-1)},
\label{eq:reldeg}
\end{equation}
which is $T^{-4}$ for a quartic minimum. The relaxation is algebraic even though the minimum lies at a finite lag.

The relaxation law is thus fixed by the behaviour of the autocorrelation near its deepest minimum, or at large lag if the infimum is not attained. In cases (b)--(d) the characteristics that complete the relaxation come from ever larger distances, so the relaxation is eventually limited by $L_0$ and by the validity of the outer equation, $\vartheta_0\ll1/\varepsilon$; the limits $T\to\infty$ and $\varepsilon\to0$ are not uniform.

\subsection{Hamilton--Jacobi formulation}
\label{sec:HJ}

The selection rule~\eqref{eq:Ainfglobal} has a natural interpretation in terms of a Hamilton--Jacobi equation. With $A=-\partial S/\partial X$, Eq.~\eqref{eq:outer} integrates once in $X$ to
\begin{equation}
\frac{\partial S}{\partial T}+\mathcal H\Big(X,\frac{\partial S}{\partial X}\Big)=0,\qquad \mathcal H(X,p)=\tfrac12\kappa p^2+P(X),
\label{eq:HJ}
\end{equation}
after a function of $T$ has been absorbed into $S$. The characteristics of Eq.~\eqref{eq:HJ} are the trajectories~\eqref{eq:hamsys}, with $p=-A$. Since $\mathcal H$ is convex in $p$, entropy solutions of Eq.~\eqref{eq:outer} correspond to viscosity solutions of Eq.~\eqref{eq:HJ}, which, in the absence of boundaries, are given by the Lax--Oleinik formula
\begin{equation}
S(X,T)=\inf_{Y(T)=X}\Big\{S(Y(0),0)+\int_0^T\Big[\frac{\dot Y^2}{2\kappa}-P(Y)\Big]\dd T'\Big\}.
\label{eq:LO}
\end{equation}
For a Lagrangian of this mechanical form the critical value of weak KAM theory is $c=\sup_XP$~\cite{Fathi1998}, and minimising trajectories spend most of their time near the maxima of $P$, which form the Aubry set. For $X$-periodic $P$, as for periodic fluctuations, $S(X,T)+cT$ converges as $T\to\infty$ to a solution of the stationary equation $\mathcal H(X,\partial_XS)=c$~\cite{Fathi1998,NamahRoquejoffre1999,BarlesSouganidis2000}, that is, to $\tfrac12\kappa A^2+P(X)=\sup P$. This is the separatrix through the global maximum, Eq.~\eqref{eq:Ainfglobal}. On the torus the convergence theorems hold for continuous periodic initial data and include shocks, which are kinks of $S$; initial data with a non-zero mean of $A$ over a period change the critical value and require separate treatment. The argument explains the selection of the global maximum independently of the tracking of characteristics. It is not yet a proof for the present problem, whose domain is a half-line with the switch condition of Sec.~\ref{sec:inner} at the front, and whose potential need not attain its supremum.

\section{Examples}
\label{sec:examples}

The general results of Secs.~\ref{sec:multiscale}--\ref{sec:long} depend on the type of perturbation only through the coefficients of the local CJ state, $D'_j$, $D''_{jk}$, $a'_j$, $b'_j$ and $s'_j$, and through the speed $\beta_j$ at which the fluctuations travel. We give three examples, all for $\gamma=1.4$ and $M=5$: fluctuations of fuel content, of temperature at constant pressure, and acoustic waves. The coefficients follow from Eqs.~\eqref{eq:RH} and~\eqref{eq:MCJ}, and are listed in Table~\ref{tab:coeffs} with the resulting speeds for a single mode; each satisfies the sonic identity~\eqref{eq:sonicid}.

\begin{table}
\caption{Coefficients of the local CJ state and mean speeds for single modes, $\gamma=1.4$, $M=5$. $S$ and the support are the two parts of the intermediate speed~\eqref{eq:Vint}; the long-time increment~\eqref{eq:Vlong} is given for $R_{\min}=-R(0)$. All speeds are $(V-M)/\varepsilon^2R(0)$; for acoustic waves $\varepsilon$ is the amplitude of the velocity, $\delta u_0=\varepsilon f$, $\delta p_0=\pm\varepsilon f$.}
\label{tab:coeffs}

\footnotesize\setlength{\tabcolsep}{3pt}\centering\footnotesize
\begin{tabular}{lcrrrrrrrrr}\toprule
mode & $\beta$ & $D'$ & $a'$ & $b'$ & $s'$ & $S$ & support & intermediate & $s'b'$ & long-time \\ \midrule
fuel content          & $0$  & 2.308 & 2.923  & $-0.923$ & 2.154    & $-1.601$ & 1.232 & $-0.369$ & $-1.988$ & 0.451 \\
temperature           & $0$  & 0.192 & $-1.923$ & 1.923  & 1.346    & $-0.015$ & 0.533 & 0.519    & 2.589    & 0.519 \\
acoustic, $\beta=+1$      & $+1$ & 1.077 & 3.231  & $-1.231$ & $-0.862$ & $-0.330$ & 1.506 & 1.176    & 1.060    & 1.176 \\
acoustic, $\beta=-1$      & $-1$ & 0.923 & $-1.231$ & 3.231  & 0.862    & $-0.182$ & 0.218 & 0.037    & 2.783    & 0.037 \\
\bottomrule\end{tabular}

\end{table}

\subsection{Fluctuations of fuel content}
\label{sec:fuel}

For fuel content alone, $\mathbf U_0=(1,0,1/\gamma,1+\varepsilon f)$, the coefficients are those of Eq.~\eqref{eq:primes}. We take $a_r=a'$, so that $\ACJ=f$, and then
\begin{gather}
\kappa=\frac{\Gamma a'}{2M}=\frac{\mu(2+\mu)}{4(1+\mu)},\qquad C_2=\frac{M\mu(2+\mu)^2}{32},\qquad
\Cr=|s'b'|\,R,\qquad \nu|s'b'|=\frac{\mu^2(M^2-1)}{4(2+\mu)(1+\gamma M^2)},
\label{eq:fuelconst}
\end{gather}
with $\kappa=0.3508$, $C_2=1.2324$ and $K|s'b'|=8\mu^2/(\gamma+1)(2+\mu)^2=0.3324$ for $\gamma=1.4$ and $M=5$. These normalised variables are used in the computations of Sec.~\ref{sec:numerics}. In the quasi-steady part~\eqref{eq:qs}, $D'=\MCJ'=M\mu/2$ and $D''=\MCJ''=-\tfrac14M\mu(1-\mu+\mu^2)$, so that $S=-\tfrac18M\mu(1+\mu+\mu^2)R(0)$: the concavity of $\MCJ(y)$ and the longer time spent in lean mixture both slow the front. The support is $C_2R(0)$, and all terms except one cancel in the combination $-\tfrac18\mu(1+\mu+\mu^2)+\tfrac1{32}\mu(2+\mu)^2=-\tfrac{3}{32}\mu^3$, so that
\begin{equation}
\frac{V_{\mathrm{int}}}{M} = 1-\frac{3}{32}\,\mu^3\varepsilon^2R(0).
\label{eq:V}
\end{equation}
The intermediate speed depends on the waveform only through its variance, and not on $\gamma$. The support cancels the fraction $(2+\mu)^2/[4(1+\mu+\mu^2)]$ of the quasi-steady slowing: $77\%$ for $M=5$ and $75\%$ in the strong-detonation limit $\mu\to1$. The front emits entropy and backward waves in antiphase, $s'b'<0$, so the long-time state differs from the intermediate one.

On the slow time, Eq.~\eqref{eq:Vlong} with $\Cr=|s'b'|R$ gives
\begin{equation}
\boxed{\frac{V}{M} = 1-\frac{3\mu^3}{32}\varepsilon^2R(0)+\frac{\mu^3\varepsilon^2}{4(\gamma+1)}\big[R(0)-R_{\min}\big].}
\label{eq:Vlate}
\end{equation}
The front is faster than the CJ front of the uniform medium of the same mean energy only if
\begin{equation}
\frac{R_{\min}}{R(0)} < \frac{5-3\gamma}{8},
\label{eq:criterion}
\end{equation}
which is $0.1$ for $\gamma=1.4$ and zero for $\gamma=5/3$. Acceleration therefore requires anticorrelation at some lag, or a vanishing minimum of $R$ with $\gamma<5/3$.

\emph{Universal bounds.} By the Cauchy--Schwarz inequality $R_{\min}\ge-R(0)$. For a zero-mean periodic profile the mean of $R$ over a period is $\avg{f}_j^2=0$, and for a stationary medium with decaying correlations $R\to0$ at large lag; in both cases $R_{\min}\le0$. Equation~\eqref{eq:Vlate} therefore gives
\begin{equation}
\boxed{\frac{5-3\gamma}{32(\gamma+1)}\le\frac{V/M-1}{\mu^3\varepsilon^2R(0)}\le\frac{13-3\gamma}{32(\gamma+1)}.}
\label{eq:bounds}
\end{equation}
The upper bound is attained by perfect anticorrelation, as for a cosine, and the lower by a minimum of zero, as for a Gaussian. For $\gamma=1.4$ the bounds are $0.0104$ and $0.1146$. For $1<\gamma<5/3$ the lower bound is positive: in the long-time state, weak inhomogeneity accelerates the front whatever its statistics, and the statistics fix only by how much. Two qualifications apply. The infimum of $R$ is taken over the lags accessible to the outer problem, $\vartheta\ll1/\varepsilon$ and $\vartheta\lambda\ll L_0$, and for decaying correlations the lower bound is approached only algebraically in time (Sec.~\ref{sec:relax}). For a cosine, $R_{\min}=-R(0)$ and
\begin{equation}
\frac{V}{M} = 1+\mu^3\varepsilon^2R(0)\Big[\frac{1}{2(\gamma+1)}-\frac{3}{32}\Big],
\label{eq:Vlatecos}
\end{equation}
positive for every $\gamma<13/3$. For a sawtooth, $R_{\min}=-\tfrac12R(0)$. Normalised by $M\mu^3\varepsilon^2R(0)$, the long-time speed change for $\gamma=1.4$ is $0.115$ for the cosine, $0.063$ for the sawtooth and $0.010$ for a Gaussian correlation. Unlike Eq.~\eqref{eq:V}, Eq.~\eqref{eq:Vlate} depends on $\gamma$, and on the waveform through its autocorrelation: media with the same mean and variance but different correlations support different speeds. The bounds and the sign of the speed change are properties of fuel fluctuations, not of the mechanism.

\subsection{Fluctuations of temperature}

For fluctuations of temperature at constant pressure, $\mathbf U_0=(1/(1+\varepsilon f),0,1/\gamma,1)$, frozen in the gas. The heat of reaction per unit mass is fixed, so in hot gas $\tilde Q$ is smaller and the CJ Mach number lower, while the sound speed is higher; the two nearly cancel, and the CJ speed changes little, $D'=0.192$. The forward amplitude of the local CJ state, by contrast, changes at order unity and falls in hot gas, $a'=-1.923$: the front is supported by the products of cold gas while it crosses hot gas. The quasi-steady part is therefore almost absent, $S=-0.015R(0)$, and the support dominates:
\begin{equation}
V_{\mathrm{int}}=M+0.519\,\varepsilon^2R(0).
\label{eq:Vtemp}
\end{equation}
Temperature fluctuations speed the front up in the intermediate state. The front emits entropy and backward waves in phase, $s'b'>0$: hot gas gives products of higher entropy and a larger backward amplitude. By Eq.~\eqref{eq:sbcrit} there is no slow change, and the long-time state is the intermediate state, whatever the statistics of the fluctuations.

\subsection{Acoustic waves}

An acoustic wave ahead of the front, $\delta u_0=\varepsilon f$, $\delta p_0=\pm\varepsilon f$ with $\delta\rho_0=\delta p_0$, travels at $\beta=\pm1$, and the front meets it with the period $\lambda/(M\mp1)$. A wave travelling with the front ($\beta=+1$) carries gas forward in its compressions, which raises the CJ speed, $D'=1.077$, and the forward amplitude of the local CJ state, $a'=3.231$; the support is large and
\begin{equation}
V_{\mathrm{int}}=M+1.176\,\varepsilon^2R(0).
\label{eq:Vacp}
\end{equation}
For a wave travelling towards the front ($\beta=-1$) the velocity and pressure perturbations act against each other on the local CJ state, $a'=-1.231$, and the speed change nearly vanishes, $V_{\mathrm{int}}=M+0.037\,\varepsilon^2R(0)$. In both cases $s'b'>0$, and there is no slow change.

\subsection{Correlated fluctuations of fuel content and temperature}

When several fields fluctuate together, the cross terms of Eq.~\eqref{eq:Cr} decide whether there is a slow change. For fuel content and temperature fluctuating in phase, $f_T=rf_y$, the front sees a single mode with $s'=2.154+1.346r$ and $b'=-0.923+1.923r$, and $s'b'<0$ only for $-1.60<r<0.48$. A rich mixture that is also sufficiently hot, $r>0.48$, loses the slow acceleration of Sec.~\ref{sec:fuel}, and its long-time speed is the intermediate speed.

\subsection{Euler computations}

\begin{figure}[!tb]
\centering
\includegraphics[width=0.75\textwidth]{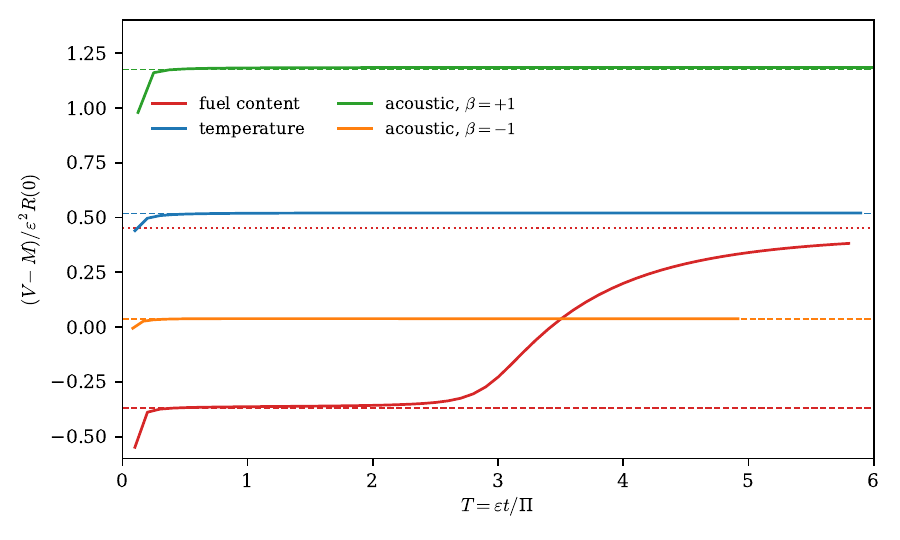}
\caption{Speed histories from Euler computations with a thin front for the four one-dimensional modes, $f=\cos$, $\varepsilon=0.1$: mean speed over two periods of the encounter, against $T=\varepsilon t/\Pi$, with $\Pi=\lambda/M$. Dashed lines: intermediate speeds of Table~\ref{tab:coeffs}; dotted line: long-time speed for fuel fluctuations, Eq.~\eqref{eq:Vlatecos}. Temperature fluctuations and acoustic waves keep their intermediate speeds, while fuel fluctuations change theirs on the slow time.}
\label{fig:modes}
\end{figure}

The predictions for the three types of perturbation were tested with the thin-front Euler solver of Sec.~\ref{sec:numerics}, extended to a perturbed upstream state: the post-front state is given by Eq.~\eqref{eq:RH} with the local $\mathbf U_0$, and the speed is averaged over whole periods of the encounter with the fluctuations. For a cosine with $\varepsilon=0.1$, over $60$ periods, the speed change $(V-M)/\varepsilon^2R(0)$ is $0.521$ for temperature (Eq.~\eqref{eq:Vtemp}: $0.519$), $1.184$ for an acoustic wave with $\beta=+1$ (Eq.~\eqref{eq:Vacp}: $1.176$) and $0.038$ for $\beta=-1$ ($0.037$). In all three cases it settles within four periods and does not change afterwards, over the $60$ periods computed ($T=4.9$ to $7.2$), as Eq.~\eqref{eq:sbcrit} predicts (Fig.~\ref{fig:modes}). For fuel fluctuations, the same computation gives $-0.36$ on the first plateau, against $-0.369$, and rises after $T\approx3$ to $0.365$ at $T=5.6$, still approaching $0.451$.

\section{Vortical perturbations: a weakly wrinkled front}
\label{sec:vortical}

The one-dimensional modes of Sec.~\ref{sec:formulation} are fluctuations of composition and of entropy, which are frozen in the gas, and acoustic waves. The fourth kind of weak disturbance of a gas at rest is vorticity, the solenoidal part of the Kov\'asznay decomposition~\cite{ChuKovasznay1958}. A \emph{vortical mode} is a velocity field with $\nabla\!\cdot\!\mathbf u=0$ in which the pressure, the density and the entropy are not perturbed; like the entropy mode, it is frozen in the gas, which does not move on average, and the front passes through it. In one dimension a solenoidal velocity is uniform and has no effect on the front, so a vortical mode needs a second space dimension. We therefore consider a vortical mode whose phase lines are nearly parallel to the front but slightly tilted, so that the velocity normal to the front varies slowly along it. The front, which moves with the normal velocity of the gas, is then \emph{weakly wrinkled}. We show that the theory of the preceding sections applies at each point of the front, with new coefficients, and that the wrinkled front has one new effect on the slow problem: a delay line between the vortical velocity and the backward acoustic wave.

Throughout this section $\delta$ keeps its meaning of a departure from the CJ state of the mean mixture, as in Sec.~\ref{sec:CJ}: $\delta p$, $\delta u$ and $\delta s$ are the perturbations of the pressure, the normal velocity and the entropy, and $a$ and $b$ are the amplitudes of the forward and backward acoustic waves, Eq.~\eqref{eq:ab}. The tilt of the vortical mode is denoted by $\Phi$. The section is organised as follows: the mode and the wrinkle it produces (Sec.~\ref{sec:whichvort}); the conditions under which each point of the front can be treated one-dimensionally (Sec.~\ref{sec:vortscales}); the response of the front, which supplies the coefficients (Sec.~\ref{sec:vortresponse}); the intermediate speed (Sec.~\ref{sec:vortint}); the slow source, and the diffraction term that arises for stronger tilts (Sec.~\ref{sec:vortslow}); and three dimensions (Sec.~\ref{sec:vort3d}).

\subsection{The vortical mode and the wrinkle of the front}
\label{sec:whichvort}

\emph{A shear does not act.} A transverse velocity $v_0(x)$ that does not depend on $y$ carries vorticity, but it does not act on a planar front at any order. The tangential velocity is continuous across the front, and by Galilean invariance along $y$ the kinetic energy $\tfrac12v_0^2$ is the same on both sides of the energy balance and cancels. The shear passes through the front unchanged. A vortical mode can act on the front only if the velocity normal to the front varies along it.

\emph{The mode.} We take a frozen vortical mode in two dimensions, with the phase $\Theta=k_xx+k_yy$ and the small tilt
\begin{equation}
\Phi=\frac{k_y}{k_x}\ll1 ,
\end{equation}
which is the angle between the phase lines and the front. The velocity of the gas ahead of the front is $(u_0,v_0)$, with $u_0$ along $x$, normal to the front, and $v_0$ along $y$. The condition $\nabla\!\cdot\!\mathbf u=0$ reads $k_xu_0+k_yv_0=0$, so that
\begin{equation}
u_0=\varepsilon\cos\Theta,\qquad v_0=-\frac{\varepsilon}{\Phi}\cos\Theta .
\label{eq:vortmode}
\end{equation}
The normal velocity has the amplitude $\varepsilon$ of the one-dimensional modes. The transverse velocity is larger, of order $\varepsilon/\Phi$, because a velocity field that is nearly uniform along $x$ can vary along $y$ and still be solenoidal only if the gas moves sideways. The mode varies along the front on the length $\lambda/\Phi\gg\lambda$.

\begin{figure}[!tb]
\centering
\includegraphics[width=0.9\textwidth]{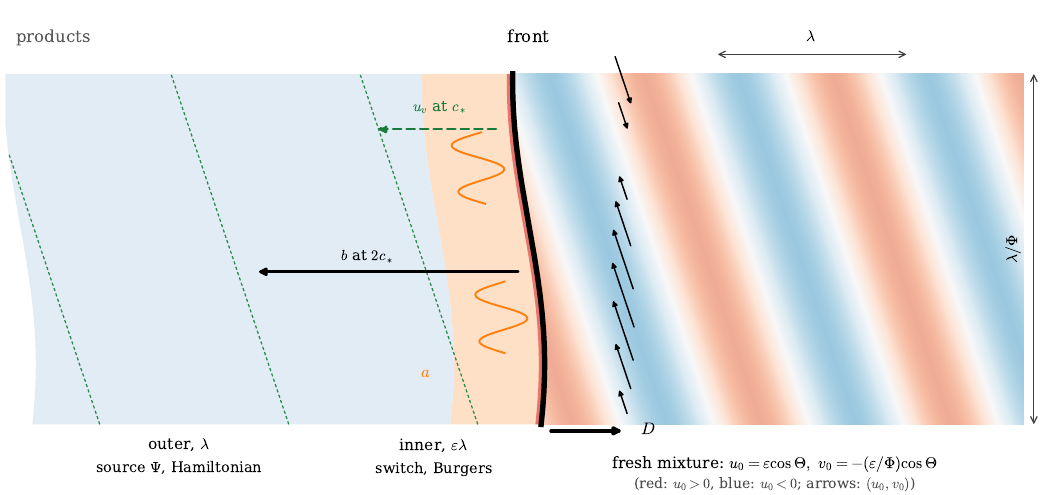}
\caption{A weakly oblique vortical mode and the wrinkled front it produces (not to scale; the wrinkle and the tilt $\Phi$ are exaggerated). Right, the fresh mixture: the velocity $(u_0,v_0)$ of the gas (arrows) oscillates with the phase $\Theta=k_xx+k_yy$, whose phase lines are tilted by the angle $\Phi$ from the front; the colour shows the sign of the normal velocity $u_0$, which is of order $\varepsilon$, while the transverse velocity $v_0$ is of order $\varepsilon/\Phi$. Because $u_0$ varies along the front, on the length $\lambda/\Phi$, the front, which moves at $M+u_0$, is wrinkled, with the slope~\eqref{eq:wrinkle}. Left: at each $y$ the structure of Fig.~\ref{fig:scales} is retained: the reaction zone (red), the inner region (orange) of thickness $\varepsilon\lambda$, in which the forward characteristics $a$ move back and forth, and the outer region (blue) of thickness $\lambda$, crossed by the backward wave $b$ at $2c_*$ and by the vortical velocity $u_v$, which is carried away from the front at $c_*$ with its phase lines still tilted (green, dashed).}
\label{fig:vortical}
\end{figure}

\emph{The wrinkle.} At each $y$ the front is carried with the gas ahead, $\partial_tx_s=M+u_0$ plus corrections of higher order, where $x_s(y,t)$ is the position of the front. Hence $x_s-Mt\simeq\int u_0\,\dd t$, that is,
\begin{equation}
x_s(y,t)=Mt+\frac{\varepsilon}{k_xM}\sin(k_xMt+k_yy),\qquad
\partial_yx_s=\frac{\varepsilon\Phi}{M}\cos(k_xMt+k_yy).
\label{eq:wrinkle}
\end{equation}
The front is wrinkled, with the slope $\varepsilon\Phi/M$, which is small, and with the wavelength $\lambda/\Phi$ along $y$. The wrinkle travels with the front (Fig.~\ref{fig:vortical}).

\subsection{When each point of the front can be treated one-dimensionally}
\label{sec:vortscales}

Three conditions on $\Phi$ allow the theory of the preceding sections to be applied separately at each $y$.

(i) \emph{Inner region.} The forward waves of the inner region are coupled in $y$ only through acoustic waves, which need the time $\lambda/\Phi c_*\gg\Pi$ to cross the transverse scale $\lambda/\Phi$. The transverse velocity displaces the gas by only $O(\varepsilon\lambda)$ along $y$ during one period, small compared with $\lambda/\Phi$. The inner problem is therefore local in $y$.

(ii) \emph{Outer region.} Transverse diffraction changes the speed of the forward characteristics by a relative amount of order $\Phi^2$, whereas the slow drift of the outer problem is of order $\varepsilon c_*$. Diffraction is therefore negligible if $\Phi^2\ll\varepsilon$ and comparable with the drift if $\Phi^2\sim\varepsilon$. We take $\Phi^2\ll\varepsilon$ until the end of Sec.~\ref{sec:vortslow}, where we derive the term that arises for $\Phi^2\sim\varepsilon$, Eq.~\eqref{eq:KZ}.

(iii) \emph{The front.} Its slope is of order $\varepsilon\Phi$, so that its normal speed differs from $\partial_tx_s$ only at order $\varepsilon^2\Phi^2$.

\subsection{Response of the front}
\label{sec:vortresponse}

We need the state of the products immediately behind the front, at a point $y$, when the gas ahead of that point has the normal velocity $u_0$. We obtain it from the jump conditions in three steps.

\emph{Step 1: the jump conditions at a point of the front.} Because the slope of the front is small, the front is locally plane, and the jump conditions across it involve only the velocity of the gas normal to the front, relative to the front. The gas just ahead of the front differs from the mean fresh gas only in its velocity: its pressure, density, entropy and composition are unperturbed, and it has the normal velocity $u_0$ and the transverse velocity $v_0$. Adding a uniform velocity $u_0$ to the whole flow does not change the jump conditions, which are Galilean invariant. Therefore, relative to the unperturbed CJ detonation, the front moves faster by $u_0$, the normal velocity of the products at the front is larger by $u_0$, and the other state variables of the products at the front are not changed. In the notation of Sec.~\ref{sec:CJ},
\begin{equation}
\delta D=u_0,\qquad \delta u=u_0,\qquad \delta p=0,\qquad \delta s=0 ,
\label{eq:boost}
\end{equation}
where $\delta p$ and $\delta s$ are the perturbations of the pressure and of the entropy of the products just behind the front, and the products remain sonic relative to the front. The transverse velocity is continuous across the front.

\emph{Step 2: the perturbation of the products has an acoustic and a vortical part.} In one dimension, the perturbation~\eqref{eq:boost} would be entirely acoustic, with $a=b=u_0$ by Eq.~\eqref{eq:ab}. Here the products behind the front cannot hold a uniform velocity perturbation, because the transverse variation of $u_0$ must be matched by a solenoidal flow. We write the perturbation of the normal velocity just behind the front as the sum of two parts,
\begin{equation}
\delta u=u_{\mathrm{ac}}+u_v ,
\end{equation}
where $u_{\mathrm{ac}}$ belongs to acoustic waves and $u_v$ to a vortical mode of the products. The vortical part has no pressure perturbation, so that the whole of $\delta p$ belongs to the acoustic part, and Eq.~\eqref{eq:boost} gives $\delta p=0$ for the acoustic part. By Eq.~\eqref{eq:ab}, the amplitudes of the acoustic waves just behind the front are then equal,
\begin{equation}
a_{\mathrm{ac}}=b_{\mathrm{ac}}=u_{\mathrm{ac}} .
\label{eq:aacbac}
\end{equation}

\emph{Step 3: the vortical part.} The vortical mode of the products is carried by the gas, which moves away from the front at the speed $c_*$, whereas the mode ahead is carried by gas that crosses the front at $M$. At a point of the front the mode has the same frequency on both sides, $k_xM$ in the frame of the front, so that its wavenumber along $x$ behind the front is $k_x'=k_xM/c_*$: the pattern is compressed along $x$ by the density ratio $M/c_*$. Its wavenumber along $y$ is unchanged, $k_y$. Its transverse velocity $v_v$ equals $v_0$, because the transverse velocity is continuous and the acoustic part has a transverse velocity smaller by the factor $\Phi^2$ (an acoustic wave with the wavevector $(k_x,k_y)$ has the velocity along it, so that $v_{\mathrm{ac}}\sim\Phi u_{\mathrm{ac}}$). The vortical part is solenoidal, $k_x'u_v+k_yv_v=0$, which gives
\begin{equation}
u_v=-\frac{k_y}{k_x'}\,v_0=-\Phi\,\frac{c_*}{M}\,v_0=\frac{c_*}{M}\,u_0 ,
\label{eq:uv}
\end{equation}
where the last step uses Eq.~\eqref{eq:vortmode}. The normal velocity of the vortical part is smaller than that of the mode ahead by the factor $c_*/M$. It is carried away from the front at the speed $c_*$, like the entropy. The rest of the perturbation of the normal velocity is acoustic, with $M=u_*+c_*$,
\begin{equation}
u_{\mathrm{ac}}=u_0-u_v=\frac{u_*}{M}\,u_0 .
\end{equation}

\emph{Coefficients of the local CJ state.} With $u_0=\varepsilon f$, $f=\cos\Theta$, the coefficients of Sec.~\ref{sec:CJ}, defined as the response per unit $f$, are therefore
\begin{equation}
D'=1,\qquad a'_{\mathrm{ac}}=b'_{\mathrm{ac}}=\frac{u_*}{M},\qquad s'=0,\qquad D''=0,\qquad u_v'=\frac{c_*}{M}.
\label{eq:vortcoeff}
\end{equation}
Here $D'=1$ and $D''=0$ express that the speed of the front is that of the gas ahead plus $u_0$ exactly, by Eq.~\eqref{eq:boost}, and $s'=0$ since the entropy is unperturbed. For $\gamma=1.4$ and $M=5$, $c_*=3$, $u_*=2$, $a'_{\mathrm{ac}}=0.4$ and $u_v'=0.6$.

\emph{The sonic condition.} The speed of the forward characteristics relative to the front is $\sigma_+=u+c-D$. Behind the front $u$ contains the vortical velocity $u_v$, so that Eq.~\eqref{eq:sigma} becomes
\begin{equation}
\sigma_+=\tfrac12\Gamma\,a_{\mathrm{ac}}+\big(1-\tfrac12\Gamma\big)b_{\mathrm{ac}}+u_v-\delta D .
\end{equation}
For the coefficients~\eqref{eq:vortcoeff} the products are sonic, $\sigma_+=0$, as they must be, since $\tfrac12\Gamma a'_{\mathrm{ac}}+(1-\tfrac12\Gamma)b'_{\mathrm{ac}}+u_v'=u_*/M+c_*/M=1=D'$.

\emph{What the forward characteristics carry.} A forward characteristic of the products carries the forward amplitude $a=a_{\mathrm{ac}}+u_v$, but only $a_{\mathrm{ac}}$ is constant along it at first order. To see this, consider the compatibility relation along a forward characteristic, $\dd p+\rho c\,\dd u=-\rho c^2\,\partial_yv\,\dd t$ at first order. The solenoidal vortical field obeys $\partial_yv=-\partial_xu_v$ and is carried by the particle paths, $\partial_tu_v=-u_*\partial_xu_v$ in the frame of the laboratory. Along a forward characteristic, $\dd x/\dd t=u_*+c_*$, so that $\dd u_v/\dd t=c_*\partial_xu_v$. Hence $-\rho c^2\,\partial_yv=\rho c_*^2\partial_xu_v=\rho c_*\,\dd u_v/\dd t$, and $\dd p+\rho c\,\dd(u-u_v)=0$: the acoustic forward amplitude $a_{\mathrm{ac}}=a-u_v$ is constant. The vortical velocity $u_v$ is not constant along the characteristic; it is fixed at the front by Eq.~\eqref{eq:uv} and then moves away from the front with the particles.

\emph{Consequence for the inner problem.} The front sees the forward characteristics through $a_{\mathrm{ac}}$ alone. The inner problem, the switch and the identity~\eqref{eq:identity} therefore hold at each $y$, with $A_{\mathrm{CJ}}(\tau)$ built from the acoustic coefficient $a'_{\mathrm{ac}}=u_*/M$. Of the perturbation of the normal velocity that the front imposes on the products, only its acoustic part, the fraction $u_*/M=0.4$, produces forward waves that the front has to absorb; the vortical part, $0.6$, goes into the products and does not return to the front.

\subsection{The intermediate speed}
\label{sec:vortint}

By Sec.~\ref{sec:intermediate}, the intermediate speed has two parts: a quasi-steady part $S$, which comes from the coefficients $D'$ and $D''$ and from the way the front samples the medium, and the support, which comes from the forward waves returning to the front.

\emph{The quasi-steady part.} At each $y$ the speed of the front is
\begin{equation}
\partial_tx_s=M+u_0-v_0\,\partial_yx_s+\Delta ,
\end{equation}
where $\Delta$ is the overdrive of Sec.~\ref{sec:CJ} and $-v_0\,\partial_yx_s$ is the contribution of the transverse velocity, which crosses the tilted front. We average over a period. As for any frozen mode, the front moves more slowly where $u_0<0$ and spends more time there, so that $\avg{u_0}=-\avg{u_0^2}/M$. With Eqs.~\eqref{eq:vortmode} and~\eqref{eq:wrinkle}, $v_0$ and $\partial_yx_s$ have the opposite phases and $\avg{-v_0\,\partial_yx_s}=+\avg{u_0^2}/M$. The two contributions cancel: the mean flux of a solenoidal field through the front vanishes. The quasi-steady part is therefore $S=0$.

\emph{The support.} It is given by the second term of Eq.~\eqref{eq:Vint}, with the acoustic coefficient $a'_{\mathrm{ac}}$ in place of $a'$:
\begin{equation}
V_{\mathrm{int}}=M+\varepsilon^2\Big(\frac{u_*}{M\alpha}\Big)^2R(0)=M+0.023\,\varepsilon^2R(0)
\label{eq:Vvort}
\end{equation}
for $\gamma=1.4$ and $M=5$, where $\alpha$ is the coefficient of Eq.~\eqref{eq:overdrive} and $R$ the autocorrelation of $f$. Weak vorticity thus speeds the front up in the intermediate state, but only slightly, because most of the normal velocity that the front imposes on the products is vortical, and the vortical part does not return to the front.

\subsection{The slow problem}
\label{sec:vortslow}

\emph{The mechanism.} For the entropy mode, the slow source of Sec.~\ref{sec:outer} arises because a forward characteristic at the distance $\eta$ behind the front meets the entropy, emitted by the front at the time $t-\eta/c_*$, and the backward wave, emitted at $t-\eta/2c_*$. The two are correlated, and their product does not average to zero. For a vortical mode $s'=0$, but the vortical velocity $u_v$ is also carried away from the front at $c_*$, and the same delay line exists between $u_v$ and the backward wave. What differs is the way the pair acts on the forward characteristic: the entropy changes its speed directly, whereas the vortical velocity does so through the transverse terms of the Euler equations. We now derive the source.

\emph{Equation for the forward amplitude.} Entropy perturbations are of order $\varepsilon^2$ for this mode and enter the forward amplitude only at third order, so that the flow can be taken as homentropic. With $\ell=2c/(\gamma-1)$, the Euler equations then give exactly~\cite{LandauLifshitz1987}
\begin{equation}
\big[\partial_t+(u+c)\partial_x\big](u+\ell)=-v\,\partial_y(u+\ell)-c\,\partial_yv .
\label{eq:J2d}
\end{equation}
In one dimension the right-hand side vanishes, and the statement is that the Riemann invariant $J=u+\ell$ is constant along the forward characteristics. Its first-order perturbation is the forward amplitude: in a homentropic flow $\delta c=\tfrac14(\gamma-1)(a-b)$, Eq.~\eqref{eq:dc}, so $\delta\ell=\tfrac12(a-b)$ and $\delta J=\delta u+\delta\ell=a$, which includes the vortical velocity, $a=a_{\mathrm{ac}}+u_v$. The right-hand side of Eq.~\eqref{eq:J2d} is the effect of the second dimension. We refer it to the front by the coordinate $\eta=x_s(y,t)-x$, the distance behind the wrinkled front. Under this change $\partial_x=-\partial_\eta$, $\partial_t\to\partial_t+\partial_tx_s\,\partial_\eta$ and $\partial_y\to\partial_y+\partial_yx_s\,\partial_\eta$, and Eq.~\eqref{eq:J2d} becomes
\begin{equation}
J_t-\sigma_+ J_\eta=-vJ_y-c\,\partial_yv-\partial_yx_s\,\big(vJ_\eta+c\,\partial_\eta v\big),
\label{eq:J2dfront}
\end{equation}
where $\sigma_+=u+c-\partial_tx_s$ is the speed of the forward characteristics relative to the front.

\emph{Expansion.} In the outer region we write, as in Sec.~\ref{sec:outer},
\begin{equation}
J=J_*+\varepsilon a_rA_0(X,T)+\varepsilon u_v+\varepsilon^2J_2+\dots ,
\end{equation}
where $A_0$ is the slowly varying acoustic amplitude, $a_r$ is the reference amplitude of Sec.~\ref{sec:multiscale}, and $u_v$ is the fast vortical field. At first order Eq.~\eqref{eq:J2dfront} gives $\partial_tu_v=-c_*\partial_yv$, which is the convection of the vortical field away from the front at $c_*$, with $\partial_yv=\partial_\eta u_v$ by solenoidality. At second order we average over the fast time, as in Sec.~\ref{sec:outer}, and obtain Eq.~\eqref{eq:outer} with the source
\begin{equation}
\frac{a_r}{\Pi}\,\Psi=\avg{\sigma_1'\,\partial_\eta u_v}-\avg{v\,\partial_yu_v}-\avg{c_1\,\partial_yv}
-c_*\avg{\partial_yx_s\,\partial_\eta v},
\label{eq:vortsource}
\end{equation}
where $\sigma_1'=(1-\tfrac12\Gamma)b_{\mathrm{ac}}+u_v-\partial_tx_s$ is the oscillating part of $\sigma_+$ and $c_1=-\tfrac14(\gamma-1)b_{\mathrm{ac}}$ is the oscillating part of the sound speed; the term $v\,\partial_yx_s\,J_\eta$ is of third order and has been dropped. The four terms are: (1) the oscillating speed of the forward characteristic, which makes it sample the gradient $\partial_\eta u_v$ of the vortical field; (2) the advection of $u_v$ by the transverse velocity, which vanishes because $v$ and $u_v$ are carried together and are in quadrature; (3) the oscillation of the sound speed caused by the backward wave; (4) the slope of the front. The part of term (1) that contains $\partial_tx_s$ cancels term (4), as it must, because both arise from referring the outer region to the wrinkled front instead of to its mean position. The remaining terms combine into
\begin{equation}
\frac{a_r}{\Pi}\,\Psi=\Big[1-\tfrac12\Gamma+\tfrac14(\gamma-1)\Big]\avg{b_{\mathrm{ac}}\,\partial_\eta u_v}=\tfrac12\avg{b_{\mathrm{ac}}\,\partial_\eta u_v}.
\label{eq:vortsource2}
\end{equation}
The backward wave modulates the speed of the forward characteristics, and the sound speed, as it crosses the gradient of the vortical velocity. Finally, the backward wave and the vortical velocity met by a forward characteristic at the distance $\eta$ were emitted by the front at the times $t-\eta/2c_*$ and $t-\eta/c_*$, as in Eq.~\eqref{eq:corr}, so that the average is a correlation of $f$ with itself at the lag set by $\eta$, and
\begin{equation}
\Psi(X)=\frac{b'_{\mathrm{ac}}u_v'}{2a_rc_*}\,R'(\theta X).
\label{eq:Psivort}
\end{equation}

\emph{The effective entropy coefficient.} Equation~\eqref{eq:Psivort} has the form of the entropy--acoustic source, Eq.~\eqref{eq:outer}, with the entropy coefficient $s'$ replaced by $2\gamma u_v'/(\gamma-1)c_*$. For a perturbation with entropy and vortical parts the correlation~\eqref{eq:Cr} therefore becomes
\begin{equation}
\Cr(\vartheta)=-\sum_{jk}\Big(s'_j+\frac{2\gamma}{\gamma-1}\frac{u'_{v,j}}{c_*}\Big)b'_k\,C_{jk}(\vartheta),
\label{eq:Creff}
\end{equation}
and the criterion~\eqref{eq:sbcrit} for a slow change applies with this effective entropy coefficient. For the vortical mode the product of the effective entropy coefficient and $b'$ is $2\gamma u_*/(\gamma-1)M^2>0$: the vortical velocity and the backward wave are emitted in phase, so that the potential $P$ is negative everywhere, the characteristics behind the front lose amplitude and move away, and the long-time state is the intermediate state~\eqref{eq:Vvort}. Weak vorticity thus speeds the front up slightly, and permanently.

\emph{Transverse diffraction.} At the order considered the wrinkle is slaved to the forcing, $x_s-Mt\simeq\int u_0\,\dd t$: a thin front in the sonic state propagates at the local CJ speed whatever its slope, and the overdrive of the supported state depends only on the arriving amplitude at each $y$. The front has no intrinsic transverse dynamics at leading order in $\Phi$. What remains is the diffraction of the forward waves in the outer region, which we have neglected by taking $\Phi^2\ll\varepsilon$. We now derive the term that it adds when $\Phi^2\sim\varepsilon$.

In the outer region the forward waves are acoustic waves of small amplitude in the products, which move with the uniform velocity $u_*$ and sound speed $c_*$ and cross the transverse scale $\lambda/\Phi$. In the frame of the products, with coordinates $x'=x-u_*t$ and $y$, the pressure perturbation $\delta p$ obeys the wave equation
\begin{equation}
\delta p_{tt}-c_*^2\,(\delta p_{x'x'}+\delta p_{yy})=0 .
\end{equation}
A forward wave depends on $\zeta=x'-c_*t$, on $y$, and weakly on $t$. In the frame of the front, $x_s=Dt$ with $D=u_*+c_*$, so that $\zeta=x-Dt=-\eta$: the variable $\zeta$ is minus the distance behind the front, and the characteristics of the forward wave are at rest in it. With $\partial_t\to\partial_t-c_*\partial_\zeta$ the wave equation becomes
\begin{equation}
\delta p_{tt}-2c_*\,\delta p_{t\zeta}-c_*^2\,\delta p_{yy}=0 .
\end{equation}
The wave changes slowly in time, over the slow time $\Pi/\varepsilon\gg\Pi$, so that $\delta p_{tt}$ is smaller than $c_*\delta p_{t\zeta}$ by the factor $\varepsilon$ and is dropped. This is the paraxial approximation, and it leaves
\begin{equation}
\delta p_{t\zeta}+\tfrac12c_*\,\delta p_{yy}=0 .
\label{eq:paraxial}
\end{equation}
It can be checked on a plane wave, $\delta p\propto\exp[i(kx'-\omega t+qy)]$ with $\omega=c_*(k^2+q^2)^{1/2}\simeq c_*k+c_*q^2/2k$: in the variable $\zeta$ its phase is $k\zeta-(c_*q^2/2k)\,t+qy$, and Eq.~\eqref{eq:paraxial} is satisfied. Equation~\eqref{eq:paraxial} describes the linear propagation of the forward wave with diffraction. The nonlinearity and the source enter through the slow evolution of the wave along its characteristics, which the outer equation~\eqref{eq:outer}, $A_T-\kappa AA_X=\Psi$, describes; adding the two effects, as in the derivation of the Khokhlov--Zabolotskaya equation, gives
\begin{equation}
\partial_X\big(A_T-\kappa AA_X-\Psi\big)=\chi\,A_{YY},\qquad
\chi=\frac{c_*}{2M}\,\frac{\Phi^2}{\varepsilon},
\label{eq:KZ}
\end{equation}
where $Y=\Phi y/\lambda$ is the transverse coordinate scaled with the transverse length $\lambda/\Phi$ of the mode. To obtain the coefficient we write Eq.~\eqref{eq:paraxial} for the amplitude $A$ with $\zeta=-\lambda X$, $t=\Pi T/\varepsilon$ and $y=\lambda Y/\Phi$, so that
\[
\frac{\varepsilon}{\Pi\lambda}\,A_{TX}=\frac{c_*\Phi^2}{2\lambda^2}\,A_{YY},
\]
and use $\Pi=\lambda/M$. Equation~\eqref{eq:KZ} is the Khokhlov--Zabolotskaya equation for a weakly nonlinear beam, with the nonlinear term $-\kappa AA_X$ and the source $\Psi$ of the outer problem, and compare the weakly nonlinear theory of~\cite{FariaKasimovRosales2015}. Its coefficient $\chi$ is the ratio of the diffraction rate to the slow drift. It is of order one when $\Phi^2\sim\varepsilon$, which is the case we excluded, and it is negligible when $\Phi^2\ll\varepsilon$, when Eq.~\eqref{eq:KZ} reduces to $A_T-\kappa AA_X=\Psi$ and the outer problem is that of Sec.~\ref{sec:outer} at each $y$. In the linear limit, $A\propto\exp(imX+iqY+sT)$ gives $s=i\chi q^2/m$: diffraction disperses the wave and does not damp it.

The source $\Psi$ is the correlation of the modes met by the front, Eq.~\eqref{eq:Psivort}, and does not depend on $y$ for a statistically homogeneous field. A solution that does not depend on $Y$ then satisfies Eq.~\eqref{eq:KZ} with $A_{YY}=0$, and is the solution of Secs.~\ref{sec:outer}--\ref{sec:long}. Diffraction therefore does not alter the mean speeds computed from such solutions; it affects only departures that vary along the front, such as the curvature of shocks and the response to transverse variations of the amplitude reaching the front.

\subsection{Three-dimensional perturbations}
\label{sec:vort3d}

In three dimensions a weakly oblique vortical mode has the wavevector $(k_x,\mathbf k_\perp)$ with $|\mathbf k_\perp|\ll k_x$, and solenoidality, $k_xu_0+\mathbf k_\perp\cdot\mathbf v_\perp=0$ with $\mathbf v_\perp=(v,w)$, constrains only the component of the transverse velocity along $\mathbf k_\perp$. That component carries the normal velocity $u_0$, and the analysis above applies with $y$ measured along $\mathbf k_\perp$ and $\Phi=|\mathbf k_\perp|/k_x$. The component of the transverse velocity normal to $\mathbf k_\perp$ is a shear along the front and is passive, as in two dimensions: in Eq.~\eqref{eq:J2d}, which becomes $[\partial_t+(u+c)\partial_x]J=-\mathbf v_\perp\cdot\nabla_\perp J-c\nabla_\perp\cdot\mathbf v_\perp$, it multiplies derivatives along a direction in which the mode does not vary. The sources are quadratic, and for a statistically homogeneous field the products of modes with different transverse wavevectors average to zero, so a spectrum of modes contributes the sum of the single-mode results. The results of this section therefore hold in three dimensions, with $R$ the correlation of the normal velocity met by the front.

\section{Arbitrary weak perturbations}
\label{sec:general}

A weak perturbation of a uniform gas decomposes into composition, entropy, acoustic and vortical modes. The results of Secs.~\ref{sec:formulation}--\ref{sec:vortical} together give the speed of a thin CJ front in a medium in which all of them are present, travelling with or against the front, weakly oblique, and mutually correlated or not.

\subsection{Modes and their coefficients}

Each mode $j$ is characterised by the coefficients of the local CJ state, $D'_j$, $D''_{jk}$, $a'_j$, $b'_j$ and $s'_j$, by the normal velocity $u'_{v,j}$ of the vortical field it leaves in the products, and by its speed $\beta_j$; for vortical modes $a'_j$ and $b'_j$ are the acoustic parts, $u_*/M$, and for the others $u'_{v,j}=0$.

\subsection{Oblique composition, entropy and acoustic modes}

Oblique composition, entropy and acoustic modes behave, at leading order in their obliquity, as the one-dimensional modes. They carry no vorticity ahead of the front, but they create it at the front: the density varies along the front while the pressure jumps across it, and the baroclinic torque leaves a vortical field in the products, as in linear interaction analysis~\cite{Ribner1954,HueteSanchezWilliams2013,Cuadra2020}. Its size follows from the tangential velocity, which is continuous across a front tilted by $\partial_yx_s=O(\varepsilon\Phi)$: the transverse velocity behind the front is of order $\varepsilon\Phi c_*$, and by solenoidality its normal velocity is of order $\varepsilon\Phi^2c_*$. Its contribution $u'_{v,j}$ to Eq.~\eqref{eq:Creff} is therefore of order $\Phi^2$ and does not enter at leading order. Likewise, the wrinkle changes the normal speed only at higher order, because these modes lack the transverse velocity of order $\varepsilon/\Phi$ that a vortical mode brings.

\subsection{Mean speeds}

For the quasi-steady part, the argument of Sec.~\ref{sec:vortical} extends to correlated modes. For any vortical mode, integration by parts and solenoidality give $\avg{-\mathbf v_\perp\cdot\nabla_\perp x_s}=\avg{u_0\,\partial_tx_s}/M$, which cancels the time bias $\avg{u_0}=-\avg{u_0\,\partial_tx_s}/M$ of that mode whatever the other modes are. Writing $\mathcal N$ for the set of non-vortical modes, the intermediate speed is therefore
\begin{equation}
\boxed{\begin{aligned}V_{\mathrm{int}}=M+\varepsilon^2\sum_{j\in\mathcal N}\sum_k\Big(\tfrac12D''_{jk}-\frac{D'_jD'_k}{M-\beta_j}\Big)C_{jk}(0)+\frac{\varepsilon^2}{\alpha^2}\sum_{j,k}a'_ja'_kC_{jk}(0),\end{aligned}}
\label{eq:Vintall}
\end{equation}
since $D''_{jk}=0$ whenever $j$ or $k$ is vortical: the normal velocity of the gas enters the CJ speed additively. The slow change is
\begin{equation}
\boxed{V_{\mathrm{long}}-V_{\mathrm{int}}=\varepsilon^2\,\frac{2(\gamma-1)c_*}{\gamma\Gamma\alpha^2}\,\big[\Cr(0)-\Cr_{\min}\big],}
\label{eq:Vlongall}
\end{equation}
with $\Cr$ given by Eq.~\eqref{eq:Creff}, the correlation of the backward wave with the entropy and the vortical velocity that the front emits. A slow change occurs if and only if $\Cr_{\min}<\Cr(0)$, and, for a single mode, if and only if $s'_{\mathrm{eff}}b'<0$. Apart from the resonances discussed in Sec.~\ref{sec:formulation}, correlations between modes travelling at different speeds average to zero, so the cross terms couple only modes of the same family: composition, entropy and vorticity, all frozen in the gas, or acoustic waves travelling in the same direction. Among the examples, only fuel fluctuations emit entropy and backward waves in antiphase. A medium in which fuel fluctuations are accompanied by temperature or vortical fluctuations correlated with them can lose the slow acceleration, or, through the cross terms of Eq.~\eqref{eq:Creff}, acquire one that neither component would produce alone.

\section{Overdriven fronts}
\label{sec:overdriven}

So far the products far behind the front were at, or weaker than, the CJ state of the mean mixture, and the forward waves that support the front came either from the front itself or from the outer flow. We now let the front be supported from behind, as by a piston, and show that weakly overdriven fronts obey the same equations with a different condition far behind. The result is a single description of CJ and weakly overdriven fronts: below a critical overdrive, of order $\varepsilon^2$, an averaged sonic point shields the front from the support and the front travels at the long-time speed of the CJ front; above it, the front is supported at all times and its speed is set by the correlation at the lag of the source of the support.

\subsection{Weak overdrive}

Let forward waves of constant amplitude $a=\varepsilon a_rA_p$ be supplied by a source at the distance $X_p\lambda$ behind the front. We model the source as one that holds the forward amplitude fixed and lets the backward waves and the entropy that reach it pass without reflection. In a uniform medium the front is then overdriven by $\Delta_0=C_2\varepsilon^2A_p^2$, by Eq.~\eqref{eq:Dsupp}, and travels at $D_0=M+\Delta_0$. For $A_p=O(1)$ the overdrive is of order $\varepsilon^2$, comparable with the effects of the fluctuations, and the analysis of Secs.~\ref{sec:multiscale} and~\ref{sec:long} applies without change, with the condition $A=A_p$ at $X=X_p$ in place of $A\le0$ far behind. The dynamics of such fronts in uniform media, and their stability, have been analysed in~\cite{ClavinHe1996,ClavinHeWilliams1997,ClavinDenet2002}.

\subsection{Supported and shielded fronts}

The identity~\eqref{eq:identity} holds with $A_\infty$ the amplitude of the characteristics that arrive from the outer region, whether the front is sonic during part of each period or supported at all times. In a steady state the characteristics that leave the source keep the energy $H_p=\tfrac12\kappa A_p^2+P(X_p)$ of Sec.~\ref{sec:hamilton}. If $H_p$ exceeds $P$ at every local maximum of $P$ between the source and the front, they reach the front, with $A_\infty^2=2H_p/\kappa$. Otherwise they are turned back at the highest of these maxima, and the region ahead of it is supplied as for a CJ front, through the separatrix of Sec.~\ref{sec:steady}. In both cases
\begin{equation}
A_\infty^2=\frac{2}{\kappa}\max\Big[H_p,\ \sup_{0<X<X_p}P(X)\Big],
\label{eq:Aod}
\end{equation}
and Eq.~\eqref{eq:Vgeneral} gives the mean speed relative to that of the same front in a uniform medium,
\begin{equation}
V-D_0=V_{\mathrm{int}}-M+C_2\varepsilon^2\big(A_\infty^2-A_p^2\big).
\label{eq:Vod}
\end{equation}
Two regimes follow. When $H_p$ exceeds the global maximum between the source and the front, the front is supported, and
\begin{equation}
\boxed{V-D_0=V_{\mathrm{int}}-M+\varepsilon^2\,\frac{2(\gamma-1)c_*}{\gamma\Gamma\alpha^2}\,\big[\Cr(0)-\Cr(\theta X_p)\big].}
\label{eq:Vsupp}
\end{equation}
This differs from the long-time speed~\eqref{eq:Vlong} of a CJ front only in that the correlation is evaluated at the lag of the source, $\theta X_p$, instead of at its minimum, and it does not depend on $A_p$. The CJ front thus behaves as an overdriven front whose source of forward waves, of zero amplitude, is placed by the dynamics at the global maximum, where the correlation is least. For correlations that decay, $\Cr(\theta X_p)\to0$ for a distant source, and the speed change is set by $\Cr(0)$ alone; for periodic fluctuations it depends on the position of the source. When the front emits entropy and backward waves in phase, $s'b'>0$ for a single mode, $P\le0$ everywhere: the characteristics from the source lose amplitude on their way, and $V-D_0$ falls below $V_{\mathrm{int}}-M$, whereas a CJ front then keeps its intermediate speed.

When instead $H_p$ is below the global maximum between the source and the front, the characteristics from the source never reach the front. The front is shielded by the averaged sonic point at that maximum, and travels at the long-time speed~\eqref{eq:Vlong} of the CJ front, whatever the support. The two regimes meet at the critical overdrive
\begin{equation}
\Delta_c=\varepsilon^2\,\frac{2(\gamma-1)c_*}{\gamma\Gamma\alpha^2}\,\Big[\Cr(\theta X_p)-\min_{0<\vartheta<\theta X_p}\Cr(\vartheta)\Big],
\label{eq:Dcrit}
\end{equation}
at which Eqs.~\eqref{eq:Vlong} and~\eqref{eq:Vsupp} agree, so that the speed is continuous. In a uniform medium any overdrive reaches the front, $\Delta_c=0$; the fluctuations raise the threshold to a value of order $\varepsilon^2$, below which the support is not felt. The shielding requires a local maximum of $P$ between the source and the front; a source closer to the front than the first local maximum always supports it.

\emph{The averaged sonic point.} For a CJ front, and for a shielded overdriven front, the averaged flow is sonic at the global maximum $X_s$ between the front and the source, a maximum of $P$, that is, a minimum $\vartheta_*$ of $\Cr$, at the distance
\begin{equation}
\eta_s=X_s\lambda=\frac{\vartheta_*}{\theta}\,\lambda=2c_*\Pi\,\vartheta_*
\label{eq:etas}
\end{equation}
behind the front: the lag of the deepest minimum of the correlation, converted into a distance by the speed $2c_*$ at which the lag between entropy and backward waves grows. For fuel fluctuations with $f=\cos$, $\vartheta_*=\tfrac12$ and $\eta_s=0.6\lambda$ for $\gamma=1.4$ and $M=5$. As the overdrive passes $\Delta_c$ the averaged sonic point disappears: the characteristics from the source cross the maximum, and the outer flow is subsonic relative to the front everywhere.

\emph{Validity.} The corrections to Eqs.~\eqref{eq:Vod} and~\eqref{eq:Vsupp} are of relative order $\Delta_0^{1/2}$, that is, $\varepsilon A_p$. The largest comes from the speeds of the particle paths and of the backward characteristics relative to the front, which differ from $c_*$ and $2c_*$ by amounts of order $\Delta_0^{1/2}c_*$ and change the lag rate $\theta$. For $\varepsilon^2\ll\Delta_0\ll1$ the front is supported at all times and the problem becomes a regular perturbation of the uniform overdriven front, the regime of linear interaction analysis~\cite{JacksonKapilaHussaini1990,HueteSanchezWilliams2013,HueteSanchezWilliams2014,Cuadra2020}. The two descriptions overlap there, and Eq.~\eqref{eq:Vsupp}, which does not depend on the overdrive, is the limit of small overdrive of the second-order mean speed of linear interaction analysis for one-dimensional modes. It depends on the position of the source of the support through $\Cr(\theta X_p)$, in line with the observation of~\cite{Cuadra2020} that the speed correction depends on the condition imposed on the products. A source that reflects the backward waves, such as a piston, makes the arriving amplitude fluctuate; for a front supported at all times the identity then becomes $\avg{(A_f-\ACJ)^2}=\avg{\ACJ^2}+\avg{A_\infty^2}-2\avg{\ACJ A_\infty}$, with $A_\infty$ evaluated at the edge of the inner region, and the speed depends on the correlation between the reflected waves and the local CJ state. We do not pursue this case.

\subsection{Euler computations}

We tested these results with the thin-front Euler solver of Sec.~\ref{sec:numerics}, with the rear boundary at the distance $X_p\lambda$ behind the front holding the forward amplitude $a=\delta u+\delta p/M$ at the value of a uniform front overdriven by $\Delta_0=C_2\varepsilon^2A_p^2$, and taking the backward amplitude and the entropy from the interior. In a uniform medium this boundary keeps the overdriven front exactly steady. With fuel fluctuations, $f=\cos$, $\gamma=1.4$ and $M=5$, the speed was averaged over the last quarter of $160$ to $400$ periods.

\begin{figure}[!tb]
\centering
\includegraphics[width=\textwidth]{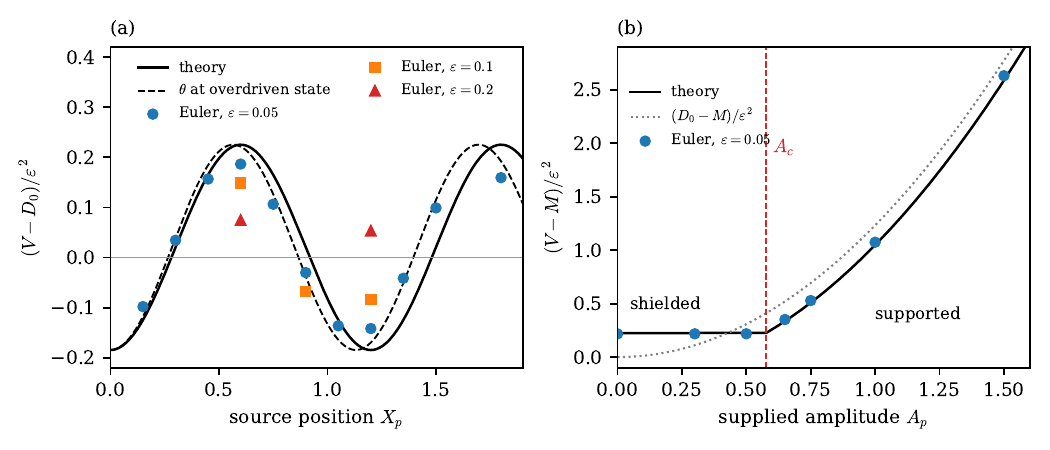}
\caption{Overdriven fronts in a medium with fuel fluctuations, $f=\cos$, $\gamma=1.4$, $M=5$: Euler computations with forward waves supplied by a source at $X_p\lambda$ behind the front. (a) Speed relative to the uniform overdriven front, $(V-D_0)/\varepsilon^2$, against $X_p$, for $A_p=1.5$; line: Eq.~\eqref{eq:Vsupp}; dashed: the same with $\theta$ evaluated at the overdriven state for $\varepsilon=0.05$. (b) Speed relative to the CJ speed, $(V-M)/\varepsilon^2$, against the supplied amplitude $A_p$, for $X_p=1.2$ and $\varepsilon=0.05$; line: Eqs.~\eqref{eq:Aod} and~\eqref{eq:Vod}. Below $A_c$ the front is shielded by the averaged sonic point and travels at the long-time speed of the CJ front; above it, the front is supported.}
\label{fig:overdriven}
\end{figure}

Figure~\ref{fig:overdriven}(a) shows the speed of supported fronts, $A_p=1.5$, against the position of the source. It follows the dependence on $\Cr(\theta X_p)$ predicted by Eq.~\eqref{eq:Vsupp}, from $-0.184\varepsilon^2$ for a source at a lag $\theta X_p$ equal to a whole number of periods, where the correlation is greatest, to $+0.225\varepsilon^2$ at half a period, where it is least. The differences decrease in proportion to $\varepsilon A_p$: at $X_p=0.6$ the computed values are $0.186$, $0.149$ and $0.075$ for $\varepsilon=0.05$, $0.1$ and $0.2$, extrapolating to $0.223$ as $\varepsilon\to0$, against $0.225$, and at $X_p=1.2$ they extrapolate to $-0.200$, against $-0.184$. Runs with $A_p=3$ and $\varepsilon=0.1$ coincide with those with $A_p=1.5$ and $\varepsilon=0.2$, which confirms that the corrections depend on $\varepsilon A_p$, that is, on $\Delta_0^{1/2}$. Most of the difference at $\varepsilon=0.05$ is removed by evaluating $\theta$ with the speeds of the particle paths and backward characteristics at the overdriven state (dashed line).

Figure~\ref{fig:overdriven}(b) shows the speed against the support for a source at $X_p=1.2$, beyond the global maximum at $X_*=0.6$, where Eq.~\eqref{eq:Dcrit} gives $A_c=(\Delta_c/C_2\varepsilon^2)^{1/2}=0.577$. Below this value the speed is that of the CJ front, $(V-M)/\varepsilon^2=0.218$ for $A_p=0$, $0.3$ and $0.5$ alike, against $0.225$: the support is not felt. After an initial rise, the speed of the runs with $A_p=0.3$ and $0.5$ decays to this value as the characteristics from the source are turned back at the maximum. Above $A_c$ the speed rises with the support as $D_0$ does, offset by $V_{\mathrm{int}}-M$, as Eq.~\eqref{eq:Vsupp} predicts for a source at a lag where $\Cr(\theta X_p)=\Cr(0)$: $(V-M)/\varepsilon^2=0.352$, $0.529$, $1.074$ and $2.631$ for $A_p=0.65$, $0.75$, $1$ and $1.5$, against $0.336$, $0.509$, $1.048$ and $2.588$.

\section{Numerical tests}
\label{sec:numerics}

We test each step of the theory: the identity of the inner problem against numerical solutions of Eq.~\eqref{eq:innercons} (Sec.~\ref{sec:numerics}\,A); the two plateaus, the source, the dependence on $\gamma$ and $Q$, the selection of the global maximum, the transition and random media against Euler computations with a thin front (B); and the relaxation laws against numerical solutions of Eq.~\eqref{eq:outer}.

\subsection{The inner problem}

Equation~\eqref{eq:innercons} was solved with a first-order conservative upwind scheme, with the switch at $\xi=0$, an outflow condition at the far end, and $A=0$ initially. Table~\ref{tab:innercheck} gives the ratio of the two sides of Eq.~\eqref{eq:identity}, with $A_\infty=0$, after twelve periods for seven waveforms, and confirms that the inner solution contains no shocks: the largest gradient away from the front has the sign of an expansion in every case. The identity holds to $0.1\%$.

\begin{table}
\caption{Test of the identity~\eqref{eq:identity} with $A_\infty=0$: ratio $G=\avg{(A_f-f)_+^2}/\avg{f^2}$, fraction of time in which the front is supported (supp.), and mean flux through the front (which should vanish); $\phi=2\pi x/\lambda$.}
\label{tab:innercheck}

\centering\footnotesize
\begin{tabular}{lccc}\toprule
$f(\phi)$ & $G$ & supp. & flux \\ \midrule
$\cos\phi$ & 0.999 & 0.72 & $2\times10^{-5}$ \\
$\cos\phi+0.5\sin2\phi$ & 0.999 & 0.70 & $2\times10^{-5}$ \\
$\cos\phi+0.7\cos(3\phi+1)$ & 1.000 & 0.85 & $-6\times10^{-6}$ \\
sawtooth, slow fall & 0.999 & 0.96 & $2\times10^{-5}$ \\
sawtooth, slow rise & 0.999 & 0.51 & $1\times10^{-5}$ \\
square wave & 1.000 & 0.50 & $3\times10^{-5}$ \\
five random modes & 0.999 & 0.90 & $3\times10^{-5}$ \\
\bottomrule\end{tabular}

\end{table}

\subsection{Euler computations with a thin front}

To test the theory against the full gas dynamics, we solved the Euler equations for the products in a frame attached to the front, $0\le\eta\le L$, with second-order MUSCL reconstruction, minmod limiting, an HLL flux and Heun time stepping. The front is a discontinuity at $\eta=0$ across which the local mixture burns completely. Its speed is found at each stage from the forward compatibility relation $\delta p+\rho c\,\delta u=0$ between the last interior cell and the post-front state~\eqref{eq:RH}. If this relation has a root $D>\MCJ(y_0)$ the front is supported; otherwise $D=\MCJ(y_0)$ and the front is sonic. The flux through the front is that of the post-front state, so mass, momentum and energy are conserved exactly. The rear boundary is transmissive, and the initial products are uniform at the CJ state or form a Zeldovich--Taylor wave $20$ to $50$ wavelengths long. Unless stated otherwise $\gamma=1.4$ and $M=5$, with $200$ to $800$ cells per wavelength.

\begin{figure}[!tb]
\centering
\includegraphics[width=0.7\textwidth]{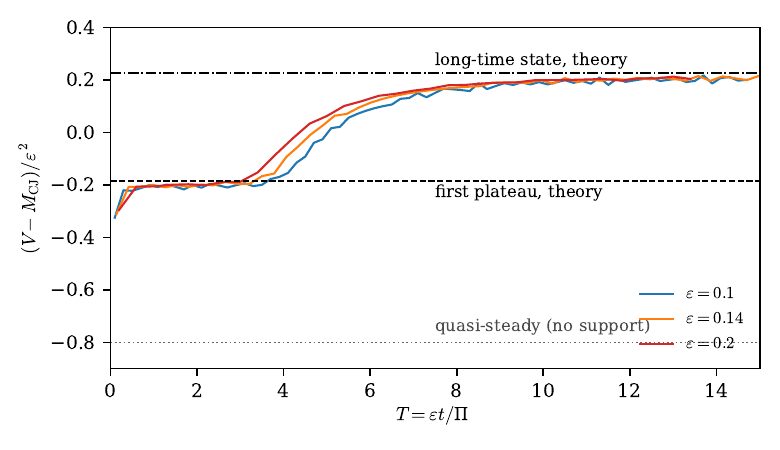}
\caption{Mean speed of a thin detonation crossing $y_0=1+\varepsilon\cos(2\pi x/\lambda)$, averaged over two periods, against time scaled with $\varepsilon$ and the period $\Pi$. Euler computations with $\gamma=1.4$, $M=5$ and initial products in a Zeldovich--Taylor wave. Dashed: the intermediate state, Eq.~\eqref{eq:V}; dash-dotted: the long-time state, Eq.~\eqref{eq:Vlatecos}; dotted: the quasi-steady sequence of local CJ states, Eq.~\eqref{eq:qs}.}
\label{fig:plateaus}
\end{figure}

\emph{Two plateaus.} The mean speed settles after about two periods to a first plateau, and after about $3/\varepsilon$ periods rises to a second (Fig.~\ref{fig:plateaus}). With time scaled by $\varepsilon$ the histories for different $\varepsilon$ nearly collapse. On the first plateau the support is $\avg{\Delta}=(0.590$--$0.596)\varepsilon^2$ for the cosine, against $0.616\varepsilon^2$ from Eq.~\eqref{eq:identity}, and $0.413\varepsilon^2$ for the sawtooth, against $0.411\varepsilon^2$. The time-averaged fuel content at the front is lower than the spatial mean by $0.22\varepsilon^2$, against $(\MCJ'/M)\varepsilon^2R(0)=0.23\varepsilon^2$. A control computation in which the front is forced to stay at the local CJ state gives $V-M=-0.845\varepsilon^2$, against $-0.801\varepsilon^2$ from Eq.~\eqref{eq:qs} for $\varepsilon=0.1$, and shows no second plateau.

On the second plateau the motion of the front is strictly periodic: between periods $D(t)$ changes by less than $1\%$ of its oscillation amplitude, and the front is sonic during the same phases as before. What has changed is the amplitude of the arriving characteristics: averaged over a period, $A$ just behind the front rises from about $0.1$ to $0.56$, against $A_\infty=0.58$ from Eq.~\eqref{eq:Ainf}. The second plateau does not depend on the length of the domain ($4$, $8$ or $16$ wavelengths) or of the initial Zeldovich--Taylor wave. Products at the CJ state of a mixture $10\%$ leaner, or $3\%$ richer, than the mean lead to the same state after a longer or shorter delay.

\begin{figure}[!tb]
\centering
\includegraphics[width=0.7\textwidth]{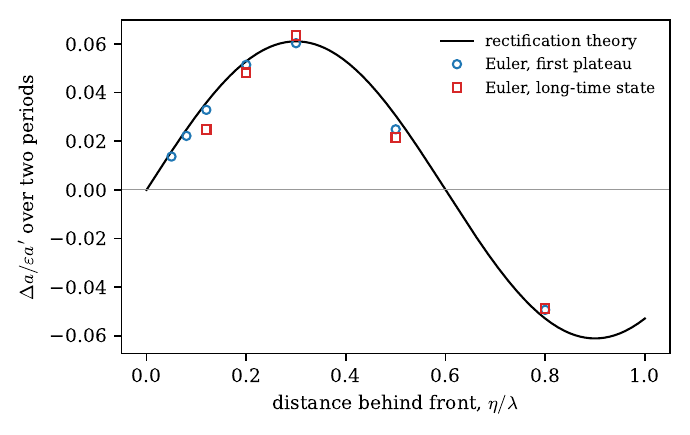}
\caption{Change of the forward amplitude over two periods along characteristics that start at distance $\eta$ behind the front, for $f=\cos$, $\varepsilon=0.2$, $\gamma=1.4$, $M=5$. Line: the source $\Psi$ of Eq.~\eqref{eq:outer}. Symbols: characteristics tracked through the Euler solution.}
\label{fig:source}
\end{figure}

\emph{The source.} Forward characteristics were tracked through the Euler solution with $f=\cos$ and $\varepsilon=0.2$, from several distances behind the front, for two periods on each plateau. Their change of amplitude agrees with the source of Eq.~\eqref{eq:outer} to within a few per cent at every distance, on both plateaus, with no adjustable constant (Fig.~\ref{fig:source}), including the change of sign at $X_*=0.6$.

\emph{Dependence on $\gamma$ and $Q$.} Table~\ref{tab:late} compares Eqs.~\eqref{eq:V} and~\eqref{eq:Vlatecos} with Euler computations for a cosine with $\varepsilon=0.2$ and five combinations of $\gamma$ and $Q$. Both plateaus are reproduced to within $4$--$7\%$, consistent with corrections of relative order $\varepsilon$, and the dependence on $\gamma$, which appears only in the long-time state, is captured. For the sawtooth, Eq.~\eqref{eq:Vlate} gives $+0.081\varepsilon^2$ against $+0.063\varepsilon^2$ computed.

\begin{table}
\caption{Mean speed $(V-M)/\varepsilon^2$ on the two plateaus for $f=\cos$ and $\varepsilon=0.2$: Euler computations and the theory, Eqs.~\eqref{eq:V} and~\eqref{eq:Vlatecos}.}
\label{tab:late}

\centering\footnotesize
\begin{tabular}{cccrrrr}\toprule
 & & & \multicolumn{2}{c}{intermediate} & \multicolumn{2}{c}{long-time} \\
$\gamma$ & $Q$ & $M$ & Euler & theory & Euler & theory \\ \midrule
1.2  & 5.76 & 5.00 & $-0.197$ & $-0.184$ & $0.247$ & $0.263$ \\
1.4  & 5.76 & 5.00 & $-0.195$ & $-0.184$ & $0.213$ & $0.225$ \\
1.67 & 5.76 & 5.00 & $-0.196$ & $-0.184$ & $0.175$ & $0.184$ \\
1.4  & 2    & 3.15 & $-0.087$ & $-0.080$ & $0.093$ & $0.098$ \\
1.4  & 20   & 9.06 & $-0.417$ & $-0.395$ & $0.456$ & $0.482$ \\
\bottomrule\end{tabular}

\end{table}

\emph{Selection of the global maximum.} For $f=\cos\phi+\cos3\phi$, $R(\vartheta)=\tfrac12(\cos2\pi\vartheta+\cos6\pi\vartheta)$ has a shallow first minimum, $-0.272$ at $\vartheta=0.183$, and a deeper one, $-1$, at $\vartheta=\tfrac12$. Solved from $A=0$, Eq.~\eqref{eq:outer} stalls at the level of the first record maximum, $A_\infty^2=0.423$, from $T\simeq2.5$ and then jumps to the global value $0.665$ at $T\simeq5.7$, when a shock that formed in the well between the two maxima reaches the front (Sec.~\ref{sec:selection}); it does the same from $A=-0.5$ and from $A=-X$, after longer delays. The Euler computation with $\varepsilon=0.1$ shows the same three plateaus (Table~\ref{tab:select}). Its levels are $10$--$20\%$ below the theory, consistent with the larger fuel deviation, $2\varepsilon$, of this profile.

\begin{table}
\caption{Mean speed $(V-M)/\varepsilon^2$ for $f=\cos\phi+\cos3\phi$, $\varepsilon=0.1$, $\gamma=1.4$, $M=5$, averaged over five periods: the intermediate state, the stall at the first local maximum and the global maximum.}
\label{tab:select}

\centering\footnotesize
\begin{tabular}{lccc}\toprule
 & intermediate & first local maximum & global maximum \\ \midrule
$T$ & $\approx0.8$ & $2$--$6$ & $\gtrsim6.2$\\
Euler & $-0.33$ & $0.11$--$0.13$ & $0.39$--$0.41$ \\
theory & $-0.369$ & $0.152$ & $0.451$ \\
\bottomrule\end{tabular}

\end{table}

\emph{The transition.} Equation~\eqref{eq:outer}, solved from $A=0$ for a cosine, gives $\avg{(A_f-f)_+^2}/R(0)=1+A_\infty^2/R(0)$ equal to $1.03$, $1.48$, $1.61$ and $1.65$ at $T=3$, $4$, $5$ and $6$, in agreement with Eq.~\eqref{eq:pendulum}. Solving the inner equation~\eqref{eq:inner} with the source added, without any separation of scales, gives $1.15$, $1.51$, $1.61$ and $1.65$ for $\varepsilon=0.2$, and $1.27$, $1.56$ and $1.63$ at $T=3.3$, $4.4$ and $5.5$ for $\varepsilon=0.1$; both approach the value $1.66$ of Eq.~\eqref{eq:Ainf}. In the Euler computations started from uniform products at the mean CJ state, the rise begins at $T\approx2.5$--$3$, consistent with $T_0=2.97$.

\begin{figure}[!tb]
\centering
\includegraphics[width=\textwidth]{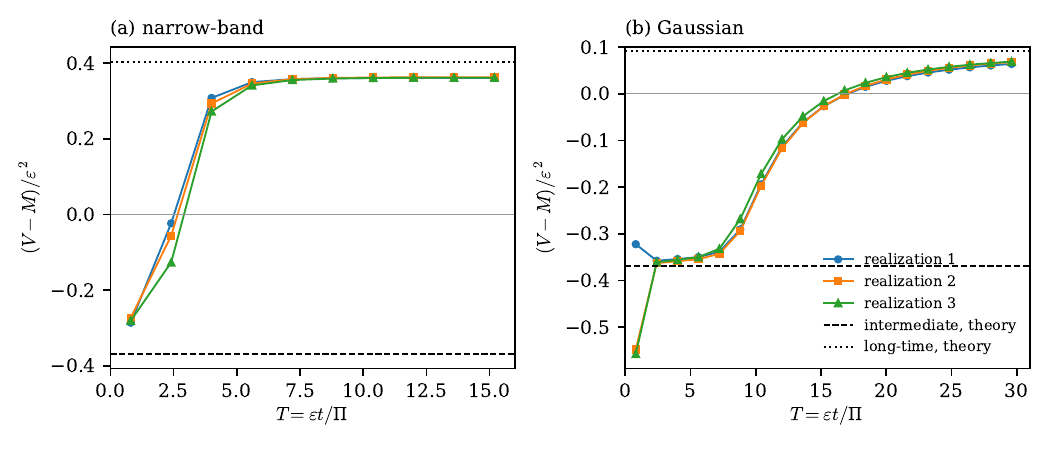}
\caption{Speed histories in random media, $\varepsilon=0.1$, three random-phase realisations of each spectrum, averaged over the crossing of one period ($16\lambda$) of the medium: (a) narrow-band spectrum, $R\simeq\e^{-\vartheta^2/2}\cos2\pi\vartheta$; (b) Gaussian spectrum, $R\simeq\e^{-\vartheta^2}$. Dashed lines: intermediate speed, Eq.~\eqref{eq:V}; dotted lines: long-time speed, Eq.~\eqref{eq:Vlate}, with $R_{\min}$ of the realisations.}
\label{fig:random}
\end{figure}

\emph{Random media.} We generated random-phase realisations of a stationary process with a prescribed spectrum, periodic with period $16\lambda$, with zero mean and unit variance in each realisation, and averaged the speed over the time the front takes to cross one period, so that the term of order $\varepsilon$ cancels exactly. Two spectra were used, with $\varepsilon=0.1$ and three realisations each (Table~\ref{tab:random} and Fig.~\ref{fig:random}). The theory is evaluated with the autocorrelation of the realisations, which, for random phases, is the same for all three. The first spectrum is narrow-band, with $R\simeq\e^{-\vartheta^2/2}\cos2\pi\vartheta$ and $R_{\min}=-0.885$ in its first trough. The front reverses the sign of its speed change, from the intermediate value to $+0.361$, against $+0.404$ predicted. The intermediate plateau is not resolved separately, because the transition begins within the first averaging window. The second spectrum is Gaussian, $R\simeq\e^{-\vartheta^2}$. Here removing the mean of each periodic realisation gives $R$ a negative tail, with $R_{\min}=-0.124$. The intermediate plateau, $-0.350$ to $-0.363$, agrees with $-0.369$. The approach to the long-time state is slow and algebraic: at $T=30$ the speed change is $0.064$--$0.069$ and still rising. Fitting $V_\infty-CT^{-m}$ gives $V_\infty=0.087$--$0.091$ with $m\approx2.4$, against $0.092$ predicted. The effective exponent is consistent with the $(T^2\ln T)^{-1}$ law of case (c). These periodic realisations have a negative correlation tail, however, so they support the selection formula but do not establish the relaxation law of the infinite-domain Gaussian medium. The three realisations of each spectrum differ in detail but give the same speed history to within $0.01$: the speed is set by the autocorrelation, not by the realisation.

\begin{table}
\caption{Mean speed $(V-M)/\varepsilon^2$ in random media ($\varepsilon=0.1$, $R(0)=1$), averaged over the crossing of one period of the medium. The three realisations of each spectrum agree to within $0.01$; Gaussian intermediate values range from $-0.350$ to $-0.363$.}
\label{tab:random}

\centering\footnotesize
\begin{tabular}{lcccc}\toprule
 & \multicolumn{2}{c}{intermediate} & \multicolumn{2}{c}{long-time} \\
 & Euler & theory & Euler & theory \\ \midrule
narrow-band & -- & $-0.369$ & $0.361$ & $0.404$ \\
Gaussian & $-0.36$ & $-0.369$ & $0.09^{a}$ & $0.092$ \\
\bottomrule\end{tabular}

\footnotesize{$^{a}$Extrapolated from $T\le30$: $0.087$--$0.091$.}
\end{table}

\emph{Relaxation laws.} For $R=(1+\vartheta^2)^{-n/2}$, Eq.~\eqref{eq:outer} solved from $A=0$ gives local exponents $-0.73$, $-0.70$, $-0.68$ between $T=32$ and $256$ for $n=1$ (predicted $-2/3$) and $-1.08$, $-1.06$, $-1.04$ for $n=2$ (predicted $-1$). For $R=\e^{-\vartheta}$ they are $-1.53$, $-1.75$, $-1.87$, and the deficit at $T=256$ is $1.6\times10^{-3}$, against $1.8\times10^{-3}$ from Eq.~\eqref{eq:relexp}. For the Gaussian the numerical solution agrees with the parametric relation~\eqref{eq:tgauss} to three digits for $16\le T\le128$. For a quartic minimum, $R=(\vartheta-1)^4$ on $0\le\vartheta\le1.8$, the local exponents between $T=8$ and $128$ are $-2.60$, $-3.16$, $-3.53$, $-3.74$, approaching the predicted $-4$.

\section{Finite reaction zone}
\label{sec:zld}

The analysis so far treats the front as a discontinuity, $\lrec\ll\varepsilon\lambda$. A reaction zone of finite length enters the theory in one of two ways, according to the region of the flow with which it is comparable: the inner region, of thickness $\varepsilon\lambda$, or the outer region, of thickness $\lambda$. For definiteness we consider fuel fluctuations. Two results are asymptotic. For $\lrec\sim\varepsilon\lambda$ the identity of the inner problem survives, and the mean speeds are unchanged at leading order (Sec.~\ref{sec:zldinner}). For $\lrec\gg\lambda$ the first-order response of the shock decays as $\lambda/\lrec$, Eq.~\eqref{eq:Hthick} (Sec.~\ref{sec:thick}). For $\lrec\sim\lambda$ we describe the structure of the flow and give Euler computations, but no asymptotic theory of the mean speed.

We use the Zeldovich--Li\~n\'an--Dold kinetics of~\cite{RajamanickamWeiss2026}, in the limit of fast chain branching: a thin induction zone, in which chain branching converts the fuel into radicals, followed by a long recombination zone, in which the heat is released. The induction zone is shorter than the recombination zone by about two orders of magnitude and is neglected, so that the shock is inert and the fuel is converted into radicals as it crosses it. The radicals then recombine at a rate independent of temperature, and the heat released in a fluid particle follows
\begin{equation}
\frac{\mathrm D\zeta}{\mathrm Dt}=\frac{1-\zeta}{t_r},\qquad \zeta=0\ \text{at the shock},
\label{eq:zldrate}
\end{equation}
where the particle releases the heat $qy_p\,\dd\zeta$, with $y_p$ the fuel content it had ahead of the shock and $q=2Q/(\gamma^2-1)$. The heat release in a particle thus depends only on its age and its fuel content, not on the flow. In the steady CJ structure of the mean mixture, $1-\zeta$ decays as $\e^{-\eta/\lrec}$ far behind the shock, with $\lrec=c_*t_r$, and the flow becomes sonic only at the end of the reaction zone.

\subsection{Reaction zone comparable with the inner region}
\label{sec:zldinner}

Let $\lrec\sim\varepsilon\lambda$. We show which equations change, in the variables of Sec.~\ref{sec:fuel}.

\emph{The main reaction zone.} Where $1-\zeta=O(1)$ the flow relative to the front is subsonic by an amount of order unity, and the forward characteristics cross the reaction zone in a time of order $\lrec/c_*\sim\varepsilon \Pi$. This part of the reaction zone is therefore quasi-steady, and its state follows from the jump conditions~\eqref{eq:RH} with partial burning, in which $Qy_0$ is replaced by $Qy_0\zeta$. Then $\mathcal R^2$ increases by $4Qy_0D^2(1-\zeta)$, and since $a-\aCJ=2\mathcal R/[(\gamma+1)M]$ at leading order, the forward amplitude satisfies
\begin{equation}
(A-f)^2=\frac{\Delta}{C_2\varepsilon^2}+E^2,\qquad E^2=\frac{16\,(1-\zeta)}{(2+\mu)^2\varepsilon^2},
\label{eq:partial}
\end{equation}
where $\Delta$ is the overdrive of the shock. The heat still to be released enters at the same order as the overdrive only where $1-\zeta=O(\varepsilon^2)$, that is, in the tail of the recombination zone.

\emph{The inner problem.} In the tail the forward characteristics are slow, and the residual heat release changes $a$ along them through the compatibility relation $\dd p+\rho c\,\dd u=(\gamma-1)\rho q\,\dd\zeta$. The particles cross the tail in a time short compared with $\Pi$, so $\zeta$ takes its steady distribution; the dependence of the residual heat on the local fuel content is of relative order $\varepsilon$ and is negligible. We measure $\xi$ from the point where $E=1$, so that $E^2=\e^{-\xi/\ell}$ with $\ell=\lrec/(\varepsilon\lambda)$, and the shock lies at $\xi_{\mathrm{sh}}=-2\ell\ln[4/(2+\mu)\varepsilon]$. The inner equation~\eqref{eq:innercons}, with $\ACJ=f$, becomes
\begin{equation}
\frac{\partial A}{\partial\tau}-\kappa\,\frac{\partial}{\partial\xi}\Big(\tfrac12A^2-fA\Big)=\frac{\kappa}{2\ell}\,\e^{-\xi/\ell},
\label{eq:zldinner}
\end{equation}
on the whole line, the source being the one that makes Eq.~\eqref{eq:partial} the steady solution: for constant $f$, $(A-f)^2-E^2$ is constant along the characteristics, which reach the shock with $\Delta/C_2\varepsilon^2$ equal to this constant. The switch of Sec.~\ref{sec:inner} is replaced by a transonic layer. A characteristic moves towards the shock where $A>f$ and away from it where $A<f$, as before, and the source raises its amplitude as it moves; the sonic point, where $A=f$, lies inside the layer at a position $\xi_s(\tau)$ that moves during each period. In the steady CJ state $(A-f)^2=E^2$, and the sonic point is at the end of the reaction zone. As $\ell\to0$ the layer collapses onto the front and the switch is recovered.

\emph{The identity.} Integrating Eq.~\eqref{eq:zldinner} over $\xi$ from the shock to the outer region and over one period, the flux at the shock is $\tfrac12\kappa[f^2-(A-f)^2]=\tfrac12\kappa[f^2-\Delta/C_2\varepsilon^2-E_{\mathrm{sh}}^2]$, by Eq.~\eqref{eq:partial}, and the integral of the source is $\tfrac12\kappa E_{\mathrm{sh}}^2$, up to exponentially small terms. The two contributions of the residual heat cancel, and
\begin{equation}
\avg{\Delta}=C_2\varepsilon^2\big[R(0)+A_\infty^2\big]
\label{eq:zldidentity}
\end{equation}
for every $\ell$, as for the thin front, Eq.~\eqref{eq:identity}. The overdrive may now be negative for part of the period, but its mean is unchanged. Since the residual heat is exponentially small in the outer region, Eq.~\eqref{eq:outer} and the matching of Sec.~\ref{sec:matching} are also unchanged. The mean speed~\eqref{eq:Vgeneral}, and with it the intermediate and long-time speeds of Secs.~\ref{sec:intermediate} and~\ref{sec:long}, therefore does not depend on the length of the reaction zone at leading order.

\emph{What the reaction zone changes.} The reaction zone delays the response of the shock. A characteristic leaving the tail reaches the shock after the time it takes to cross the main reaction zone, of order $\varepsilon \Pi\ell$, during which the local CJ speed changes by an amount of order $\varepsilon^2$. The shock speed thus follows the local CJ speed with a lag, which adds to $\Delta$ a term proportional to $-\dd f/\dd\tau$, of zero mean. This term changes the speed by $O(\varepsilon^2)$ during each period, but not on average, and makes the speed fall below the local CJ value while the fuel content increases. The neglected effects are smaller: the displacement of the induction zone, the dependence of the residual heat on the local fuel content, and the delay of order $\varepsilon\ln(1/\varepsilon)$ periods in the backward waves and entropy leaving through the tail. A reaction zone comparable with $\lambda$ is a different regime, in which the main reaction zone is no longer quasi-steady and the residual heat adds a source to the outer problem (Sec.~\ref{sec:thick}).

\begin{figure}[!tb]
\centering
\includegraphics[width=0.62\textwidth]{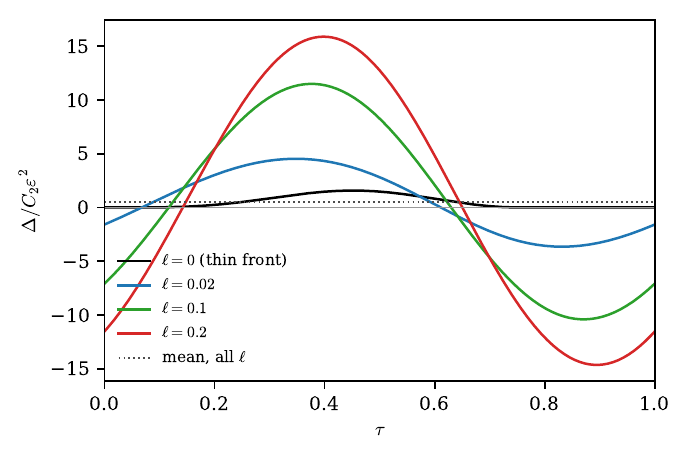}
\caption{Overdrive of the shock over one period for a reaction zone comparable with the inner region, from Eq.~\eqref{eq:zldinner} with $f=\cos$, $A_\infty=0$, $\varepsilon=0.1$, for $\ell=\lrec/(\varepsilon\lambda)=0$ (thin front), $0.02$, $0.1$ and $0.2$. The overdrive becomes negative for part of the period and lags the forcing, but its mean is $1/2$ in every case, Eq.~\eqref{eq:zldidentity}.}
\label{fig:zldinner}
\end{figure}

\emph{Computations.} Equation~\eqref{eq:zldinner} was solved for $f=\cos$ with a conservative upwind scheme in the variable $\chi=A-f-E$, which satisfies $\partial_{\tau}\chi-\kappa\,\partial_\xi(E\chi+\tfrac12\chi^2)=-\dd f/\dd\tau$ and so carries no stiff source, on $\xi_{\mathrm{sh}}\le\xi\le3$ with $\varepsilon=0.1$, starting from the mean CJ products. Table~\ref{tab:zld} gives the results after eight periods, and Fig.~\ref{fig:zldinner} shows the overdrive over the last period. The mean overdrive agrees with Eq.~\eqref{eq:zldidentity} to $0.3\%$ for every $\ell$, and with $A_\infty=0.5$ it is $0.7508$, against $0.75$; for the sawtooth it is $0.337$, against $1/3$. As $\ell$ increases the overdrive becomes negative for about half of each period, and the shock lags the local CJ speed by a time that grows with $\ell$, measured by regressing $\Delta$ on $\dd f/\dd\tau$. The independence of the mean speed of $\ell$ is an asymptotic statement, and the corrections are large in practice: the time a characteristic takes to cross the main reaction zone is several times $\lrec/c_*$, and multiplied by the frequency $2\pi/\Pi$ it is about $47\,\varepsilon\ell$ for $\gamma=1.4$ and $M=5$. Euler computations with the reaction zone resolved (Sec.~\ref{sec:thick}) at fixed $\ell=0.1$ give an intermediate speed change $(V-M)/\varepsilon^2=-0.09$ for $\varepsilon=0.2$ and $-0.14$ for $\varepsilon=0.1$, approaching the thin-front value $-0.184$ linearly in $\varepsilon$, and a first-order response of the shock $|H|=0.47$ and $0.65$ (Sec.~\ref{sec:thick}), approaching unity.

\begin{table}
\caption{Inner problem with a finite reaction zone, Eq.~\eqref{eq:zldinner}, for $f=\cos$, $A_\infty=0$, $\varepsilon=0.1$, $\gamma=1.4$, $M=5$: mean overdrive (Eq.~\eqref{eq:zldidentity} gives $0.5$), its range, the fraction of the period in which it is positive, and the lag of the shock behind the local CJ speed. $\ell=0$ is the thin front.}
\label{tab:zld}

\centering\footnotesize
\begin{tabular}{cccccc}\toprule
$\ell$ & $\avg{\Delta}/C_2\varepsilon^2$ & min & max & $\Delta>0$ & lag$/\varepsilon \Pi$ \\ \midrule
0    & 0.4995 & 0     & 1.58 & 0.70 & 0.02 \\
0.02 & 0.4997 & $-3.6$  & 4.5  & 0.54 & 0.29 \\
0.05 & 0.4992 & $-6.9$  & 7.9  & 0.52 & 0.50 \\
0.1  & 0.4986 & $-10.4$ & 11.5 & 0.51 & 0.67 \\
0.2  & 0.4987 & $-14.6$ & 15.9 & 0.51 & 0.79 \\
\bottomrule\end{tabular}

\end{table}

\subsection{Reaction zone comparable with the outer region}
\label{sec:thick}

Detailed-chemistry computations of detonations in inhomogeneous mixtures~\cite{WangChenChen2021,Wang2023,Zhou2022} have reaction zones comparable with the wavelength of the fluctuations. Let $\lrec\sim\lambda$. We outline the structure of the flow, derive the response of the shock when the reaction zone is long, and explore the regime numerically.

\emph{Structure.} The forward characteristics cross the reaction zone in a time $\tau_r$ of several $\lrec/c_*$. When $2\pi\tau_r/\Pi$ is of order unity the reaction zone no longer adjusts quasi-steadily, and two features of the thin front disappear. First, the shock is never sonic. Its speed is set by the forward characteristics that reach it through the subsonic reaction zone, and at first order it responds linearly to the fluctuations: for a fluctuation $f=\e^{\mathrm ikx}$,
\begin{equation}
D=M+\varepsilon\MCJ'H(k)\,\e^{\mathrm ikx_s}+O(\varepsilon^2),
\label{eq:transfer}
\end{equation}
with a complex transfer function $H$ that tends to unity as $\lrec/\lambda\to0$. The switch of Sec.~\ref{sec:inner}, and with it the inner region of thickness $\varepsilon\lambda$, has no counterpart. Second, the sonic point lies in the tail of the reaction zone where $1-\zeta=O(\varepsilon^2)$, at a distance of about $2\lrec\ln(1/\varepsilon)$ behind the shock, and the transonic layer around it has thickness $\lrec$. The forward characteristics there move at speeds of order $\varepsilon c_*$, so the layer evolves on the slow time, as the outer region does. Its averaged equation has the form of Eq.~\eqref{eq:outer}, with two changes: the residual heat release adds a source, as in Eq.~\eqref{eq:zldinner} written in the outer variable, and the rectification source is built from the entropy and backward waves leaving the reaction zone, which the reaction zone has filtered and delayed. The mean speed then contains the quasi-steady term of Eq.~\eqref{eq:V1} weighted by $|H|^2$, the mean second-order response of the reaction zone, and the support from the transonic layer; it is no longer fixed by $R(0)$ alone, but depends on the spectrum of the fluctuations through the response of the reaction zone.

\emph{Long reaction zone.} When $\lrec\gg\lambda$ the first-order response can be found explicitly. Near the shock, over a distance of several wavelengths, $\zeta\ll1$ and the heat is released at the uniform rate $q y_p/t_r$ per unit mass. The fluctuating part of this rate, $\varepsilon qf/t_r$, changes the Riemann invariant $J=p+\rho c\,u$ along the forward characteristics through $\dd J=(\gamma-1)\rho q\,\dd\zeta$. A characteristic approaches the shock at the speed $c_{\mathrm{sh}}-\sigma_{0,\mathrm{sh}}$, where $c_{\mathrm{sh}}$ and $\sigma_{0,\mathrm{sh}}$ are the sound speed and the speed relative to the shock of the gas just behind the inert shock, while the particles it meets recede at $\sigma_{0,\mathrm{sh}}$; so the particle it meets at time $t'$ crossed the shock at a time $t_p$ with $\dd t_p/\dd t'=c_{\mathrm{sh}}/\sigma_{0,\mathrm{sh}}$. The characteristic reaching the shock at time $t$ therefore carries
\begin{equation}
\delta J=\frac{(\gamma-1)\rho_{\mathrm{sh}}q\,\varepsilon}{t_r}\,\frac{\sigma_{0,\mathrm{sh}}}{c_{\mathrm{sh}}}\int^{t}f\big(x_s(t_p)\big)\,\dd t_p ,
\label{eq:dJ}
\end{equation}
where the integral of the oscillating fuel content is dominated by its upper end, so that the contributions from the rest of the reaction zone average out. The shock state depends on $D$ alone, so $\delta J=J_D\,\delta D$ with $J_D=\dd(p_{\mathrm{sh}}+\rho_{\mathrm{sh}}c_{\mathrm{sh}}u_{\mathrm{sh}})/\dd D$ at $D=M$. With $\int f\,\dd t=k^{-1}M^{-1}\int f\,\dd(kx_s)$,
\begin{equation}
H=-\mathrm i\,\frac{(\gamma-1)\rho_{\mathrm{sh}}q\,\sigma_{0,\mathrm{sh}}c_*}{kM\,c_{\mathrm{sh}}\,J_D\,\MCJ'\,\lrec},\qquad |H|=K\,\frac{\lambda}{\lrec},
\label{eq:Hthick}
\end{equation}
with $K=0.0220$ for $\gamma=1.4$ and $M=5$. The shock responds to the time integral of the fluctuations, a quarter of a period out of phase, with an amplitude that decreases as $\lambda/\lrec$. The fluctuations of the shock speed, and with them the backward waves it emits, are therefore filtered by the reaction zone, whereas the entropy of the products, set by the heat each particle releases, is not. The quasi-steady contribution to the mean speed decreases as $(\lambda/\lrec)^2$, and the rectification, which needs both fields, at most as $\lambda/\lrec$. As $\lrec/\lambda\to\infty$ the detonation therefore travels at the CJ speed of the mean mixture, as in the continuous limit of discrete sources~\cite{MiTimofeevHiggins2017}.

\emph{Computations.} We solved the Euler equations with the kinetics~\eqref{eq:zldrate} in a frame attached to the shock, with the second-order scheme of Sec.~\ref{sec:numerics}, two advected scalars for $y_p$ and $\zeta$, and the shock speed found from the forward compatibility relation between the last interior cell and the inert post-shock state. The initial state is the steady CJ structure of the mean mixture. To remove the slow drift that numerical diffusion produces in the nearly sonic tail, the discrete residual of the steady structure was subtracted from the right-hand side, so that the unperturbed CJ wave is an exact discrete steady state. The grid had $200$ cells per wavelength, and at least $20$ per $\lrec$; doubling both changed $(V-M)/\varepsilon^2$ by less than $0.01$ and $|H|$ by $4\%$.

\begin{table}
\caption{Reaction zone comparable with the wavelength: Euler computations for $f=\cos$, $\varepsilon=0.2$, $\gamma=1.4$, $M=5$. First-order response of the shock, $|H|$ and its phase, against the long-reaction-zone result $K\lambda/\lrec$ of Eq.~\eqref{eq:Hthick}; mean speed change $(V-M)/\varepsilon^2$ over periods $2$--$4$ and $38$--$40$, and its maximum. The thin front gives $|H|=1$, $-0.195$ and $0.213$.}
\label{tab:thick}

\setlength{\tabcolsep}{3pt}\centering\footnotesize
\begin{tabular}{ccccccc}\toprule
$\lrec/\lambda$ & $|H|$ & phase & $K\lambda/\lrec$ & early & late & max \\ \midrule
0.02 & 0.474 & $44^\circ$ & -- & $-0.113$ & 0.178 & 0.178 \\
0.05 & 0.285 & $56^\circ$ & -- & $-0.044$ & 0.161 & 0.161 \\
0.1  & 0.179 & $66^\circ$ & 0.220 & 0.003 & 0.091 & 0.116 \\
0.3  & 0.070 & $77^\circ$ & 0.073 & 0.011 & 0.026 & 0.036 \\
1    & 0.022 & $84^\circ$ & 0.022 & $-0.002$ & $-0.004$ & 0.006 \\
3    & 0.0074 & $87^\circ$ & 0.0073 & 0.000 & 0.002 & 0.002 \\
\bottomrule\end{tabular}

\end{table}

\begin{figure}[!tb]
\centering
\includegraphics[width=\textwidth]{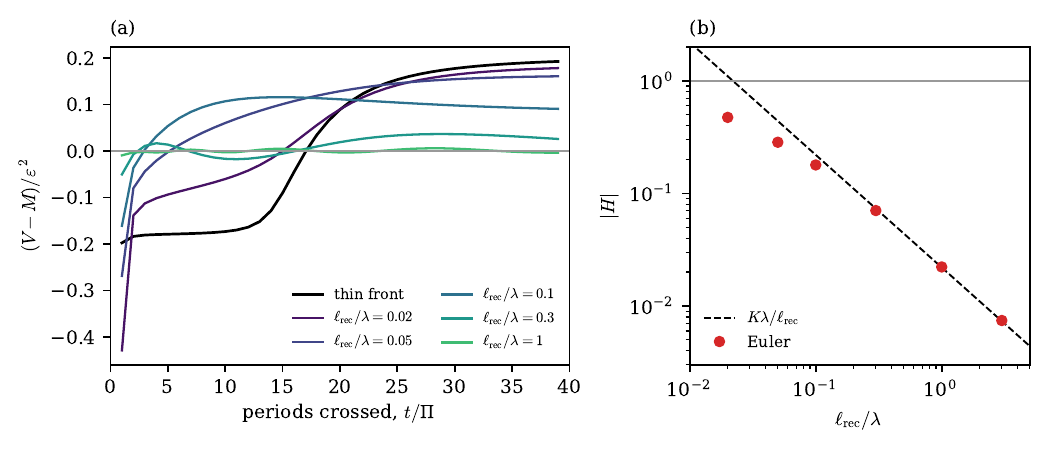}
\caption{Reaction zone comparable with the wavelength: Euler computations with Zeldovich--Li\~n\'an--Dold kinetics, $f=\cos$, $\varepsilon=0.2$. (a) Mean speed over two periods, for the thin front and five lengths of the reaction zone. (b) First-order response of the shock, against the long-reaction-zone law $K\lambda/\lrec$ of Eq.~\eqref{eq:Hthick}.}
\label{fig:thick}
\end{figure}

Table~\ref{tab:thick} and Fig.~\ref{fig:thick} give the results. The first-order response agrees with Eq.~\eqref{eq:Hthick} to within $4\%$ for $\lrec\ge0.3\lambda$, and its phase approaches a quarter of a period. Even for $\lrec=0.02\lambda$ the response is halved and lags by $44^\circ$, because $2\pi\tau_r/\Pi$ is already of order unity. The two stages of the thin front survive for the shortest reaction zones, with reduced magnitudes. The intermediate deficit has disappeared by $\lrec=0.1\lambda$, while the speed change at late times remains positive but decreases with $\lrec$; for $\lrec\ge\lambda$ it stays within $0.006\varepsilon^2$ of zero after the first two periods. Computations with $\varepsilon=0.1$ for $\lrec/\lambda=0.1$, $0.3$ and $1$ give the same values of $(V-M)/\varepsilon^2$, as functions of the number of periods crossed, to within $0.01$ from the third to the thirtieth period, which confirms the scaling with $\varepsilon^2$; over longer times the speed change for $\lrec=0.3\lambda$ slowly changes sign, an evolution that we have not analysed. The changes are an order of magnitude smaller than the deficits of a few per cent reported in the detailed-chemistry computations~\cite{WangChenChen2021,Wang2023,Zhou2022}, consistent with their attribution to incomplete reaction, which the present model excludes.

\section{Relation to linear interaction analysis}
\label{sec:lia}

The present theory was not prompted by a limitation of linear interaction analysis. It grew out of an observation in the companion paper~\cite{RajamanickamWeiss2026} on the Riemann problem for a step in the state ahead of a CJ front: the overdrive that the step produces is quadratic in its size, Eq.~\eqref{eq:C2}, whereas the sonic margin is linear in it, Eq.~\eqref{eq:margin}. Such a front is neither steadily sonic nor steadily supported, and we were led to treat it as a switch. This section recalls what linear interaction analysis is and who developed it (Sec.~\ref{sec:liahistory}), writes out the problem that it solves and the small parameter of its expansion (Sec.~\ref{sec:liaproblem}), and shows how the present theory continues it to the CJ condition (Sec.~\ref{sec:liaresolution}).

\subsection{The method and its history}
\label{sec:liahistory}

\emph{The method.} Kov\'asznay~\cite{Kovasznay1953} showed that small disturbances of a uniform compressible flow are, at linear order, a sum of three independent modes: vorticity, entropy and sound. Moore~\cite{Moore1953} and Ribner~\cite{Ribner1954} treated a shock as a planar discontinuity, linearised its jump conditions, and required that the gas behind it carry no waves from infinity, so that each incident mode produces outgoing modes of the same frequency and a displacement of the shock; a random field is built by superposition. Chu and Kov\'asznay~\cite{ChuKovasznay1958} carried the classification to second order, where the modes interact, which is the order at which a mean change appears.

\emph{Detonations.} The linear response of a planar detonation to disturbances that it generates itself is the subject of the stability theory of Erpenbeck~\cite{Erpenbeck1962} and of Lee and Stewart~\cite{LeeStewart1990}, which uses the same device, a radiation condition behind the front. Linear interaction analysis of disturbances imposed from ahead started with Jackson, Kapila and Hussaini~\cite{JacksonKapilaHussaini1990}, who passed a vorticity wave through a reacting shock. Huete, S\'anchez and Williams extended it to thin strong detonations crossing density perturbations~\cite{HueteSanchezWilliams2013} and small-scale vortical and entropic turbulence~\cite{HueteSanchezWilliams2014}, Huete \emph{et al.}~\cite{Huete2017} to isotropic vortical turbulence, and Huete and Vera~\cite{HueteVera2019} to the long-wave D'yakov--Kontorovich instability of planar reactive shocks. Cuadra, Huete and Vera~\cite{Cuadra2020} obtained the change of the mean speed at second order for random fluctuations of the equivalence ratio, as a function of the overdrive. These analyses established the first-order response of the front and the structure of the mean change, and they identified the point on which the present work builds, that the result depends on the condition imposed on the products.

\subsection{The linear problem and its small parameter}
\label{sec:liaproblem}

Consider a front overdriven by $\Delta_0$ in the mean mixture, supported from behind as in Sec.~\ref{sec:overdriven}, and perturbed by the fluctuations of Sec.~\ref{sec:CJ}. Linear interaction analysis assumes that no forward wave reaches the front other than the support itself, so that the forward amplitude behind it is that of the uniform overdriven front, $a=\varepsilon a_rA_p$ with $\Delta_0=C_2\varepsilon^2A_p^2$. Equation~\eqref{eq:Dsupp} with $A_f=A_p$ then gives the front speed exactly,
\begin{equation}
\Delta=C_2\varepsilon^2\big(A_p-\ACJ\big)^2=\Delta_0\Big(1-\frac{\ACJ}{A_p}\Big)^2,\qquad
\frac1{A_p}=\Big(\frac{C_2\varepsilon^2}{\Delta_0}\Big)^{1/2},
\label{eq:liaDelta}
\end{equation}
and the sonic margin, Eq.~\eqref{eq:margin}, is
\begin{equation}
\sigma_+=\tfrac12\Gamma\,\varepsilon a_r\big(A_p-\ACJ\big)=\tfrac12\Gamma\alpha\,\Delta_0^{1/2}\Big(1-\frac{\ACJ}{A_p}\Big).
\label{eq:liamargin}
\end{equation}
The linear theory expands these in $\ACJ/A_p$. The first-order response of the speed is the term $-2\Delta_0\ACJ/A_p$, of order $\varepsilon\Delta_0^{1/2}$, and the term $\Delta_0\ACJ^2/A_p^2=C_2\varepsilon^2\ACJ^2$ gives the mean support $C_2\varepsilon^2\avg{\ACJ^2}$ at second order. The expansion is therefore in $1/A_p$, that is, in the ratio
\begin{equation}
\frac{\varepsilon}{\Delta_0^{1/2}}
\label{eq:liaparam}
\end{equation}
of the disturbance of the margin, which is of order $\varepsilon$, to the margin itself, which is of order $\Delta_0^{1/2}$.

\emph{The second-order forward amplitude.} Behind the front, the forward amplitude is changed at second order by the correlation of the entropy and the backward wave that the front emits, Eq.~\eqref{eq:outer}. Write $A=A_p+\delta A$ with $\delta A\ll A_p$, so that the nonlinear term can be dropped:
\begin{equation}
\frac{\partial\,\delta A}{\partial T}-\kappa A_p\frac{\partial\,\delta A}{\partial X}=\Psi(X),\qquad \delta A(X_p,T)=0.
\label{eq:lialin}
\end{equation}
Its steady solution, reached after the transit time $X_p/\kappa A_p$ of the characteristics from the source to the front, is $\delta A(0)=P(X_p)/\kappa A_p$, with $P$ of Eq.~\eqref{eq:H}. The mean overdrive follows from Eq.~\eqref{eq:liaDelta} with $A_f=A_p+\delta A(0)$:
\begin{equation}
\avg{\Delta}=C_2\varepsilon^2\Big[A_p^2+\avg{\ACJ^2}+\frac{2P(X_p)}{\kappa}+\delta A(0)^2\Big].
\label{eq:liamean}
\end{equation}
The first three terms in the bracket give Eq.~\eqref{eq:Vsupp}, which is thus the result of the linear theory: it is of order $\varepsilon^2$ and does not depend on $\Delta_0$. The last term is the first that the linear theory does not contain. It is smaller than the term before it by $\delta A(0)/2A_p=P(X_p)/2\kappa A_p^2$, which is of order $C_2\varepsilon^2/\Delta_0$. The coefficient of $\varepsilon^2$ is thus uniform in $\Delta_0$, but the series that it begins is in powers of $\varepsilon^2/\Delta_0$, and the next term is of order $\varepsilon^4/\Delta_0$.

\emph{What happens as $\Delta_0\to0$ at fixed $\varepsilon$.} Two things happen, and both are visible in Eqs.~\eqref{eq:liaDelta}--\eqref{eq:lialin}.
\begin{enumerate}
\item[(i)] \emph{The second-order amplitude grows without bound.} The characteristics move at $-\kappa A_p\to0$ and take the time $X_p/\kappa A_p\to\infty$ to reach the front. In the limit, Eq.~\eqref{eq:lialin} reads $\partial_T\delta A=\Psi(X)$, and its solution from rest is
\begin{equation}
\delta A=T\,\Psi(X),
\label{eq:liasecular}
\end{equation}
which grows linearly with the time at every point behind the front where $\Psi\neq0$. This is the secular growth of the acoustic perturbations behind a CJ front. For $\Delta_0>0$ it is cut off, at $\delta A\le P/\kappa A_p$, which diverges as $\Delta_0^{-1/2}$. The nonlinear term of Eq.~\eqref{eq:outer} is of the same size as $\delta A$ when $T=O(1)$, that is, after a time of order $\Pi/\varepsilon$, so that the linear solution is valid only before it.
\item[(ii)] \emph{The margin changes sign.} By Eq.~\eqref{eq:liamargin}, $\sigma_+<0$ when $\ACJ>A_p$, and for $\Delta_0\lesssim C_2\varepsilon^2\max\ACJ^2$ this happens during part of every period. The arriving forward waves then have less than the amplitude of the local CJ state, and by Eq.~\eqref{eq:overdrive} no overdriven state corresponds to them: the front is sonic and $\Delta=0$, whereas Eq.~\eqref{eq:liaDelta}, which is quadratic, gives the spurious value $\Delta_0(\ACJ/A_p-1)^2$. A front that has become sonic emits forward waves, which the linear theory has no means to follow, because it assumes that the forward amplitude behind the front is given.
\end{enumerate}
At the CJ condition $\Delta_0=0$ and $A_p=0$: the parameter~\eqref{eq:liaparam} is infinite and the linear theory has no small parameter. A closure is then needed, and the natural one is that the mean flow behind the front be sonic. In our notation this is $A_\infty=0$, which removes the secular term~\eqref{eq:liasecular} by requirement. It is the state that the present theory finds for times short compared with $\Pi/\varepsilon$, Eq.~\eqref{eq:pendulum}, and for temperature fluctuations and acoustic waves for all times, so that it describes well the situations for which it was designed. For fuel fluctuations, however, the products deliver a positive $A_\infty$ after a time $T_0$, and the closure does not hold beyond it. The speed of the CJ front thus depends on the condition imposed on the products, as noted in~\cite{Cuadra2020}, and the condition has to be derived.

\subsection{How the present theory resolves it}
\label{sec:liaresolution}

The two difficulties are removed by three steps, each of which uses an equation derived earlier.

\emph{The front as a switch removes difficulty (ii).} The overdrive is not expanded in $\ACJ/A_p$. The exact relation between the arriving amplitude and the overdrive, Eq.~\eqref{eq:Dswitch}, contains the positive part, so that a front whose margin would be negative is sonic with $\Delta=0$, and the forward waves that it then emits are followed by the inner Burgers equation~\eqref{eq:inner}. The identity~\eqref{eq:identity}, $\avg{(A_f-\ACJ)_+^2}=\avg{\ACJ^2}+A_\infty^2$, gives the mean overdrive without solving the inner problem and without assuming that the front is supported. Linear interaction analysis is the expansion of Eq.~\eqref{eq:Dswitch} for $A_p\gg|\ACJ|$, in which the positive part is not needed, and the identity reduces to the sum of the first two terms of Eq.~\eqref{eq:liamean}.

\emph{The outer problem removes difficulty (i).} The secular growth~\eqref{eq:liasecular} is not suppressed but followed to the time at which it saturates. For $\Delta_0=0$ the full Eq.~\eqref{eq:outer} replaces Eq.~\eqref{eq:lialin}. Its characteristics circulate in the potential $P$, and the solution from rest saturates at $T=O(1)$, with the amplitude $A_\infty^2=2\sup P/\kappa$ set by the global maximum of $P$ (Secs.~\ref{sec:selection} and~\ref{sec:steady}). The closure is therefore not imposed: the averaged sonic point sits at the lag $\vartheta_*$ of the deepest minimum of $\Cr$, Eq.~\eqref{eq:etas}, and it exists because the products behind the front are a delay line.

\emph{The condition on the products becomes an overdrive threshold.} For a source at $X_p$ the amplitude arriving at the front is $A_\infty^2=(2/\kappa)\max[H_p,\sup P]$, Eq.~\eqref{eq:Aod}. Where the source is stronger than the maxima of $P$ in front of it, this is $A_p^2+2P(X_p)/\kappa$ and the result is Eq.~\eqref{eq:Vsupp}, which depends on the source through $\Cr(\theta X_p)$: this is the dependence on the condition behind the front that is seen in linear interaction analysis. Where it is weaker, the characteristics from the source are turned back and the speed is that of the CJ front, Eq.~\eqref{eq:Vlong}, whatever the support. The two cases meet at the critical overdrive~\eqref{eq:Dcrit}. The back condition thus matters above $\Delta_c$ and does not matter below it.

\begin{table}[!tb]
\centering
\small
\begin{tabular}{@{}p{2.6cm}p{3.7cm}p{3.3cm}p{4.2cm}@{}}
\toprule
Overdrive & Front & Speed & Linear interaction analysis \\
\midrule
$\Delta_0\gg\varepsilon^2$ & supported at all times & Eq.~\eqref{eq:Vsupp} & valid; corrections of relative order $\varepsilon^2/\Delta_0$ and $\Delta_0^{1/2}$ \\[2pt]
$\Delta_c<\Delta_0=O(\varepsilon^2)$ & supported, or sonic during part of each period & Eq.~\eqref{eq:Vsupp}, the same coefficient & expansion not small, but its second-order coefficient is unchanged \\[2pt]
$\Delta_0<\Delta_c$, including CJ & shielded by the averaged sonic point, sonic during part of each period & Eq.~\eqref{eq:Vlong}, independent of $\Delta_0$ and of the source & no small parameter; closure needed \\
\bottomrule
\end{tabular}
\caption{Regimes of overdrive, for a source at $X_p$ behind the front, and the status of linear interaction analysis in each. The critical overdrive $\Delta_c$ is Eq.~\eqref{eq:Dcrit}, and both $\Delta_c$ and the border of the first row are of order $\varepsilon^2$.}
\label{tab:lia}
\end{table}

Table~\ref{tab:lia} summarises the three regimes. The second row shows that the second-order coefficient of linear interaction analysis is more robust than its derivation: Eq.~\eqref{eq:Vod} is exact in $A_p$ within the theory, so that Eq.~\eqref{eq:Vsupp} holds down to $\Delta_c$, through the range in which the front becomes intermittently sonic and the expansion in $1/A_p$ is no longer small. It is the sonic regime below $\Delta_c$ that needs the new elements, and in it the speed of the front is independent of the overdrive, which linear interaction analysis could not give. In the overlap $\varepsilon^2\ll\Delta_0\ll1$ the two descriptions coincide.

\section{Conclusions}
\label{sec:discussion}

We have studied Chapman--Jouguet and weakly overdriven detonations crossing a medium with weak fluctuations of composition, entropy, acoustic or weakly oblique vortical type, correlated or not, when the front is thin compared with the region behind it in which it exchanges waves with the flow. The main findings are as follows.

\emph{The inner region.} Close to the front the flow is governed by a forced inviscid Burgers equation for the forward acoustic wave, and the front acts as a switch between a sonic state and a supported state. The front follows the local CJ speed to first order and is intermittently overdriven at second order. The mean overdrive, and with it the mean speed on times of order a few periods, depends only on the one-point statistics of the fluctuations.

\emph{The outer region.} The entropy and the backward acoustic wave emitted by the front leave it at different speeds, so that the products behind it act as a delay line, and the correlation between the two changes the forward waves slowly, on a time longer than the period by the inverse of the fluctuation amplitude. The averaged dynamics is a Burgers equation forced by this correlation, and its characteristics move in an effective potential built from the autocorrelation of the medium. Weak shocks form in it where the potential has local minima, and they are created by the source, unlike the weak shocks produced by the free steepening of a given wave.

\emph{The long-time speed.} The selected steady state is the one through the global maximum of the potential. It places an averaged sonic point behind the front, at a distance fixed by the statistics of the medium and not by the chemistry. A slow change of the mean speed exists only when the front emits entropy and backward waves in antiphase. For fuel fluctuations it does: the front first travels slower than the CJ front of the mean mixture and then faster, by an amount that depends on the whole autocorrelation and is bounded by universal values. For temperature fluctuations and acoustic waves it does not, and the front keeps its intermediate speed. When the autocorrelation has several minima, the speed rises in successive plateaus, one for each record maximum of the potential, and the shocks that supply the final step are those that reach the front.

\emph{Vortical perturbations and overdriven fronts.} A weakly oblique vortical perturbation wrinkles the front. Most of the normal velocity it imposes is carried away by the vortical field, so the front speeds up only slightly, and permanently. Transverse diffraction adds a term of the Khokhlov--Zabolotskaya type only when the square of the obliquity is comparable with the fluctuation amplitude. For a front supported from behind, a small overdrive below a critical value is shielded by the averaged sonic point and the front travels at the CJ speed, while a larger overdrive sets the speed through the correlation at the distance of the source of the support.

\emph{Tests.} The theory agrees with Euler computations with a thin front for all one-dimensional perturbations, with differences of the order of the fluctuation amplitude, and for fuel fluctuations also for the transition, the selection of the global maximum, the dependence on the specific heats and on the heat release, and the shielding of overdriven fronts.

\emph{Relation to earlier work.} The results overlap with linear interaction analysis for small overdrive and differ from it close to the CJ condition, where the front is intermittently sonic and the sonic point is displaced behind it (Sec.~\ref{sec:lia}). The intermediate state, slower than the CJ front of the mean mixture, and the long-time state, faster, suggest that reports of decreased and increased mean speeds need not conflict. The averaged sonic point is the weak-fluctuation counterpart of the one found numerically for strongly discrete media, with the source of the slow problem playing the role of the fluctuation thermicity. The deficits reported for strong fluctuations are larger than the thin-front theory predicts, which suggests that incomplete reaction, absent here, dominates them. The forced Burgers equations are of the type used in weakly nonlinear theories of detonation, where the forcing comes from the reaction zone and can make the front unstable; combining the two would allow unstable detonations in fluctuating media to be studied.

\emph{Limitations.} The reaction zone is assumed thin, and the results for thicker zones are only partly analytical. Replacing time averages by ensemble correlations for random media needs an ergodicity assumption that has not been examined. The selection of the global maximum is demonstrated numerically and explained by the Hamilton--Jacobi formulation, but not proved. The relaxation laws hold only while the scale separation holds. The remaining differences with the computations are attributed to corrections of relative order $\varepsilon$ that have not been computed. Composition fluctuations that change the molar mass or the specific heats, and obliquity beyond small values, are not covered, nor is the cellular instability of the reaction zone. The Zeldovich--Taylor rarefaction is neglected, which requires that the fluctuations begin at a distance from initiation large compared with $\lambda/\varepsilon$.

\emph{Outlook.} Natural extensions are the linear interaction analysis of one-dimensional modes at small overdrive, which would test the overdriven results independently; piston-supported fronts, computations in random media with fluctuating sample autocorrelations, and finite-rate kinetics; two-dimensional computations for vortical perturbations and for the regime in which diffraction enters; and a variational principle for the speed in a random medium, suggested by the Hamilton--Jacobi formulation.

\small
\bibliographystyle{unsrt}
\bibliography{fluctuations}

\end{document}